\documentclass[a4paper,11pt]{article}

\usepackage{subcaption}

\usepackage{jheppub}

\usepackage{latexsym,cancel,amssymb}
\usepackage{graphicx}
\usepackage{epstopdf}   
\usepackage{epsfig}   
\usepackage{slashed, xcolor}
\usepackage{multirow}
\usepackage{verbatim}
\usepackage{booktabs}
\usepackage{hyperref}
\usepackage{placeins}

\usepackage{amsfonts}
\usepackage{mathrsfs}
\usepackage{amsmath}
\usepackage{float}
\usepackage{framed}
\usepackage[medium]{titlesec}
\usepackage{bm}
\usepackage[normalem]{ulem}
\usepackage{extarrows}
\usepackage{isodateo}
\usepackage{indentfirst}
\usepackage{blindtext}
\usepackage[export]{adjustbox}
\usepackage{wrapfig}
\usepackage{mathtools}
\usepackage{enumerate}
\usepackage{mdframed} 
\usepackage{physics}
\usepackage{tikz}
\usetikzlibrary{intersections,calc}
\usepackage{amsthm}

\newcommand{\bea}{\begin{eqnarray}}
\newcommand{\eea}{\end{eqnarray}}

\title{Primordial black holes from the collapse of thin-wall curvature bubbles}

\author[a,b,c]{Haipeng An}
\author[a]{Xuan Zeng}
\affiliation[a]{Department of Physics, Tsinghua University, Beijing 100084, China}
\affiliation[b]{Center for High Energy Physics, Tsinghua University, Beijing 100084, China}
\affiliation[c]{State Key Laboratory of Low-Dimensional Quantum Physics, Tsinghua University, Beijing 100084, China}

\emailAdd{anhp@mail.tsinghua.edu.cn}
\emailAdd{x-zeng24@mails.tsinghua.edu.cn}

\abstract{We investigate the formation of primordial black holes (PBHs) from the collapse of spherical thin-wall curvature bubbles in a radiation-dominated universe using numerical relativity. We consider
step and logarithmic curvature profiles and determine the PBH mass as a function of the initial curvature amplitude $\mu$, from the
near-critical regime to the large-amplitude limit, including subsequent radiation accretion. We identify three distinct collapse regimes. Near the collapse threshold, the inward-propagating compression wave focuses at the center, and the asymptotic PBH mass follows the critical scaling $M_{\rm PBH}/M_{H,b}=K(\mu-\mu_*)^\gamma$, where $M_{H,b}$ is the background horizon mass at Hubble entry of
the bubble scale. At a relative smoothing width of $\sigma/L_b=0.01$, we obtain
$(\mu_*,K,\gamma)=(0.3821,2.96,0.3536)$ and
$(0.4142,2.89,0.3544)$ for the step and logarithmic profiles, respectively. At intermediate amplitudes, the collapsing shell
becomes trapped before reaching the center, leading to a rapid increase in the PBH mass and a departure from critical scaling. At larger amplitudes, the apparent horizon first forms at a bifurcation sphere associated with the outer throat, and the PBH
mass approaches a plateau nearly independent of the initial amplitude. Extrapolating to vanishing smoothing width, we find distinct collapse thresholds of $\mu_c\simeq 0.373$ and $0.407$, respectively, but a common formation mass of approximately $2.8M_{H,b}$. Subsequent accretion nearly doubles the PBH mass, yielding an estimated asymptotic plateau of $5.55M_{H,b}$ for
the logarithmic profile. We provide an empirical fitting formula that reproduces the asymptotic PBH mass across all three regimes with sub-percent root-mean-square relative residuals.}

\begin{document}
\maketitle
\flushbottom

\section{Introduction and summary}
\label{sec:introduction}

Primordial black holes (PBHs) can form in the early Universe through the gravitational collapse of sufficiently large primordial curvature perturbations upon horizon re-entry. The abundance and mass spectrum of PBHs depend not only on the statistics of the primordial fluctuations but also on the nonlinear dynamics of their gravitational collapse. In particular, determining the threshold for black hole formation and establishing the relation between the initial perturbation amplitude and the resulting black hole mass are essential ingredients in connecting primordial fluctuations to observable PBH populations. 

The gravitational collapse of primordial perturbations has been extensively investigated in spherical symmetry, particularly for smooth, centrally peaked curvature profiles~\cite{Misner:1964je,Shibata:1999zs,Polnarev:2006aa,Harada:2013epa,Musco:2018rwt,Harada:2023ffg}. For such configurations, the competition between self-gravity and radiation pressure determines whether an overdense region collapses into a black hole or disperses into the surrounding universe. Close to the collapse threshold, the dynamics exhibits critical phenomena~\cite{Choptuik:1992jv,Evans:1994pj,Koike:1995jm,Niemeyer:1997mt,Niemeyer:1999ak,Musco:2012au,Gundlach:2007gc}, and the resulting black hole mass follows a power-law scaling,
\bea
M_{\rm BH} = K M_{\rm H}(\mu - \mu_c)^\gamma \ ,
\eea
where $\mu$ is the characteristic amplitude of the initial perturbation, $\mu_c$ is the critical amplitude, and $M_{\rm H}$ is the characteristic horizon mass. While the normalization factor $K$ and the threshold $\mu_c$ depend on the initial perturbation configuration, the critical exponent $\gamma$ is determined by the underlying critical solution and takes the value $\gamma\simeq 0.3558$ for collapses in radiation~\cite{Evans:1994pj,Koike:1995jm}. This scaling relation provides the basis for understanding the low-mass tail of the PBH mass spectrum. Its applicability, however, is restricted to the vicinity of the critical point, and the dependence of the black hole mass on the perturbation amplitude far above the threshold is generally more sensitive to the initial configuration.

First-order phase transitions during inflation provide a possible origin for localized curvature perturbations on superhorizon scales. For instance, the rolling inflaton can trigger a transition in a spectator sector, producing gravitational waves with a characteristic oscillatory spectrum~\cite{An:2020fff,An:2022cce}. Such transitions can also generate curvature perturbations that source secondary gravitational waves upon horizon reentry~\cite{Barir:2022kzo,An:2023jxf}. For primordial black hole formation, a particularly interesting possibility is that spatial variations in the transition time alter the local inflationary expansion, leaving a nearly spherical curvature perturbation around an isolated nucleation site~\cite{Cembranos:2026scm,An:2026spbh}. More generally, differences in the local expansion history can arise from distinct inflationary trajectories~\cite{Nakama:2016kfq} or spatial variations in the reheating time~\cite{Kofman:2003nx}. In the $\delta N$ picture~\cite{Lyth:2005fi}, a region that undergoes nearly uniform expansion in excess of its surroundings acquires an approximately constant interior curvature perturbation. If the excess expansion falls off rapidly near the boundary, the associated radiation density perturbation is concentrated in a thin shell. We refer to such configurations as \emph{curvature bubbles}. Unlike scenarios in which a physical vacuum bubble survives inflation~\cite{Deng:2017uwc,Escriva:2023uko} or spherical domain walls~\cite{Deng:2016vzb}, we assume that only the adiabatic curvature perturbation remains in a radiation-dominated universe. 

During inflation, if the curvature perturbation is generated purely through gravitational interaction, its configuration is step function like, with constant value of $\zeta$ inside the ball and drops sharply to zero at the boundary~\cite{Nakama:2016kfq,BarrosoVarela:2026ewf}. Whereas if the curvature perturbation is generated through direct interaction with $\zeta$ has an approximately logarithmic profile~\cite{Cembranos:2026scm}. For both cases the energy density perturbation predominantly localize within a thin shell. Specifically, in this work, we consider two cases
\bea
{\rm (I):}~~\zeta_b(r) = \left\{\begin{array}{ll} \mu\ , ~&~ r < L_b ;\\ 0\ , ~&~ r > L_B  \\ \end{array}\right.  ~~ \;\; {\rm II:}~~\zeta_b(r) = \left\{\begin{array}{ll} q_\zeta \ln\left(1 + \frac{L_b -r}{\tau_N}\right)  \ , ~&~ r < L_b ;\\ 0\ , ~&~ r > L_b  \\ \end{array}\right. 
\eea
This spatial separation between the center of the perturbation and the initially overdense region leads to qualitatively different collapse dynamics. As the transition layer enters the sound horizon, radiation pressure generates inward- and outward-propagating compression waves that can steepen into relativistic shocks. The inward-propagating wave converges toward the center and may generate a sufficiently large overdensity to trigger gravitational collapse. For larger perturbation amplitudes, however, the collapsing shell itself can become trapped before the inward-propagating shock reaches the center.

An additional feature of thin-wall curvature bubbles is the development of a nonmonotonic areal radius on the initial spatial hypersurface, characteristic of type-II perturbations~\cite{Kopp:2010sh,Harada:2024juc,Uehara:2024yyp,Shimada:2024,Escriva:2025,Uehara:2025}. As the wall becomes thinner, the amplitude required to form an initial throat decreases, whereas the threshold for gravitational collapse remains finite in the thin-wall limit. Consequently, a broad range of initially type-II configurations disperses without forming black holes, highlighting the distinction between the initial spatial geometry and the dynamical outcome of gravitational collapse.

To investigate the nonlinear evolution of these configurations, we perform spherically symmetric numerical relativity simulations of a radiation fluid in a spatially flat Friedmann--Lema\^itre--Robertson--Walker (FLRW) universe. We evolve the spacetime with fCCZ4 and the radiation fluid with a shock-capturing finite-volume scheme with fixed mesh refinement (FMR)~\cite{Harten:1983,Berger:1984zza,Berger:1989a,Neilsen:2000}. We use zero shift for the step threshold and near-critical runs, and a Gamma-driver shift for long evolutions, with interior excision where needed. We measure the formation mass and estimate the asymptotic mass by extrapolating the remaining accretion with the Michel model. This approach allows us to evolve configurations containing initial throats and relativistic shocks, resolve the strongly focused region near the center, and follow the growth of the black hole after the formation of an apparent horizon.

We apply the same Gaussian smoothing of width $\sigma$ to both profiles and specify the amplitude by the resulting central curvature perturbation $\mu=\zeta_b(0)$. Smoothing serves both physical and numerical purposes. Physically, a
finite transition width models the smearing of the bubble edge over a comoving scale $\sigma$, and varying $\sigma/L_b$ measures how sensitive
collapse is to finite wall thickness. Numerically, neither a discontinuous step nor an intrinsic edge scale as small as $\tau_N/L_b\sim10^{-10}$ can be initialized directly in the superhorizon gradient expansion on a finite grid. Convolving both profiles with the same width $\sigma$ keeps the entire wall superhorizon on the initial slice, isolates the effect of the logarithmic interior gradient at matched wall thickness, and lets us approach the thin-wall limit by extrapolating $\sigma/L_b\to0$.


Our main result is the determination of the black hole mass as a function of the initial curvature amplitude over a wide range of supercritical perturbations. For both cases, we identify three distinct dynamical regimes. Close to the collapse threshold, radiation pressure removes the initial throat before the inward-propagating shock focuses at the center, and the resulting black hole exhibits the critical scaling characteristic of a radiation fluid. At intermediate amplitudes, the location of horizon formation shifts outward from the central focusing region toward the collapsing bubble wall, leading to a rapid increase in the black hole mass and a departure from the critical scaling law. At still larger amplitudes, the black hole mass approaches a plateau with no dependence on the initial curvature amplitude.

\begin{figure}[!t]
  \centering
  \includegraphics[width=\textwidth]{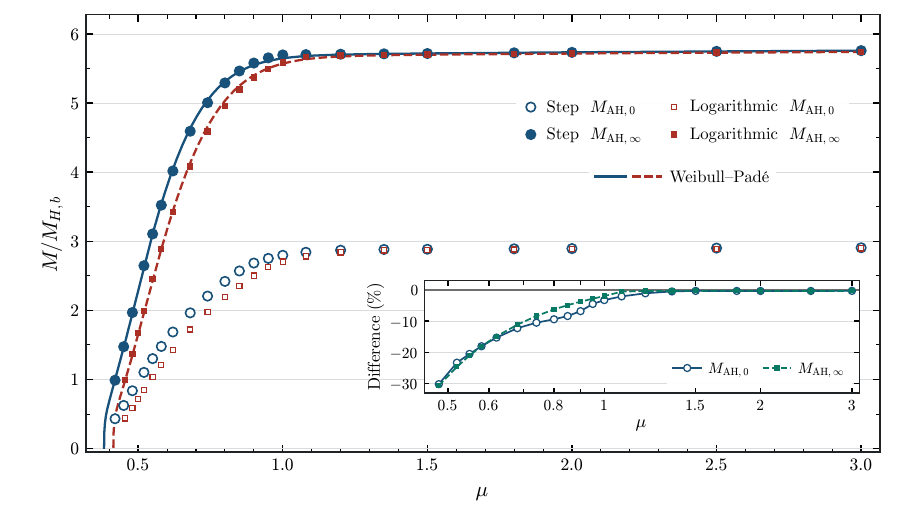}
  \caption{Formation and asymptotic masses at $\sigma/L_b=0.01$.
  Open and filled symbols denote formation and asymptotic masses, respectively,
  for the 22 runs per profile sampled in $\mu$.
  The solid (step) and dashed (logarithmic) curves are Weibull--Pad\'e fits
  to all 40 asymptotic masses per profile
  [Eq.~\eqref{eq:pair_interpolation} and table~\ref{tab:pair_fit}].
  The inset shows $(M_{\rm log}/M_{\rm step}-1)\times100\%$ at the
  20 common amplitudes.}
  \label{fig:growth_spectra}
\end{figure}

For each profile we interpolate the asymptotic mass from near-critical
collapse to the plateau using the empirical Weibull--Pad\'e formula
\begin{equation}
  \label{eq:pair_interpolation}
  \frac{M_{\mathrm{AH},\infty}}{M_{H,b}}
  \simeq (1-w)K\left(\frac{\Delta\mu}{1+\Delta\mu/\Delta\mu_s}\right)^{\gamma}
        + w(M_p + b\ln\mu),
  \quad
  w = 1 - \exp\!\left[-\left(\frac{\Delta\mu}{\Delta\mu_w}\right)^{p}\right],
\end{equation}
where $\Delta\mu=\mu-\mu_*>0$ is measured from the threshold
calibrated for each profile and $p=3/2$. Near threshold the formula
reduces to $K\Delta\mu^\gamma$. At large amplitudes it approaches
$M_p+b\ln\mu$. Once these limits are fixed, only the two transition
scales $\Delta\mu_s$ and $\Delta\mu_w$ are fitted
(table~\ref{tab:pair_fit}). The 40 points per profile extend from
$\Delta\mu\simeq2\times10^{-7}$ to $\mu=3$. The root-mean-square
relative residuals are $0.49\%$ for the step and $0.72\%$ for the
logarithmic profile
(figure~\ref{fig:full_spectrum_log}).

\begin{table}[!htbp]
  \centering\small
  \begin{tabular}{lccccccc}
    \toprule
    & \multicolumn{5}{c}{Fixed parameters}
    & \multicolumn{2}{c}{Fitted scales} \\
    \cmidrule(lr){2-6}\cmidrule(lr){7-8}
    Profile & $\mu_*$ & $K$ & $\gamma$ & $M_p$ & $b$
    & $\Delta\mu_s$ & $\Delta\mu_w$ \\
    \midrule
    Step & $0.3821337184$ & $2.9643$ & $0.35364$ & $5.6946$ & $0.05776$
    & $0.02065$ & $0.22158$ \\
    Logarithmic & $0.4142304062$ & $2.8943$ & $0.35440$ & $5.6768$ & $0.05812$
    & $0.02281$ & $0.23869$ \\
    \bottomrule
  \end{tabular}
  \caption{Parameters of Eq.~\eqref{eq:pair_interpolation} at $\sigma/L_b=0.01$.
    The quoted precision of $\mu_*$ specifies the offsets on the simulation grid.
    We fit the two limiting forms separately and vary only the last two
    columns in the full-spectrum fit (Section~\ref{subsec:res_mass_scaling}).}
  \label{tab:pair_fit}
\end{table}

Extrapolating to $\sigma/L_b=0$ at fixed intrinsic profile gives
distinct thresholds, $\mu_c\simeq0.373$ for the step and $0.407$ for
the logarithmic profile. The plateau formation masses nearly coincide.
We find $(2.79\pm0.01)\,M_{H,b}$ for the step. For the logarithmic
profile at $\mu=3$, we obtain $2.80\,M_{H,b}$ at formation and
$5.55\,M_{H,b}$ after accretion.

Finally, we investigate curvature bubbles with negative amplitudes. In contrast to certain oscillatory curvature profiles, for which sufficiently deep negative-amplitude perturbations can also lead to PBH formation~\cite{Uehara:2024yyp,Shimada:2024,Choptuik:1992jv}, we find no evidence of black hole formation for the negative-amplitude smoothed step profiles explored in our spherical simulations. The overdense component of these configurations is confined to a narrow outer shell and disperses before sufficient central focusing can occur. This difference further illustrates the importance of the spatial structure of primordial perturbations in determining their nonlinear evolution.

The remainder of this paper is organized as follows. Sections~\ref{sec:background} and~\ref{sec:numerical_setup} introduce
the initial profiles, evolution scheme and mass diagnostics.
Section~\ref{sec:numerical_result} presents the thresholds, mass
spectra, accretion tests, thin-wall extrapolations and negative steps.
Section~\ref{sec:discussion} examines the role of the bubble interior,
compaction-based threshold criteria and the comparison with
supercritical domain walls and vacuum bubbles.
Appendices~\ref{app:numerical_method} and~\ref{app:validation} give the
evolution equations and numerical checks.
Appendices~\ref{app:smoothing_universality}, \ref{app:log_bubbles}
and~\ref{app:sinc} examine alternative smoothing kernels, other
intrinsic edge scales and the $\mathrm{sinc}$ thresholds, respectively.
\section{Physics background}
\label{sec:background}

We study the nonlinear spherical collapse of superhorizon, adiabatic
curvature perturbations in a spatially flat
FLRW universe filled with a
pure radiation fluid ($p = \rho/3$, $w = 1/3$, sound speed $c_s =
1/\sqrt{3}$).

\subsection{Superhorizon curvature perturbations}
\label{subsec:compaction}

In conformal time $\eta > 0$ and comoving spherical coordinates
$(r,\theta,\varphi)$, the unperturbed flat radiation FLRW line element is
$ds_{\mathrm{bg}}^2 = a(\eta)^2(-d\eta^2 + dr^2 + r^2 d\Omega_2^2)$.
Normalizing $a(\eta_i) = 1$ at the initial slice $\eta_i > 0$, the
background fields evolve as
\begin{equation}
  \label{eq:flrw_bg}
  \begin{aligned}
    a(\eta) &= \frac{\eta}{\eta_i}, &\qquad
    H(\eta) &= \frac{1}{a(\eta)\,\eta} = \frac{\eta_i}{\eta^2}, \\
    K_{\mathrm{bg}}(\eta) &= -3H(\eta), &\qquad
    \rho_{\mathrm{bg}}(\eta) &= \frac{3 H(\eta)^2}{8\pi}.
  \end{aligned}
\end{equation}
A comoving scale $L_b$ crosses the background Hubble horizon
($a H L_b = 1$) at $\eta_b = L_b$, defining the fiducial horizon mass
\begin{equation}
  \label{eq:mhb}
  M_{H,b} \equiv \frac{1}{2 H(\eta_b)} = \frac{L_b^2}{2\eta_i}.
\end{equation}
Because $a(\eta_i) = 1$ identifies comoving length with physical length
on the initial slice, changing $\eta_i$ rescales $M_{H,b}/L_b =
L_b/(2\eta_i)$ in coordinate units, whereas dimensionless mass ratios
$M/M_{H,b}$ become independent of $\eta_i$ in the superhorizon limit
$\eta_i/L_b \to 0^+$ (more strictly, $\eta_i/\sigma \to 0^+$ for walls
of width $\sigma$). Because $M_{H,b}$ is anchored to the unperturbed
exterior scale $L_b$, it provides an amplitude-independent reference
mass so that $M/M_{H,b}$ directly tracks the physical black-hole mass at
fixed $L_b$.\footnote{This differs from the local horizon-crossing mass
$M_H(r_m) \equiv [2H(\eta_m)]^{-1} = M_{H,b}\,e^{2\zeta(r_m)}(r_m/L_b)^2$
commonly defined when the perturbed scale $a(\eta)e^{\zeta(r_m)}r_m$ at
the compaction peak $r_m$ enters the Hubble
horizon~\cite{Escriva:2021shape,Uehara:2024yyp}. For a thin step around
$r_m \simeq L_b$ with $\zeta(r_m) \simeq \mu/2$, $M_H(r_m) \sim
e^{\mu} M_{H,b}$ grows exponentially with $\mu$, whereas the areal
radius of the outer throat approaches $a(\eta_i)L_b$ ($\zeta \to 0$) in
the thin-wall limit (Section~\ref{subsec:bubble_profile}), so its
horizon-crossing mass coincides with $M_{H,b}$.}

On superhorizon scales, $\epsilon \equiv (a H L_b)^{-1} \ll 1$, a
spherically symmetric adiabatic growing mode is specified in comoving
gauge by a time-independent spatial curvature profile
$\zeta(r)$~\cite{Shibata:1999zs,Polnarev:2006aa,Musco:2018rwt}:
\begin{equation}
  \label{eq:comoving_metric}
  \gamma_{ij}\,dx^i dx^j = a(\eta)^2 e^{2\zeta(r)}\left(dr^2 + r^2
  d\Omega_2^2\right) + \mathcal{O}(\epsilon^2).
\end{equation}
The physical areal radius $R$, its unit radial derivative $\Gamma$, and
the spatial Ricci scalar $\mathcal{R}$ on the initial slice are
\begin{equation}
  \label{eq:areal_gamma_ricci}
  \begin{aligned}
    R(\eta, r) &= a(\eta) e^{\zeta(r)} r, \qquad
    \Gamma(\eta_i, r) = 1 + r\zeta'(r), \\
    \mathcal{R}(r) &= -\frac{4}{a^2 e^{2\zeta}}\left(\zeta'' +
    \frac{2}{r}\zeta' + \frac{1}{2}\zeta'^2\right),
  \end{aligned}
\end{equation}
with leading-order comoving density contrast $\delta \equiv (\rho -
\rho_{\mathrm{bg}})/\rho_{\mathrm{bg}}$ given by
\begin{equation}
  \label{eq:growing_mode_delta}
  \delta(\eta, r) = \frac{\mathcal{R}(r)}{9 H(\eta)^2} = -\frac{4}{9 (a
  H)^2 e^{2\zeta}}\left(\zeta'' + \frac{2}{r}\zeta' + \frac{1}{2}\zeta'^2\right).
\end{equation}

In general dynamical spherical symmetry, let $U \equiv n^\mu \nabla_\mu R$
denote the normal areal velocity along the future-directed hypersurface
normal $n^\mu$. The Misner--Sharp quasi-local mass~\cite{Misner:1964je} is
\begin{equation}
  \label{eq:ms_mass}
  M_{\mathrm{MS}}(\eta, r) = \frac{R}{2}\left(1 - \Gamma^2 + U^2\right).
\end{equation}
Matching against the homogeneous background mass $M_{\mathrm{bg}}(\eta, r)
= \frac{4\pi}{3}\rho_{\mathrm{bg}}(\eta) R^3 = \frac{1}{2}H^2 R^3$ at
equal areal radius $R$, the mass-excess compaction
function~\cite{Shibata:1999zs,Harada:2013epa,Harada:2015yda,Harada:2023ffg}
reads
\begin{equation}
  \label{eq:compaction_sh}
  \begin{aligned}
    \mathcal{C}(\eta, r) &\equiv \frac{2\bigl[M_{\mathrm{MS}}(\eta, r) -
    M_{\mathrm{bg}}(\eta, r)\bigr]}{R(\eta, r)}
    = \bigl(1 - \Gamma^2 + U^2\bigr) - H^2 R^2 \\
    &\xrightarrow{\epsilon\to 0}
    \frac{2}{3}\Bigl[1 - \bigl(1 + r\zeta'(r)\bigr)^2\Bigr].
  \end{aligned}
\end{equation}
On a dynamical
future apparent horizon ($U + \Gamma = 0$ with $U - \Gamma < 0$),
$2M_{\mathrm{MS}}/R_{\mathrm{AH}} = 1$ and hence
$\mathcal{C}_{\mathrm{AH}} = 1 - H^2 R_{\mathrm{AH}}^2 < 1$. Constant
shifts $\zeta(r) \mapsto \zeta(r) + \zeta_0$ uniformly rescale the local
spatial metric without altering $r\zeta'(r)$ or $\mathcal{C}$.

\subsection{Logarithmic and step profiles}
\label{subsec:bubble_profile}

\begin{figure}[tbp]
  \centering
  \subfloat[]{\label{fig:bubble_shapes_a}%
    \includegraphics[width=0.488\textwidth]{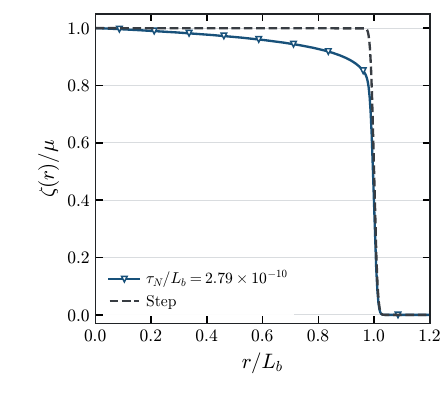}}%
  \hfill
  \subfloat[]{\label{fig:bubble_shapes_b}%
    \includegraphics[width=0.488\textwidth]{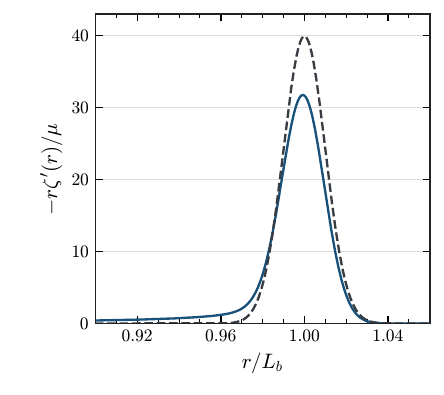}}
  \caption{The logarithmic profile at $\tau_N/L_b\simeq2.79\times10^{-10}$
    and its step limit (dashed), both at $\sigma/L_b=0.01$.
    (a)~Normalized curvature. (b)~Radial gradient term in $\Gamma$
    near the wall.}
  \label{fig:bubble_shapes}
\end{figure}

We describe a spherical curvature bubble by its comoving radius
$L_b$ and an intrinsic edge scale $\tau_N>0$. Before smoothing,
the curvature profile vanishes continuously at the edge,
\begin{equation}
  \label{eq:log_profile}
  \zeta_{\rm raw}(r)=
  \begin{cases}
    q_\zeta\ln\!\left(1+\dfrac{L_b-r}{\tau_N}\right), & 0\le r<L_b,\\
    0, & r\ge L_b .
  \end{cases}
\end{equation}
The interior derivative is $-q_\zeta/(L_b-r+\tau_N)$.
The scale $\tau_N$ thus limits the slope at the edge. A separate
three-dimensional Gaussian convolution of comoving width $\sigma$
smooths both the edge and the cusp at the origin. We adjust the
overall factor $q_\zeta$ to fix the central amplitude after smoothing,
\begin{equation}
  \label{eq:bubble_normalization}
  \zeta(r)=(G_\sigma * \zeta_{\rm raw})(r),\qquad \mu=\zeta(0).
\end{equation}
At fixed $r/L_b<1$, the ratio $\zeta_{\rm raw}(r)/\zeta_{\rm raw}(0)$
approaches unity as $\tau_N/L_b\to0^+$. The approach is slow and
the leading correction is $\ln(1-r/L_b)/\ln(1+L_b/\tau_N)$.
A measurable interior gradient can therefore persist even when
$\tau_N\ll\sigma$ (figure~\ref{fig:bubble_shapes}). Reducing $\sigma$
at fixed $\tau_N$ removes the smoothing but retains this gradient.
Taking $\tau_N/L_b\to0^+$ at fixed $\mu$ and $\sigma/L_b>0$ gives
the Gaussian-smoothed step
\begin{equation}
  \label{eq:smoothed_step}
  \zeta(r) = \mu\,\frac{F_\sigma(r)}{F_\sigma(0)}, \qquad
  F_\sigma(\mathbf{x}) \equiv \int_{|\mathbf{y}| < L_b} \frac{e^{-|\mathbf{x} -
  \mathbf{y}|^2/(2\sigma^2)}}{(2\pi\sigma^2)^{3/2}}\,d^3 y,
\end{equation}
with closed-form radial kernel
\begin{equation}
  \label{eq:f_sigma_exact}
  \begin{aligned}
    F_\sigma(r) &= \frac{1}{2}\left[\mathrm{erfc}\!\left(\frac{r -
      L_b}{\sqrt{2}\sigma}\right) - \mathrm{erfc}\!\left(\frac{r +
    L_b}{\sqrt{2}\sigma}\right)\right] \\
    &\quad +
    \frac{\sigma}{\sqrt{2\pi}\,r}\left(e^{-\frac{(r+L_b)^2}{2\sigma^2}}
    - e^{-\frac{(r-L_b)^2}{2\sigma^2}}\right).
  \end{aligned}
\end{equation}

In the thin-wall regime $\sigma/L_b \ll 1$, $F_\sigma(0) \to 1$ and the
radial gradient concentrates around $r = L_b$ as
\begin{equation}
  \label{eq:thin_wall_deriv}
  \zeta'(r) \simeq
  -\frac{\mu}{\sqrt{2\pi}\,\sigma}\,\exp\!\left[-\frac{(r -
  L_b)^2}{2\sigma^2}\right]
  \qquad (\sigma/L_b \ll 1,\ r \sim L_b).
\end{equation}
For a positive step the interior has $\zeta\simeq\mu$ and nearly
the background density. Equation~\eqref{eq:growing_mode_delta} gives
an overdense layer just inside the wall and an adjacent underdense
layer outside it.

We take the thin-wall limit in the order $\eta_i/\sigma\to0^+$ followed
by $\sigma/L_b\to0^+$. This keeps the entire wall in the long-wavelength
regime on the initial slice without requiring an evolution from
exactly discontinuous data. Appendix~\ref{app:smoothing_universality}
compares Gaussian, $\tanh$ and compact septic smoothing at matched
derivative variance $\sigma_{\mathrm{eff}}^2\equiv\mathrm{Var}[-\zeta'/\mu]$.

\paragraph{Initial throat.}
For a thin Gaussian step, Eq.~\eqref{eq:thin_wall_deriv} implies that
$\Gamma(\eta_i,r)=1+r\zeta'(r)$ changes sign twice near the wall
above $\mu_{\mathrm{I/II}}\simeq\sqrt{2\pi}\,\sigma/L_b$.
The initial areal radius has a local maximum at $r_-$ and a local
minimum at $r_+$, the outer throat. At fixed $\mu>0$, solving
$\Gamma(\eta_i,r_+)=0$ gives
\begin{equation}
  \label{eq:throat_lock}
  r_+(\mu) = L_b + \sigma\sqrt{2\ln\frac{\mu L_b}{\sqrt{2\pi}\,\sigma}}
    + \mathcal{O}(\sigma), \qquad \zeta(r_+) \to 0.
\end{equation}
Hence $R(\eta_i,r_+)/[a(\eta_i)L_b]\to1$ in the thin-wall limit.

\section{Numerical setup}
\label{sec:numerical_setup}

Under exact $\mathrm{SO}(3)$ spherical symmetry, the $3+1$ Einstein--fluid
equations reduce to an effective $1+1$ system in conformal time and
spherical coordinates $(\eta, r)$, which we evolve using
fixed mesh refinement (FMR) to resolve thin walls, shocks, and
post-trapping infall. This section summarizes the formulation,
discretization, and mass observables; Appendix~\ref{app:numerical_method}
collects the explicit equations, initial-data solution, and
diagnostics.

\subsection{The \texorpdfstring{\texttt{fCCZ4}}{fCCZ4} evolution system}
\label{subsec:setup_formulation}

\paragraph{Eulerian formulation.}
We evolve the spacetime and radiation fluid in the Eulerian
reference-metric conformal covariant Z4 formulation
(\texttt{fCCZ4})~\cite{Brown:2009dd,Baumgarte:2012xy,Alic:2011gg,Alic:2013xsa,Sanchis-Gual:2014ewa}
with a flat spherical reference metric and conformal time $\eta$. Unlike
standard comoving Misner--Sharp coordinates---which develop a formal
singularity at throat extrema ($\Gamma = 0$) unless auxiliary slicing
variables are introduced~\cite{Misner:1964je,Niemeyer:1999ak,Musco:2012au,Escriva:2025ms}---our
background-subtracted Eulerian variables traverse non-monotonic areal
radii smoothly without coordinate pathologies. Combined with
shock-capturing finite volumes for the fluid, the scheme also avoids
the Gibbs oscillations that affect global spectral methods across thin
shocks.

\paragraph{Gauge and constraint damping.}
All evolutions use $\Theta$-coupled $1+\log$ slicing and
Hubble-scaled constraint damping [Eqs.~\eqref{eq:lapse_slicing}
and~\eqref{eq:hubble_kappa1}]~\cite{Uehara:2024yyp,Ning:2026}.
The normalized lapse $A=\alpha/a$ and radial shift $\beta^r$ remain
unity and zero in unperturbed FLRW. For both profiles the paired threshold
searches and near-critical runs use zero shift. To control coordinate
stretching near the horizon during prolonged accretion, we evolve
the long runs with a Gamma-driver shift~\cite{Alcubierre:2002kk}
from the initial slice. At large amplitudes we excise the central
region after trapping (Appendix~\ref{app:excision}).

\paragraph{Initial data and mass normalization.}
We solve the nonlinear Hamiltonian and momentum constraints analytically
on a superhorizon slice with $a(\eta_i)=1$ and $v^r=0$
[Eq.~\eqref{eq:id_constraints}]. For both spectra at $\sigma/L_b=0.01$
we set $\eta_i/L_b=2.5\times10^{-5}$, so $M_{H,b}=20000\,L_b$.
The same ratio $\eta_i/\sigma_{\rm eff}=2.5\times10^{-3}$ applies to
the thin-step threshold and plateau scans, with masses expressed in
units of the corresponding $M_{H,b}$ at each width
(Appendices~\ref{app:threshold_tests} and~\ref{app:plateau_universality}).

For the ten-width threshold comparison both profiles use zero shift,
with $\eta_i=0.0025\sigma$ for $\sigma/L_b\le0.03$ and
$\eta_i=0.00025L_b$ for $\sigma/L_b\ge0.05$.
The separate
five-width mass scan of
logarithmic profiles uses $\eta_i/L_b=2.5\times10^{-4}$ and the Gamma-driver
throughout (Appendix~\ref{app:log_bubbles}).

\subsection{Numerical discretization}
\label{subsec:setup_fmr}

Thin bubble walls launch relativistic compression waves that steepen into
shocks even below the collapse threshold, requiring shock-capturing
hydrodynamics alongside high-order geometry integration. We solve the
radial Valencia equations~\eqref{eq:valencia_radial} with conservative
spherical-shell finite volumes, HLLE fluxes~\cite{Harten:1983,Einfeldt:1988},
and shock-selective MUSCL reconstruction~\cite{vanLeer:1977}. The
geometry is integrated using fourth-order centered finite differences
with sixth-order Kreiss--Oliger dissipation ($\sigma_{\mathrm{KO}} = 0.6$),
and both fluid and geometry advance synchronously at every stage of a
fourth-order Runge--Kutta (RK4) step ($C_{\mathrm{CFL}} = 0.20$).

We impose stationary FLRW data at a fixed outer boundary, typically
$r_{\max}=14\text{--}18\,L_b$. To keep the collapse region causally
isolated, we extend the domain at fixed coarse spacing to $35\,L_b$ for
deep voids and to $21\text{--}42\,L_b$ for the long Gamma-driver runs
(Appendix~\ref{app:paired}). Our FMR hierarchy
uses up to three grid levels with Berger--Oliger time subcycling and
Berger--Colella refluxing~\cite{Berger:1984zza,Berger:1989a}. The first
refined patch encloses the bubble wall. Where needed, a second patch
covers the central core or a band around the wall and outer throat (Appendix~\ref{app:numerics}).

\subsection{Horizon mass observables}
\label{subsec:setup_observables}

We follow the outermost sphere with $\Theta_+=0$ and $\Theta_-<0$,
recording its mass $M_{\mathrm{AH},0}$ and the background cosmic time
$t_{\mathrm{form}}$ at first detection. For the mass spectrum we seek
the late-time limit under continued radiation domination,
\begin{equation}
  \label{eq:mah_limit}
  M_{\mathrm{AH},\infty}=\lim_{t\to\infty}M_{\mathrm{AH}}(t),
  \qquad t=\frac{\eta^2}{2\eta_i}.
\end{equation}
In spherical symmetry $1-2M_{\mathrm{MS}}/R=\nabla_aR\nabla^aR$ is a
scalar. On the outer future marginally trapped tube the mass of each
symmetry sphere is therefore $R/2$. If this mass tends to a finite
limit, any two foliations reaching the same late end of that tube
give the same limit. Their finite-time cuts can differ, and so can
estimates obtained by extrapolating from those cuts. Our two gauges
vary the radial shift at fixed slicing condition. We test their overlap
and the accretion extrapolation separately in
Section~\ref{subsec:res_accretion_epoch}.

We quantify accretion between samples using the radiation-era
law~\cite{Zeldovich:1967,Escriva:2020sim,Escriva:2021shape,Ning:2026}
\begin{equation}
  \label{eq:flrw_accretion}
  \frac{\mathrm d M}{\mathrm dt}
  =4\pi F(2M)^2\rho_{\mathrm{bg}}(t)=\frac{3F M^2}{2t^2},
  \qquad F_{\mathrm{eff}}=\frac{2}{3}\frac{\Delta(1/M)}{\Delta(1/t)} .
\end{equation}
We use the simulated mass through the matching time $t_m$. Integrating
the remaining tail at the steady radiation efficiency
$F_{\mathrm{Michel}}=2\sqrt{3}$~\cite{Michel:1972,Babichev:2018rad} gives
\begin{equation}
  \label{eq:mah_inf_extrap}
  M_{\mathrm{AH},\infty}\simeq
  \frac{M_{\mathrm{AH}}(t_m)}
       {1-3F_{\mathrm{Michel}}M_{\mathrm{AH}}(t_m)/(2t_m)},
  \qquad t_m/M_{H,b}=(\eta_m/L_b)^2 .
\end{equation}

\section{Numerical results}
\label{sec:numerical_result}

We compare the logarithmic profile with $\tau_N/L_b\simeq2.79\times10^{-10}$
and its step limit. Section~\ref{subsec:res_threshold} establishes how their
collapse thresholds vary with the smoothing width. At $\sigma/L_b=0.01$,
Section~\ref{subsec:res_mass_scaling} compares the masses at equal
central amplitude and at equal distance above each threshold, then
locates the transition to outer-throat bifurcation.
Section~\ref{subsec:res_accretion_epoch}
examines how accretion changes these spectra and how accurately the
late masses can be inferred. Section~\ref{subsec:res_thinwall_plateau}
returns to the width dependence of the plateau and the geometry of first
trapping. Section~\ref{subsec:res_negative} considers negative steps.
Appendix~\ref{app:log_bubbles} extends the comparison to other edge scales.

\subsection{Collapse thresholds and smoothing width}
\label{subsec:res_threshold}
\begin{figure}[tbp]
  \centering
  \subfloat[]{\label{fig:threshold_by_width_a}%
    \includegraphics[width=0.488\textwidth]{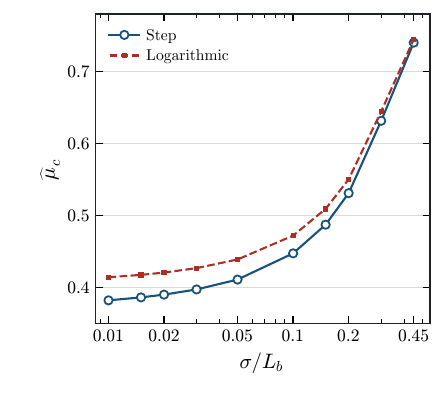}}%
  \hfill
  \subfloat[]{\label{fig:threshold_by_width_b}%
    \includegraphics[width=0.488\textwidth]{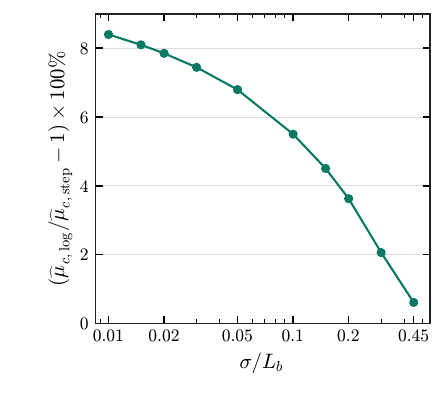}}
  \caption{Zero-shift thresholds for the step and logarithmic profiles.
  (a)~Bracket midpoints at ten common smoothing widths.
  (b)~Excess of the logarithmic threshold relative to the step.
  Both panels use the deep-grid pair at $\sigma/L_b=0.01$.}
  \label{fig:threshold_by_width}
\end{figure}

We use the midpoint $\widehat\mu_c$ of the fixed-grid collapse
bracket for each profile. The logarithmic threshold exceeds the step
threshold at all ten widths (figure~\ref{fig:threshold_by_width}).
The relative difference decreases monotonically as the smoothing
broadens, from $8.4\%$ at $\sigma/L_b=0.01$ to $3.6\%$ at $0.20$
and $0.61\%$ at $0.45$. The two thresholds are closest where
smoothing extends well into the bubble interior.

On the deep zero-shift grid at $\sigma/L_b=0.01$, the bracket midpoints
and two-sided calibrated critical thresholds used to define $\Delta\mu$
are (Appendix~\ref{app:threshold_tests})
\begin{equation}
  \label{eq:s001_thresholds}
  \begin{aligned}
    \widehat\mu_c^{\mathrm{step}} &= 0.38213366 \pm 8.54\times10^{-8}, &\qquad
    \widehat\mu_c^{\mathrm{log}} &= 0.41423035 \pm 8.54\times10^{-8}, \\
    \mu_*^{\mathrm{step}} &= 0.3821337184, &\qquad
    \mu_*^{\mathrm{log}} &= 0.4142304062.
  \end{aligned}
\end{equation}
The listed digits specify offsets on this grid.

\paragraph{Thin-wall limits.}
Using the five narrowest walls ($0.01\le\sigma/L_b\le0.05$) from the
zero-shift threshold scans (Appendix~\ref{app:threshold_tests}) gives
\begin{equation}
  \label{eq:muc_ordered_limit}
  \begin{gathered}
    \mu_c(0^+) \equiv \lim_{\sigma/L_b\to 0^+}\lim_{\eta_i/\sigma\to 0^+}
    \mu_c(\sigma/L_b;\eta_i/\sigma), \\
    \mu_c^{\mathrm{step}}(0^+) \simeq 0.373 \pm 0.001, \qquad
    \mu_c^{\mathrm{log}}(0^+) \simeq 0.4074 \pm 0.0003,
  \end{gathered}
\end{equation}
where the uncertainties summarize the spread across the three
extrapolation forms in Appendix~\ref{app:threshold_universality} (for
the logarithmic profile at fixed $\tau_N/L_b\simeq2.79\times10^{-10}$,
the quadratic, logarithmic and power-law fits yield $0.40770$,
$0.40721$ and $0.40713$, respectively). For the step, changing the
smoothing from Gaussian to $\tanh$ or compact septic at fixed fit form
shifts the intercept by a smaller amount.
Section~\ref{subsec:discussion_compaction} compares the two profiles
using the linear compaction at threshold.

\subsection{Formation and asymptotic mass spectra}
\label{subsec:res_mass_scaling}

For each profile we measure the formation mass and estimate the
asymptotic mass at 40 amplitudes. We compare 22 runs sampled in $\mu$
and 18 at matched nominal offsets. We use the actual
$\Delta\mu=\mu-\mu_*$ for the mass plots and fits.

\paragraph{At fixed amplitude.}
At $\mu=0.58$ the logarithmic profile gives a formation mass of
$1.212\,M_{H,b}$ compared with $1.478\,M_{H,b}$ for the step.
After accretion the estimates are $2.888$ and $3.523\,M_{H,b}$,
respectively. The relative deficit is $18\%$ in both cases
(figure~\ref{fig:growth_spectra}). It decreases rapidly as the
spectra flatten. At every sampled amplitude from $1.5$ to $3$
the two profiles agree to within $0.34\%$ in both masses.
Doubling the amplitude over this interval changes each mass by
less than $1\%$.

\begin{figure}[tbp]
  \centering
  \subfloat[]{\label{fig:pair_offsets_a}%
    \includegraphics[width=0.488\textwidth]{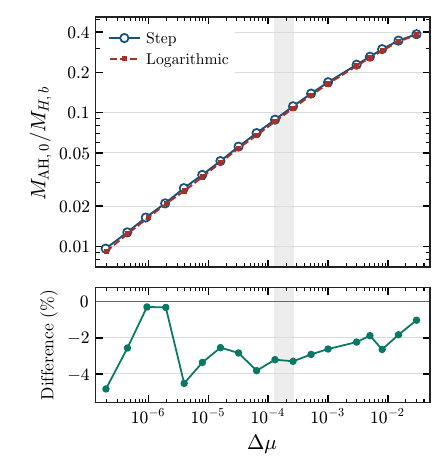}}%
  \hfill
  \subfloat[]{\label{fig:pair_offsets_b}%
    \includegraphics[width=0.488\textwidth]{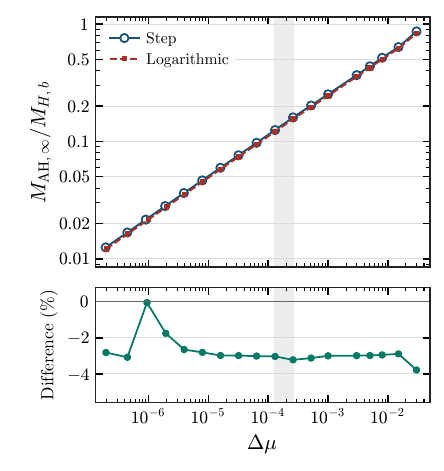}}
  \caption{Masses at the 18 common nominal offsets for
  $\sigma/L_b=0.01$, plotted against the calibrated $\Delta\mu=\mu-\mu_*$,
  with (a)~formation and (b)~asymptotic masses. The lower panels show
  the relative difference defined in figure~\ref{fig:growth_spectra}. The
  shaded interval $[1.3\times10^{-4},\,2.6\times10^{-4}]$ separates
  zero-shift runs (left) from Gamma-driver runs
  (right).}
  \label{fig:pair_offsets}
\end{figure}

\paragraph{At matched offsets.}
The two spectra nearly coincide
(figure~\ref{fig:pair_offsets}). From $1.6\times10^{-5}$ to $0.015$
the logarithmic profile gives asymptotic masses $2.9$--$3.2\%$
below the step values. The smaller difference near $10^{-6}$
arises because the preliminary bracket midpoints used to select the sample
amplitudes differ slightly from the calibrated $\mu_*$.
At the same nominal offset the step then lies closer to collapse.

\begin{figure}[tbp]
  \centering
  \includegraphics[width=\textwidth]{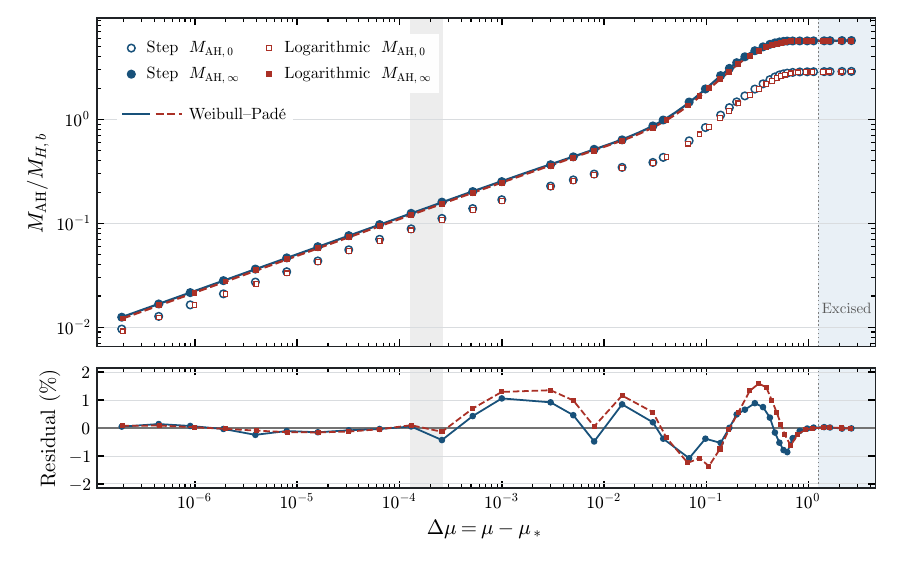}
  \caption{All 40 formation (open symbols) and asymptotic (filled symbols)
    masses per profile at $\sigma/L_b=0.01$ plotted against each profile's
    calibrated distance to threshold $\Delta\mu=\mu-\mu_*$
    [Eq.~\eqref{eq:s001_thresholds}; $\mu_*^{\mathrm{step}}\ne\mu_*^{\mathrm{log}}$],
    together with the two-parameter Weibull--Pad\'e fits
    [Eq.~\eqref{eq:pair_interpolation} and table~\ref{tab:pair_fit}].
    The bottom panel shows the relative fit residuals across the full
    40-point spectra. The gray band $[1.3\times10^{-4},\,2.6\times10^{-4}]$
    separates zero-shift runs (left) from Gamma-driver runs (right);
    the four largest amplitudes per profile ($\mu\in\{1.8,2.0,2.5,3.0\}$,
    shaded band to the right of the vertical dotted line at
    $\Delta\mu=1.25$) use horizon excision after first trapping
    (Appendix~\ref{app:excision}).}
  \label{fig:full_spectrum_log}
\end{figure}

\paragraph{Full-spectrum fits.}
We calibrate Eq.~\eqref{eq:pair_interpolation} separately for each
profile at $\sigma/L_b=0.01$. We fix $\mu_*$ to the values in
Eq.~\eqref{eq:s001_thresholds}, determine $(K,\gamma)$ from the ten
asymptotic masses closest to threshold and fit $(M_p,b)$ to the seven
points at $1.2\le\mu\le3$. With $p=3/2$, we then minimize the sum of
squared relative residuals over all 40 points with respect to
$(\Delta\mu_s,\Delta\mu_w)$ (table~\ref{tab:pair_fit}).
Figure~\ref{fig:full_spectrum_log} shows the same fits as
figure~\ref{fig:growth_spectra} against $\Delta\mu$, including the
near-critical points. The largest absolute relative residuals are
$1.08\%$ for the step and $1.60\%$ for the logarithmic profile.
Appendix~\ref{app:paired} tests the sensitivity to the interpolation
and the choice of free parameters. Across the parameters summarized in
table~\ref{tab:pair_fit}, the absolute thresholds carry an $\mathcal{O}(10^{-4})$
grid-discretization shift and varying $\mu_*$ across the fixed-grid
brackets spans $\gamma\in[0.347,0.378]$ (Appendix~\ref{app:threshold_tests}),
while the late-time accretion tail introduces an uncertainty of about
$0.85\text{--}0.88\%$ in plateau $M_{\mathrm{AH},\infty}$ and $\sim 3\%$ in
$b$ (Section~\ref{subsec:res_accretion_epoch}).

\paragraph{Two-sided critical scaling.}
Above threshold we fit the ten zero-shift asymptotic masses to
$M_{\mathrm{AH},\infty}/M_{H,b}=K\,\Delta\mu^\gamma$.
Below threshold we measure the peak central density during the
bounce, with $\rho_b=\rho_{\mathrm{bg}}(\eta_b)$. Continuous
self-similarity predicts the same exponent for the density scale
\begin{equation}
  \label{eq:subcrit_rho_scaling}
  (\rho_{\max}/\rho_b)^{-1/2}\propto(\mu_*-\mu)^\gamma
\end{equation}
and the final mass~\cite{Evans:1994pj,Koike:1995jm,Gundlach:2007gc}.
Table~\ref{tab:s001_gamma_windows} summarizes the fitted exponents
across two-sided windows for both profiles: the asymptotic masses and
the narrowest density windows lie close to the radiation-fluid value
$\gamma=0.3558$~\cite{Koike:1995jm}, whereas the formation masses give
shallower slopes near $0.34$. Local two-point slopes fluctuate along
the mass branch [figure~\ref{fig:s001_twosided_gamma}(b)]; calibration
and window sensitivity are detailed in Appendix~\ref{app:threshold_tests}.

\begin{table}[tbp]
  \centering\small
  \begin{tabular}{lccc}
    \toprule
    Observable & $|\mu-\mu_*|_{\max}$ & Step & Logarithmic \\
    \midrule
    $M_{\mathrm{AH},0}$ & $1.30\times10^{-4}$ & $0.3418$ (11) & $0.3431$ (13)\\
    $M_{\mathrm{AH},\infty}$ & $1.30\times10^{-4}$ & $0.3536$ (10) & $0.3544$ (10)\\
      & $1.60\times10^{-5}$ & $0.3543$ (7) & $0.3550$ (7)\\
    $(\rho_{\max}/\rho_b)^{-1/2}$ & $1.001\times10^{-4}$ & $0.3501$ (12) & $0.3498$ (10)\\
      & $4.06\times10^{-6}$ & $0.3543$ (8) & $0.3536$ (6)\\
    \bottomrule
  \end{tabular}
  \caption{Critical-scaling slopes at fixed $\mu_*$ for $\sigma/L_b=0.01$.
    Each fit starts at the closest available point. Upper offsets are
    rounded; parentheses give the sample size.}
  \label{tab:s001_gamma_windows}
\end{table}

\begin{figure}[tbp]
  \centering
  \subfloat[]{\label{fig:s001_twosided_gamma_a}%
    \includegraphics[width=0.488\textwidth]{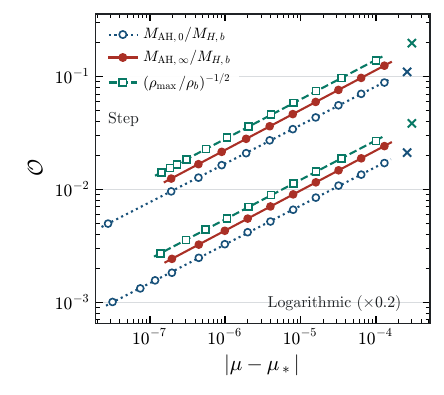}}%
  \hfill
  \subfloat[]{\label{fig:s001_twosided_gamma_b}%
    \includegraphics[width=0.488\textwidth]{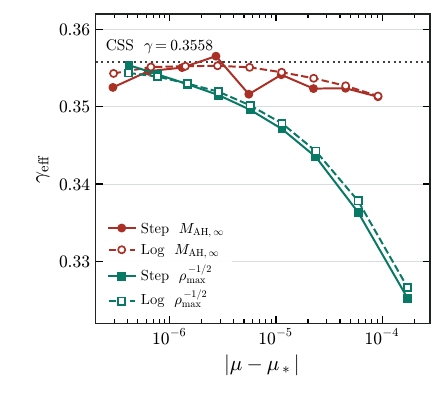}}
  \caption{Critical scaling at $\sigma/L_b=0.01$ on the deep zero-shift grid.
  (a)~Power-law fits at fixed $\mu_*$ to the two masses and the
  subcritical density scale. Logarithmic-profile values are multiplied by
  $0.2$. Crosses lie outside the fit windows.
  (b)~Slopes between adjacent production points in log space, plotted
  at their geometric-mean distance to threshold. The dotted line
  marks $\gamma=0.3558$~\cite{Koike:1995jm}.}
  \label{fig:s001_twosided_gamma}
\end{figure}

\begin{figure}[tbp]
  \centering
  \includegraphics[width=\textwidth]{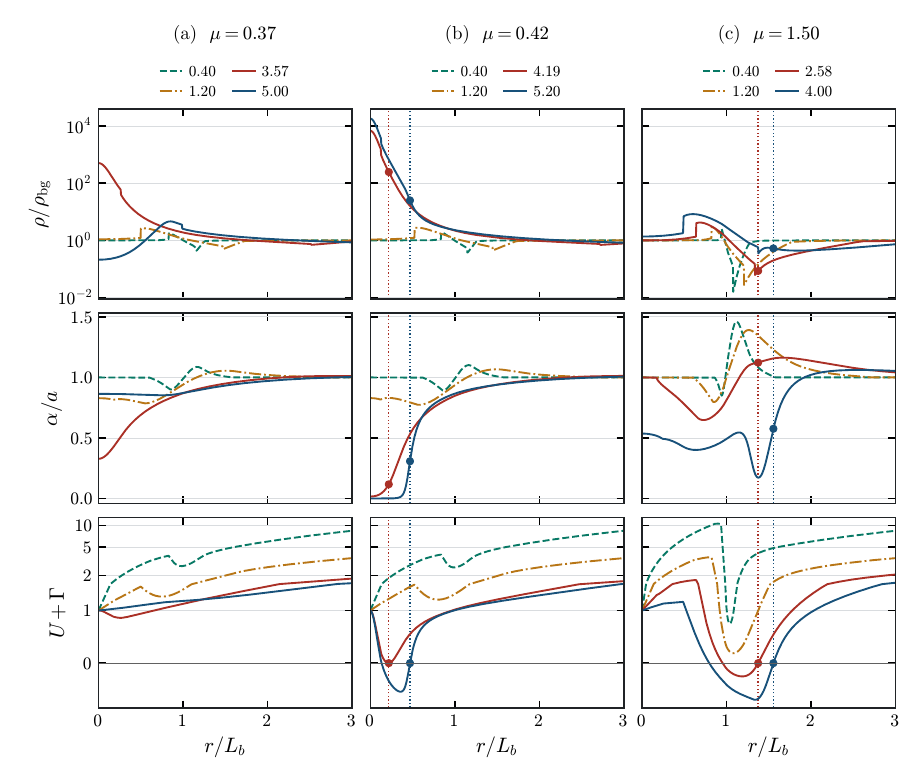}
  \caption{Zero-shift evolution of steps at $\sigma/L_b=0.01$.
  Columns show (a)~dispersal, (b)~central collapse and (c)~collapse
  at the outer throat. Legends give $\eta/L_b$. The red curves mark
  the central bounce in (a) and first trapping in (b,c). Dots and
  vertical lines locate the future horizon on each trapped slice.
  The bottom row uses a linear scale for $|U+\Gamma|\le1.5$.}
  \label{fig:step_profiles}
\end{figure}

\paragraph{Where does trapping begin?}
Figure~\ref{fig:step_profiles} follows three steps at the same width
as the spectra. At $\mu=0.37$ the inward compression wave focuses
near the origin and rebounds. At $\mu=0.42$ the wave instead produces
a central black hole at $\eta=4.19\,L_b$. By first trapping the
central density is about $6800$ times the background density.
At $\mu=1.50$ the horizon appears much earlier, at $\eta=2.58\,L_b$
near the outer throat ($r/L_b=1.37$ on the zero-shift slice, versus
$r/L_b=0.22$ for central collapse at $\mu=0.42$); at that instant the
inward compression shock is still only at $r/L_b\simeq 0.69$, leaving
the central density within $0.001\%$ of the background.

\begin{figure}[tbp]
  \centering
  \subfloat[]{\label{fig:trapping_radius}%
    \includegraphics[width=0.488\textwidth]{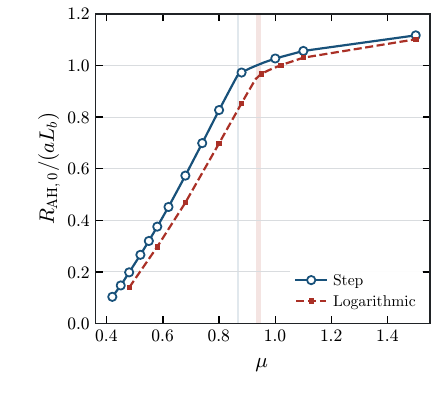}}%
  \hfill
  \subfloat[]{\label{fig:trapping_throat}%
    \includegraphics[width=0.488\textwidth]{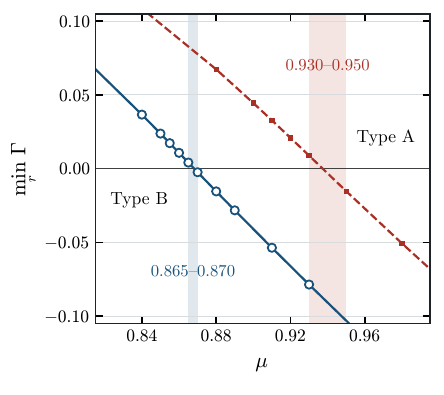}}
  \caption{First trapping and throat survival at $\sigma/L_b=0.01$.
  (a)~Areal radius at first trapping in units of $aL_b$ at that time.
  (b)~Minimum of $\Gamma$ on the same slice, enlarged around the
  transitions. Shading spans the adjacent type-A and type-B samples.
  Both zero-shift scans use $r_{\max}=10\,L_b$, $N_0=2048$ and
  fourfold refinement at $r<2.5\,L_b$.}
  \label{fig:trapping_transition}
\end{figure}

\FloatBarrier
Figure~\ref{fig:trapping_transition} traces the transition between
these cases. As $\mu$ increases, the areal radius at first trapping
grows and the inward wave triggers collapse before reaching the center.
For the step, the central density at first trapping falls from $819$
to $7.8$ times the background as $\mu$ increases from $0.55$ to $0.58$.
Both cases remain type~A. The initial throat has already disappeared
by first trapping.

Only at larger amplitudes does the outer throat survive until first
trapping ($\min_r\Gamma<0$). The two null expansions then vanish
together at the throat, producing a type-B bifurcation~\cite{Uehara:2024yyp}.
At first detection all type-B horizons in this scan have
$|\Gamma|<0.002$. The zero-shift data bracket the A/B transition at $0.865<\mu<0.870$
for the step and $0.930<\mu<0.950$ for the logarithmic profile.
For both profiles the areal radius at first trapping is close to
$0.96\,aL_b$ across the transition.

\FloatBarrier
\subsection{Accretion and the accuracy of the asymptotic masses}
\label{subsec:res_accretion_epoch}

\paragraph{Matching time.}
The shortest and longest accretion histories require different
matching times. Slice stretching affects the smallest holes well
before $\eta=5.4\,L_b$. Of the ten zero-shift runs per profile we
therefore match the six closest to threshold at
$t_m-t_{\rm form}=65\,M_{\mathrm{AH},0}$ and the other four at
$\eta_m=5.4\,L_b$. The remaining 30 runs use the Gamma-driver from
the initial slice. At their smallest nominal offset,
$2.6\times10^{-4}$, the two shifts give asymptotic estimates within
$0.62\%$ on matched grids. Appendix~\ref{app:paired} tests this
choice and specifies the late matching times.

The two collapse sites in figure~\ref{fig:step_profiles} have
different accretion histories. By $\eta=5.4\,L_b$ the central hole
at $\mu=0.42$ has grown by $88\%$, compared with $11\%$ for the
throat case at $\mu=1.50$ on the finest zero-shift grid
(Appendix~\ref{app:fmr_constraints}). On the plateau the accretion
rate takes longer to recover. At $\mu=3$, matching at $5.4\,L_b$
would give $7.51$ and $7.47\,M_{H,b}$ for the step and logarithmic
profile. Evolving to $24\,L_b$ before matching gives $5.76$ and
$5.74\,M_{H,b}$. The early match overestimates both by about $30\%$.

\paragraph{Growth and the remaining tail.}
At $\mu=0.58$ accretion multiplies the mass by $2.38$ for both
profiles. On the plateau the factor settles near $1.98$
(figure~\ref{fig:pair_accretion}(a) in Appendix~\ref{app:paired}). For $1.2\le\mu\le3$ the simulated
mass at $24\,L_b$ accounts for about $95.1\%$ of the Michel estimate.
Continuing the last measured efficiency instead raises each estimate
by $0.85$--$0.88\%$. This sensitivity exceeds the difference between
profiles at $\mu=3$. The data support a common approximate mass scale,
but do not resolve a physical splitting of the asymptotic masses.

\paragraph{Plateau slope sensitivity.}
At $\sigma/L_b=0.01$, fitting $M_{\mathrm{AH},\infty}/M_{H,b}$ linearly
in $\ln\mu$ at the seven points from $1.2$ to $3$ already gives small
slopes ($0.0578$ for the step and $0.0581$ for the logarithmic profile).
Replacing $F_{\mathrm{Michel}}$ with the last measured efficiency raises
them to $0.0595$ and $0.0599$, a change of about $3\%$ from a
sub-percent shift in plateau mass. We turn to the implications of this
shallow plateau branch for primordial black hole mass functions in
Section~\ref{subsec:pbh_mass_function}.

\subsection{Profile dependence of the thin-wall mass plateau}
\label{subsec:res_thinwall_plateau}

We now vary the width and return to $M_{\mathrm{AH},0}$. The step has full accretion spectra at only two widths,
$\sigma/L_b=0.01$ and $0.05$.
Holding $\eta_i/\sigma = 2.5\times 10^{-3}$ fixed, the Gaussian sequence
reaches $\sigma/L_b = 0.0075$ at both $\mu = 1.5$ and $\mu = 2.5$ with
nearly identical formation masses of $2.865$ and $2.875\,M_{H,b}$,
respectively, and drops further to $2.842\,M_{H,b}$ at
$\sigma/L_b = 0.005$ ($\mu = 1.5$). Quadratic extrapolations over
$\sigma/L_b \le 0.02$ yield the same thin-wall intercept,
$2.796\,M_{H,b}$, at both amplitudes
(Appendix~\ref{app:plateau_universality}).

\paragraph{Formation at the outer throat.}
Our horizon finder registers a future apparent horizon on the first
slice with $\Theta_+ = 0$ and $\Theta_- < 0$. To check how closely
the mass at detection approximates the bifurcation mass, we track
the roots of $\Theta_\pm=0$ nearest the outer throat as they
exchange radial ordering
(table~\ref{tab:bifurcation}). At first detection in the $\mu = 1.5$,
$\sigma/L_b = 0.05$ run, their radial separation is only
$4.6\times 10^{-4}\,L_b$---less than a single fine grid cell---justifying
$M_{\mathrm{AH},0}$ as an accurate estimator of the bifurcation mass
$R_{\mathrm{bif}}/2$.

\begin{table}[tbp]
  \centering
  \small
  \begin{tabular}{cccc}
    \toprule
    $\eta/L_b$ & $r(\Theta_+=0)/L_b$ & $r(\Theta_-=0)/L_b$ &
    $U$ at $\Theta_+=0$ \\
    \midrule
    $2.500000$ & $1.372184$ & $1.467610$ & $+0.13226$ \\
    $2.730730$ & $1.420482$ & $1.420018$ & $-0.00064$ \\
    $3.000000$ & $1.468906$ & $1.381495$ & $-0.11557$ \\
    \bottomrule
  \end{tabular}
  \caption{Null-expansion roots near the throat for $\mu=1.5$,
    $\sigma/L_b=0.05$ and $N_0=6144$ ($\Delta r_1/L_b=0.000570$).
    The middle row marks the first future horizon. At the outgoing
    root $\Theta_-=4U/R$, so the sign of $U$ distinguishes the
    earlier marginally anti-trapped sphere from a future horizon.}
  \label{tab:bifurcation}
\end{table}

\begin{figure}[tbp]
  \centering
  \subfloat[]{\label{fig:thinwall_plateau_a}%
    \includegraphics[width=0.488\textwidth]{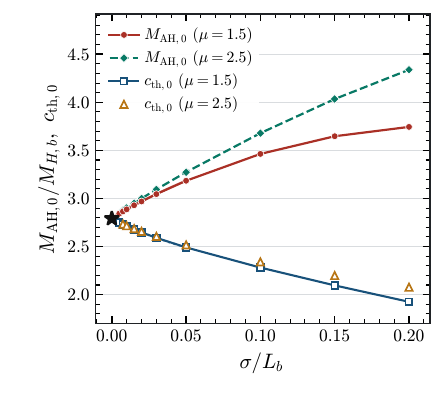}}%
  \hfill
  \subfloat[]{\label{fig:thinwall_plateau_b}%
    \includegraphics[width=0.488\textwidth]{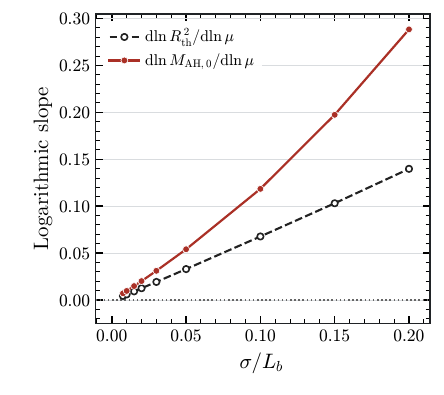}}
  \caption{Gaussian walls at $\mu=1.5$ and $2.5$ across
    $0.005\le\sigma/L_b\le 0.20$ ($\sigma/L_b\ge 0.0075$ at $\mu=2.5$).
    (a)~Formation mass $M_{\mathrm{AH},0}/M_{H,b}$ (upper curves) and
    throat-normalized mass $c_{\mathrm{th},0}$ (lower curves), with
    thin-wall quadratic fits over $\sigma/L_b\le 0.05$ and their shared
    intercept $c_{\mathrm{th},0}(0^+)\simeq 2.79$ (star).
    (b)~Logarithmic slopes between the two amplitudes for
    $M_{\mathrm{AH},0}$ and the initial $R_{\mathrm{th}}^2$.}
  \label{fig:thinwall_plateau}
\end{figure}

\paragraph{Throat normalization and thin-wall limit.}
To compare $M_{\mathrm{AH},0}$ directly against the geometric scale set
by the initial outer throat, we define the throat-normalized formation
ratio
\begin{equation}
  \label{eq:cth_def}
  c_{\mathrm{th},0}(\sigma/L_b; \mu) \equiv
  \frac{M_{\mathrm{AH},0}(\mu)}{M_{H,b}\,\bigl[R_{\mathrm{th}}(\mu) / (a(\eta_i) L_b)\bigr]^2},
\end{equation}
where $R_{\mathrm{th}}(\mu) \equiv a(\eta_i)e^{\zeta(r_+)}r_+$ is the
initial outer-throat areal radius. As $\sigma/L_b$ decreases from $0.20$
to $0.005$ at $\mu = 1.5$, $M_{\mathrm{AH},0}/M_{H,b}$ declines from
$3.744$ to $2.842$ while $c_{\mathrm{th},0}$ rises toward it from
$1.925$ to $2.749$ [figure~\ref{fig:thinwall_plateau}(a)]. Across fit
windows and extrapolation ans\"atze, their thin-wall intercepts span
$2.791\text{--}2.798$ and $2.782\text{--}2.793$, respectively
(Appendix~\ref{app:plateau_universality}). Combining both
normalizations gives our thin-wall estimate
\begin{equation}
  \label{eq:cth_thinwall}
  \frac{M_{\mathrm{AH},0}(0^+)}{M_{H,b}} = c_{\mathrm{th},0}(0^+)
  = 2.79 \pm 0.01
  \qquad (\mu=1.5,\ \text{first trapping}).
\end{equation}

Between $\mu=1.5$ and $2.5$ the logarithmic slope
$\Delta\ln M_{\mathrm{AH},0}/\Delta\ln\mu$ falls from $0.288$ at
$\sigma/L_b=0.20$ to $0.0202$ at $0.02$ and $0.0072$ at $0.0075$.
The corresponding slope for the initial $R_{\mathrm{th}}^2$ is $0.0044$
at the smallest of these widths [figure~\ref{fig:thinwall_plateau}(b)].
For each of the three smoothing profiles, the two amplitudes give
consistent thin-wall formation masses within the extrapolation
uncertainty of $0.01\,M_{H,b}$ (Appendix~\ref{app:plateau_universality}).
At fixed multiples of $t_{\mathrm{form}}$, the variation in trapping
time introduces an additional amplitude dependence.

\paragraph{Comparison with the logarithmic profile.}
At $\mu=3$ and $\sigma/L_b=0.01$, the step and logarithmic profile
give formation masses of $2.906$ and $2.898\,M_{H,b}$, respectively.
At $\sigma/L_b=0.05$ the corresponding masses are $3.302$ and
$3.268\,M_{H,b}$. At either width the difference between profiles
is small compared with the change induced by varying the width.

For the logarithmic profile at $\mu=3$, quadratic extrapolation
in $\sigma/L_b$ over the five widths gives
$M_{\mathrm{AH},0}/M_{H,b}\simeq2.80$ and
$M_{\mathrm{AH},\infty}/M_{H,b}\simeq5.55$; at $\sigma/L_b=0.01$, this
fixed-$\eta_i$ scan agrees to better than $0.01\%$ with the tenfold
earlier $\eta_i/L_b=2.5\times 10^{-5}$ paired run
(Appendix~\ref{app:log_bubbles}).
The formation scale agrees within the extrapolation uncertainty
with the thin-step estimate at $\mu=1.5$ and $2.5$.
The step data do not constrain the corresponding asymptotic
intercept. Nevertheless, at the two shared widths $\sigma/L_b=0.01$ and
$0.05$ ($\mu=3$), the step asymptotic masses ($5.76$ and $6.53\,M_{H,b}$)
exceed the $N_b=22$ logarithmic values ($5.74$ and $6.47\,M_{H,b}$) by
only $0.3\%$ and $0.9\%$, respectively (Appendix~\ref{app:log_bubbles}),
consistent with a common thin-wall asymptotic scale near $5.55\,M_{H,b}$.
Appendix~\ref{app:log_bubbles} examines the extrapolation
and grid sensitivity (figure~\ref{fig:log_fmr}).

\FloatBarrier
\subsection{Spherical dispersal of negative-amplitude steps}
\label{subsec:res_negative}

Negative-amplitude steps satisfy $\Gamma(\eta_i, r) = 1 + r\zeta'(r)
\ge 1$ everywhere, separating an underdense interior from a narrow
overdense outer shell. All sixteen evolutions spanning $-3.0 \le \mu \le
-0.1$ at $\sigma/L_b = 0.10$ and $0.05$ remain inside the causal domain
through $\eta = 6\,L_b$ and disperse cleanly.\footnote{For deep voids
($|\mu| \ge 1.5$), where the reduced initial conformal factor raises the
interior coordinate characteristic speed $\max(A,\sqrt{2A})/b \propto
e^{|\mu|}$, we extend the outer boundary to $r_{\max} = 35\,L_b$ at
fixed coarse spacing $\Delta r_0 = 14\,L_b/2048$ ($N_0 = 5120$),
preserving causal isolation ($r_{\mathrm{causal}} \ge 16.4\,L_b$ at
$\eta = 6\,L_b$) while maintaining $|\mathcal{H}_{\mathrm{weak}}| \le
1.23\times 10^{-4}$ and $\min(\alpha/a) \ge 0.904$.}

\begin{figure}[tbp]
  \centering
  \subfloat[]{\label{fig:negative_curvature_a}%
    \includegraphics[width=0.488\textwidth]{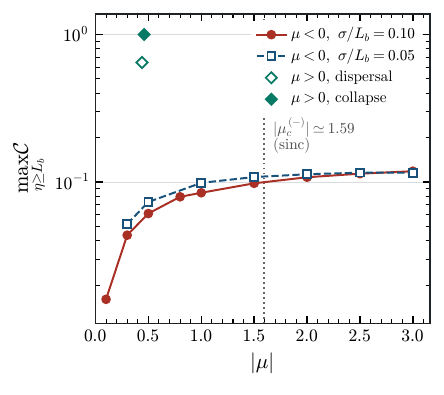}}%
  \hfill
  \subfloat[]{\label{fig:negative_curvature_b}%
    \includegraphics[width=0.488\textwidth]{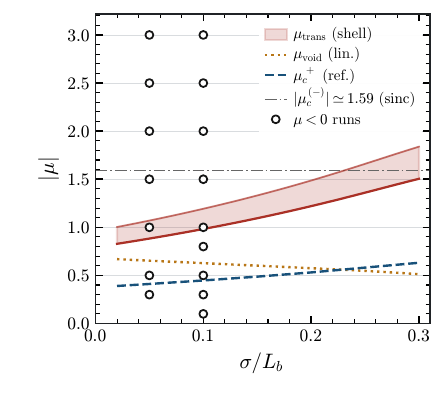}}
  \caption{Negative-amplitude steps. (a)~Maximum of $\mathcal C$
    over radius and $\eta\ge L_b$ for all sixteen completed dispersal
    runs, with two positive-amplitude references at $\sigma/L_b=0.10$
    (diamonds) and a vertical dotted line at the oscillatory
    $\mathrm{sinc}$ threshold $|\mu_c^{(-)}|\simeq 1.59$~\cite{Joana:2025pv}.
    (b)~The amplitude scan across $(\sigma/L_b,|\mu|)$. The dashed
    curve shows the positive threshold, the dotted curve the linear
    void-breakdown scale, the dash-dotted line
    $|\mu_c^{(-)}|\simeq 1.59$, and the shaded band the estimated
    onset of shell nonlinearity.}
  \label{fig:negative_curvature}
\end{figure}

Because a spatial maximum of $2M_{\mathrm{MS}}/R$ is dominated in the
expanding exterior by the background contribution $H^2 R^2 > 1$ outside
the Hubble radius, we monitor instead the maximum of the mass-excess
compaction~\eqref{eq:compaction_sh}. After horizon entry ($\eta \ge
L_b$), this peak saturates below $0.12$ across all sixteen runs,
reaching only $0.118$ at $\sigma/L_b = 0.10$ and $0.116$ at
$\sigma/L_b = 0.05$ for $\mu = -3.0$ [figure~\ref{fig:negative_curvature}(a)].
Independently, checking the null expansions confirms the absence of
trapping: for $\eta \ge L_b$, $U + \Gamma$ remains at or above its
regular central value of unity ($U + \Gamma \ge 1$) throughout the
causal domain, staying far from $U + \Gamma = 0$. Our step scan thus yields
no bracket for a negative-amplitude collapse threshold, a result
corroborated by a Gamma-driver cross-check at $(\sigma/L_b, \mu) =
(0.05, -3.0)$ (Appendix~\ref{app:fmr_constraints}); a three-resolution
constraint convergence test for a representative deep void ($\mu = -1.50$,
$\sigma/L_b = 0.10$) is shown in figure~\ref{fig:fmr_negative}.

At $(\sigma/L_b,\mu)=(0.05,-3)$ the minimum $\rho/\rho_{\rm bg}$
reaches $6.37\times10^{-9}$ with zero shift and $5.92\times10^{-9}$
with the Gamma-driver, both without a density floor. In a separate
control at $(0.10,-1.50)$, imposing a floor of $10^{-4}\rho_{\rm bg}$
lowers the peak compaction after horizon entry by only $0.013\%$.

\FloatBarrier

\begin{figure}[tbp]
  \centering
  \subfloat[]{\label{fig:negcurv_profiles_a}%
    \includegraphics[width=0.488\textwidth]{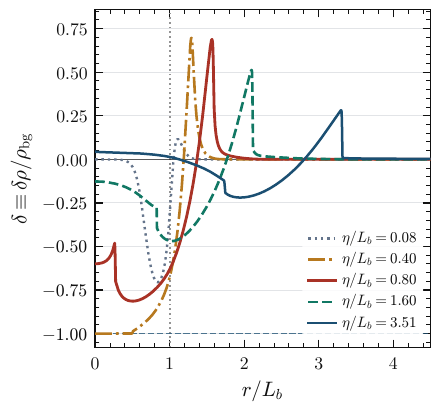}}%
  \hfill
  \subfloat[]{\label{fig:negcurv_profiles_b}%
    \includegraphics[width=0.488\textwidth]{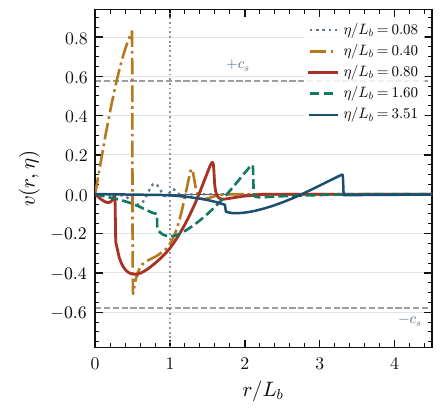}}
  \caption{Radial wave dispersal for a large negative-amplitude step perturbation ($\mu = -1.50$, $\sigma/L_b = 0.10$). (a)~Density contrast $\delta(r,\eta)$ showing early evacuation towards the vacuum limit $\delta \to -1$ (dashed) and central rebound ($\eta/L_b = 0.80$). (b)~Fluid radial velocity $v(r,\eta)$ forming an outgoing double-shock relativistic N-wave ($\pm c_s$ dashed).}
  \label{fig:negcurv_profiles}
\end{figure}

In Eq.~\eqref{eq:growing_mode_delta}, the conformal factor $e^{-2\zeta}$
amplifies the inner underdense layer of the wall. Extrapolating
Eq.~\eqref{eq:growing_mode_delta} to wall crossing $\eta = 2\sigma$ via
$\delta_{\mathrm{lin}}(\eta, r) \propto \eta^2$, the linear void-breakdown
curve $\mu_{\mathrm{void}}$ solving $\min_r \delta_{\mathrm{lin}}(2\sigma, r) = -1$
lies at $0.51\text{--}0.67$ across $\sigma/L_b \in [0.02, 0.30]$.
Deeper voids evacuate the interior toward $\delta = -1$, rebound at the
center, and launch an outgoing double-shock N-wave
(figure~\ref{fig:negcurv_profiles}), while the shaded shell-nonlinearity
band $\mu_{\mathrm{trans}}$, defined by
$\max_r \delta_{\mathrm{lin}}(2\sigma, r) \in [0.4, 0.5]$, spans
$0.83\text{--}1.19$ [figure~\ref{fig:negative_curvature}(b)]; testing
whether this shell fragments transversely on scales
$\lambda_\perp \sim \sigma$ requires nonspherical simulations.

For negative amplitudes the outcome depends on the exterior profile.
In the oscillatory profile $\zeta(r)=\mu\,\mathrm{sinc}(k_\star r)$,
a broad overdense shell can contract and trigger a central rebound
that forms a type-A horizon~\cite{Joana:2025pv}.
We independently recover the radiation-era threshold
$\widehat\mu_c^{(-)}\simeq-1.59$ (Appendix~\ref{app:sinc}).
Removing the positive outer lobes leaves no trapping at any of the
three amplitudes tested. For monotonic steps, the overdense layer of
width $\mathcal{O}(\sigma)$ disperses before reaching the centre
even at $\mu=-3.0$.

\section{Discussion}
\label{sec:discussion}
\label{sec:conclusion}

\subsection{Sensitivity to the bubble interior}
\label{subsec:growth_discussion}

The two profiles give distinct collapse thresholds but nearly identical
plateau masses. At $\sigma/L_b=0.01$, the logarithmic profile raises
the threshold by $8.4\%$ relative to the step. Yet at every sampled
amplitude from $\mu=1.5$ to $3$, the two profiles agree to within
$0.34\%$ in both formation and asymptotic mass
(figure~\ref{fig:growth_spectra}).

The interior gradient matters most near threshold. Even for
$\tau_N\ll\sigma$, the logarithmic profile distributes part of the
curvature drop across the interior, reducing the peak of $-r\zeta'$
at the wall for a given $\mu$ (figure~\ref{fig:bubble_shapes}(b)).
Its higher threshold places it closer to criticality at the same
amplitude. Once we compare at equal distances above the respective
thresholds, the near-critical asymptotic masses agree within a few
per cent (figure~\ref{fig:pair_offsets}).

At large amplitudes, Uehara et al.~\cite{Uehara:2024yyp} found profiles
for which the formation mass increases with amplitude and others for
which it decreases. Both studies normalize black hole masses by an
amplitude-independent background horizon mass, and Uehara et al.\
traced the increasing (Gaussian) versus decreasing (three-zone) mass
trends to whether the initial areal radius around the compaction peak
grows or shrinks with amplitude. Thin-wall bubbles sit directly between
these two regimes and develop a plateau. The flattening tracks the
geometry of the outer throat: as the wall narrows, the initial throat
areal radius locks to $a(\eta_i)L_b$ independently of $\mu$
[Eq.~\eqref{eq:throat_lock}], and the formation mass follows the same
trend. Between $\mu=1.5$ and $2.5$, its logarithmic slope falls
from $0.288$ to $0.0072$ as $\sigma/L_b$ decreases from $0.20$ to
$0.0075$. At the latter width the slope of $R_{\mathrm{th}}^2$ is
$0.0044$ (figure~\ref{fig:thinwall_plateau}). All three smoothing kernels
give a thin-wall formation mass close to $2.8\,M_{H,b}$ (Appendix~\ref{app:plateau_universality}).

As the wall narrows, the outgoing rarefaction wave may drive the
radiation flow near the outer throat towards a common limit.
The throat would then turn around at nearly the same areal radius
in units of $M_{H,b}$, giving similar formation masses through
$M_{\mathrm{bif}}=R_{\mathrm{bif}}/2$. We leave it to future work to
test this conjecture and determine whether it accounts for the factor $2.8$.

\subsection{Compaction-function threshold criteria}
\label{subsec:discussion_compaction}

In the literature on primordial black holes, superhorizon spherical
perturbations are commonly written in terms of the linear compaction
function on the comoving slice~\cite{Musco:2018rwt,Escriva:2019phb},
\begin{equation}
  \label{eq:linear_compaction}
  \mathcal{C}_l(r) \equiv -\frac{4}{3}\,r\,\zeta'(r),
\end{equation}
so that the superhorizon limit of Eq.~\eqref{eq:compaction_sh} takes
the form $\mathcal{C}(\eta_i, r) \to \mathcal{C}_l(r) -
\frac{3}{8}\mathcal{C}_l(r)^2$. Profiles with $\Gamma(\eta_i, r) > 0$
everywhere ($\mathcal{C}_l(r_m) < 4/3$, single compaction maximum
$\mathcal{C}(r_m) < 2/3$) are termed \emph{type~I}, whereas those with
$\min_r \Gamma(\eta_i, r) < 0$ ($\mathcal{C}_l(r_m) > 4/3$), which
develop an outer throat $r_+ > L_b$ and a two-peak nonlinear compaction
profile, are termed \emph{type~II}~\cite{Kopp:2010sh,Harada:2024juc,Uehara:2024yyp}
(to be distinguished dynamically from non-bifurcating type~A versus
bifurcating type~B trapping-horizon worldsheet
topologies~\cite{Harada:2024juc,Uehara:2024yyp,Shimada:2024,Uehara:2025}).

For thin Gaussian steps ($\sigma/L_b \ll 1$),
Eq.~\eqref{eq:thin_wall_deriv} places the linear-compaction peak at
$r_m \to L_b$, with peak amplitude and curvature parameter
$\kappa \equiv -r_m^2\mathcal{C}_l''(r_m)$~\cite{Escriva:2025} scaling
as
\begin{equation}
  \label{eq:thinwall_type12}
  \mathcal{C}_l(r_m) \simeq
  \frac{4}{3\sqrt{2\pi}}\,\frac{L_b}{\sigma}\,\mu, \qquad
  \kappa \simeq \left(\frac{L_b}{\sigma}\right)^2 \mathcal{C}_l(r_m).
\end{equation}
At fixed $\mu$, the peak amplitude diverges as $\sigma/L_b \to 0$,
whereas its logarithmic radial integral remains invariant by
Eq.~\eqref{eq:linear_compaction},
\[
  \int_0^\infty \mathcal{C}_l(r)\,\frac{\mathrm{d}r}{r}
  = \frac{4}{3}\bigl[\zeta(0) - \zeta(\infty)\bigr] = \frac{4}{3}\mu.
\]
Because radiation pressure smooths the localized $\mathcal{O}(\sigma)$
wall feature on the short sound-crossing timescale $\sigma/c_s \ll L_b$,
the initial peak height alone does not determine collapse. Correspondingly,
the marginal type-I/II boundary $\mu_{\mathrm{I/II}} \simeq
\sqrt{2\pi}\,\sigma/L_b$ vanishes linearly with wall thickness while the
collapse threshold stays finite [$\mu_c(0^+) \simeq 0.373 \pm 0.001$;
Section~\ref{subsec:res_threshold}]. As the smoothing narrows, the step threshold
enters the type-II region near $\sigma/L_b=0.205$. For the logarithmic
profile the crossing lies between $0.15$ and $0.20$. For the step at
$\sigma/L_b = 0.01$ we find $\mu_{\mathrm{I/II}} \simeq 0.025$ compared
with $\widehat\mu_c \simeq 0.382$: configurations across the wide band
$\mu_{\mathrm{I/II}} < \mu < \mu_c$ unwind under radiation pressure and
disperse without forming black holes.

\begin{figure}[!htbp]
  \centering
  \subfloat[]{\label{fig:compaction_kappa_a}%
    \includegraphics[width=0.488\textwidth]{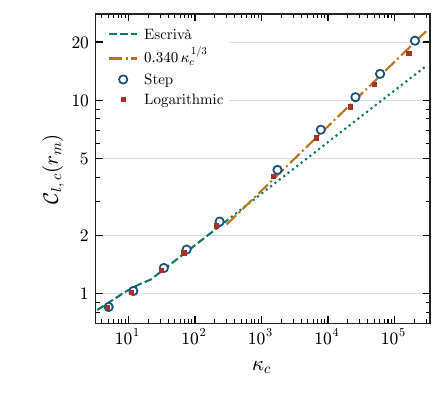}}%
  \hfill
  \subfloat[]{\label{fig:compaction_kappa_b}%
    \includegraphics[width=0.488\textwidth]{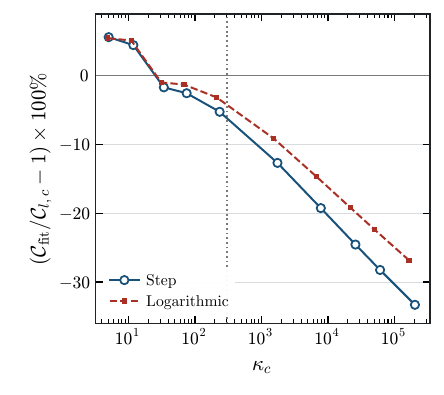}}
  \caption{(a)~Peak linear compaction at the ten thresholds per profile.
  The dashed curve gives Escriv\`a's prescription, dotted beyond
  $\kappa_c=300$. The dash-dotted curve is the thin-step asymptote.
  (b)~Relative error of the prescription with respect to the measured
  critical peak. The vertical line marks $\kappa_c=300$.}
  \label{fig:compaction_kappa}
\end{figure}

Crossing $\mathcal{C}_l(r_m) = 4/3$ also turns $\mathcal{C}(r_m)$ from
a local maximum into a local minimum, causing the standard
compaction-curvature parameter $q$ to
diverge~\cite{Musco:2018rwt,Escriva:2019phb} and motivating
Escriv\`a's linear-compaction parameterization
$(\mathcal{C}_l(r_m), \kappa)$~\cite{Escriva:2025}. From
Eq.~\eqref{eq:thinwall_type12}, a finite and nonzero $\mu_c(0^+)$
determines the large-$\kappa_c$ asymptote of the threshold peak for
Gaussian walls:
\[
  \mathcal{C}_{l,c}(r_m) \sim
  \left(\frac{4\mu_c(0^+)}{3\sqrt{2\pi}}\right)^{2/3}\kappa_c^{1/3}
  \simeq 0.340\,\kappa_c^{1/3}
  \qquad (\kappa_c \to \infty).
\]
The two thinnest walls give a logarithmic slope of $0.328$ for
the step and $0.316$ for the logarithmic profile
(figure~\ref{fig:compaction_kappa}). The latter retains an interior
gradient, so the step asymptote need not apply at fixed $\tau_N$.
Within its calibration range ($\kappa_c<300$),
Escriv\`a's prescription~\cite{Escriva:2025} reproduces the measured
peaks of both profiles to within $6\%$. Extrapolating the shallower $\kappa_c^{0.26687}$
law to $\sigma/L_b=0.01$ underestimates the peak by $33\%$ for
the step and $27\%$ for the logarithmic profile.

The error grows when we use the extrapolation to predict the collapse
threshold. Figure~\ref{fig:compaction_kappa}(b) evaluates the peak at
the measured $\kappa_c$. To predict $\mu_c$, we must vary both the peak
and $\kappa$ with amplitude. Both are proportional to $\mu$ at fixed
shape. At $\sigma/L_b=0.01$, solving
$\mathcal{C}_l(r_m)=0.51962\,\kappa^{0.26687}$ then gives $0.220$ for
the step and $0.271$ for the logarithmic profile. These values
underestimate the measured thresholds of $0.382$ and $0.414$ by
$42.4\%$ and $34.7\%$, respectively.

For thin Gaussian steps the discrepancy is unavoidable.
Equation~\eqref{eq:thinwall_type12} implies that a threshold law
$\mathcal{C}_{l,c}\propto\kappa_c^{\,\nu}$ gives
$\mu_{\rm pred}\propto(\sigma/L_b)^{(1-3\nu)/(1-\nu)}$.
The extrapolated exponent $0.26687$ therefore drives the predicted
threshold to zero as $(\sigma/L_b)^{0.272}$. A finite, nonzero
thin-wall threshold requires $\nu=1/3$. This difference directly
affects which sharp bubbles count as collapsing in estimates of
PBH production~\cite{Cembranos:2026scm}.

\FloatBarrier
\subsection{Comparison with supercritical domain walls and vacuum bubbles}
\label{subsec:supercritical_bubbles}

The plateau masses in Section~\ref{subsec:res_thinwall_plateau} are
close to those found for supercritical domain walls in a radiation
background. For a wall of initial physical radius
$R_i$ at Hubble rate $H_i$, Deng, Garriga and Vilenkin~\cite{Deng:2016vzb}
use the horizon mass $M_H=H_iR_i^2/2$. Identifying $R_i$ with the
initial outer throat radius $R_{\mathrm{th}}$ gives $M_H\to M_{H,b}$
in the thin-step limit. They find a formation mass of about $2.8\,M_H$
and extrapolate the mass of the outer black hole after accretion to
about $5.5\,M_H$. For large supercritical vacuum bubbles, Deng and
Vilenkin~\cite{Deng:2017uwc} find the same $H_iR_i^2$ scaling
of the formation mass. Their estimate of the subsequent growth
relies on the analogy with domain walls (see also Ref.~\cite{Deng:2020}).

Our curvature bubbles reproduce both mass scales in a pure radiation
fluid. The thin-step formation mass is $(2.79\pm0.01)\,M_{H,b}$
[Eq.~\eqref{eq:cth_thinwall}]. For the logarithmic profile at $\mu=3$,
the zero-width extrapolations give $2.80\,M_{H,b}$ at formation and
$5.55\,M_{H,b}$ after accretion (table~\ref{tab:log_plateau}).
Thus neither wall tension nor an inflating interior is required to
produce the characteristic formation mass and its subsequent doubling.
The agreement points to a common role for the outer throat and the
surrounding radiation flow.

\FloatBarrier
\subsection{Implications for the PBH mass function}
\label{subsec:pbh_mass_function}

At fixed bubble radius $L_b$, profile and relative smoothing width,
the asymptotic mass $M(\mu)=M_{\mathrm{AH},\infty}(\mu)$ maps the
bubble amplitude distribution into the PBH mass function. On each
monotonic branch, the number of black holes per logarithmic mass
interval is
\begin{equation}
  \label{eq:pbh_mass_jacobian}
  \frac{\mathrm{d}n}{\mathrm{d}\ln M}
  = \frac{\mathrm{d}n}{\mathrm{d}\mu}
    \left|\frac{\mathrm{d}\ln M}{\mathrm{d}\mu}\right|^{-1}.
\end{equation}
Near threshold, critical scaling fixes the low-mass tail. If
$\mathrm{d}n/\mathrm{d}\mu$ is smooth and nonzero at $\mu_*$, then
$\mathrm{d}n/\mathrm{d}\ln M\propto M^{1/\gamma}$. Weighting by mass
adds one power of $M$. The threshold sets the fraction of bubbles
that collapse for a given amplitude distribution.

At the onset of the plateau, the Jacobian in
Eq.~\eqref{eq:pbh_mass_jacobian} is sensitive to small errors in the
mass fit. Although the global fit~\eqref{eq:pair_interpolation} has
sub-percent rms mass residuals, it overestimates the secant slope of
the Michel-extrapolated masses over $1.20\le\mu\le1.35$ by a factor
of $1.9$ for the step and $2.5$ for the logarithmic profile
(table~\ref{tab:secant_slopes}). Changing the accretion tail has a
much smaller effect. For finite mass bins, we therefore recommend
using the sampled masses to locate the bin edges in $\mu$ and
integrating $\mathrm{d}n/\mathrm{d}\mu$ between them.

\begin{table}[!htbp]
  \centering\small
  \begin{tabular}{lcccc}
    \toprule
    Profile & End of run & Michel asymptote & Last efficiency & Eq.~\eqref{eq:pair_interpolation} \\
    \midrule
    Step & $0.0421$ & $0.0466$ & $0.0478$ & $0.0882$ \\
    Logarithmic & $0.0542$ & $0.0599$ & $0.0608$ & $0.1470$ \\
    \bottomrule
  \end{tabular}
  \caption{Normalized secant slopes $\Delta(M/M_{H,b})/\Delta\ln\mu$
    over $1.20\le\mu\le 1.35$ at
    $\sigma/L_b=0.01$ for end-of-run masses, Michel asymptotes,
    last-efficiency extrapolations, and the global Weibull--Pad\'e
    interpolation~\eqref{eq:pair_interpolation}.}
  \label{tab:secant_slopes}
\end{table}

The plateau concentrates a broad range of initial amplitudes into a
narrow mass interval. At $\sigma/L_b=0.01$, doubling $\mu$ from
$1.5$ to $3$ gives $\Delta\ln M=0.00728$ for the step and $0.00717$
for the logarithmic profile. This concentration survives accretion,
which nearly doubles the mass in both cases. In a radiation background,
$M_{H,b}\propto L_b^2$, so at fixed shape and relative wall thickness
a change of just $0.36\%$ in bubble radius produces a comparable
mass shift. When the fractional spread in radii appreciably exceeds
this scale, the width of the PBH mass distribution on the plateau
primarily reflects the spread in bubble radii.

\section*{Acknowledgement}

This work is supported in part by the National Science Foundation of China under Grant Nos. 12475107 and 12525506 and the National Key R\&D Program of China under Grant Nos.
2023YFA1607104 and 2021YFC2203100.

\paragraph{Declaration of Generative AI and AI-Assisted Technologies in the Writing Process}
During the preparation of this work, the authors used generative AI tools for language polishing to improve readability and expression, as well as for numerical code generation, debugging, and figure drafting. After using these tools, the authors reviewed and edited the content as needed and take full responsibility for the content of the published article.

\clearpage
\appendix
\section{Numerical methodology}
\label{app:numerical_method}

This appendix provides the explicit evolution equations, constraint
system, initial-data construction, discretization details, and
diagnostic definitions underlying the numerical setup summarized in
Section~\ref{sec:numerical_setup}.

\subsection{The \texorpdfstring{\texttt{fCCZ4}}{fCCZ4} evolution equations}
\label{app:evolution}

\paragraph{\texttt{fCCZ4} evolution equations.}
We solve the spherically symmetric Einstein--radiation-fluid ($p =
\rho/3$) equations in conformal time $\eta$ using the \texttt{fCCZ4}
formulation~\cite{Brown:2009dd,Baumgarte:2012xy,Alic:2011gg,Alic:2013xsa}
on the static flat spherical reference metric $\hat{\gamma}_{ij} =
\mathrm{diag}(1, r^2, r^2\sin^2\theta)$ ($\det\hat{\gamma} =
r^4\sin^2\theta$). Adopting the 28-field algebraic-$Z$ closure
($\kappa_3 = 0$), the spatial constraint vector is recovered at every
RK4 stage from $Z_i =
\frac{1}{2}\bar{\gamma}_{ij}(\tilde{\Lambda}^j - \Delta^j)$, where
$\Delta^i \equiv \bar{\gamma}^{jk}\Delta^i_{jk}$ and $\Delta^i_{jk}
\equiv \bar{\Gamma}^i_{jk} - \hat{\Gamma}^i_{jk}$. With general shift
$\beta^i$, the \texttt{fCCZ4} evolution equations
read~\cite{Alic:2011gg,Alic:2013xsa,Gourgoulhon:2007ue}
\begin{subequations}
  \label{eq:fccz4_geom}
  \begin{align}
    (\partial_\eta - \mathcal{L}_\beta)\phi &= \frac{1}{6}\bar{D}_k
    \beta^k - \frac{1}{6}\alpha K, \label{eq:fccz4_phi} \\
    (\partial_\eta - \mathcal{L}_\beta)\bar{\gamma}_{ij} &=
    -\frac{2}{3}\bar{\gamma}_{ij}\bar{D}_k \beta^k - 2\alpha
    \bar{A}_{ij}, \label{eq:fccz4_gamma} \\
    (\partial_\eta - \mathcal{L}_\beta)K &= -D_i D^i \alpha +
    \alpha\bigl(\mathcal{R} + K^2 - 2\Theta K + 2D_i Z^i\bigr) \nonumber \\
    &\quad {} - 3\alpha\kappa_1(1+\kappa_2)\Theta +
    4\pi\alpha(S - 3E), \label{eq:fccz4_K} \\
    (\partial_\eta - \mathcal{L}_\beta)\bar{A}_{ij} &=
    -\frac{2}{3}\bar{A}_{ij}\bar{D}_k \beta^k + \alpha\left((K -
    2\Theta)\bar{A}_{ij} - 2\bar{A}_{ik}\bar{A}^k{}_j\right) \nonumber \\
    &\quad {} + e^{-4\phi}\left[-D_i D_j\alpha + \alpha\bigl(R_{ij} +
    D_i Z_j + D_j Z_i\bigr) - 8\pi\alpha S_{ij}\right]^{\mathrm{TF}},
    \label{eq:fccz4_A} \\
    (\partial_\eta - \mathcal{L}_\beta)\Theta &=
    \frac{\alpha}{2}\Bigl[\mathcal{R} + 2D_i Z^i + (K - 2\Theta)K -
      \bar{A}_{ij}\bar{A}^{ij} - \frac{1}{3}K^2 \nonumber \\
    &\quad {} - 2\kappa_1(2+\kappa_2)\Theta - 16\pi E\Bigr] -
    Z^i\partial_i\alpha, \label{eq:fccz4_Theta} \\
    (\partial_\eta - \mathcal{L}_\beta)\tilde{\Lambda}^i &=
    \bar{\gamma}^{jk}\hat{D}_j\hat{D}_k \beta^i +
    \frac{2}{3}\Delta^i\bar{D}_k\beta^k +
    \frac{1}{3}\bar{\gamma}^{im}\partial_m(\bar{D}_k\beta^k) \nonumber \\
    &\quad {} - 2\bar{A}^{ij}\bigl(\partial_j\alpha -
    6\alpha\partial_j\phi\bigr) + 2\alpha\bar{A}^{jk}\Delta^i_{jk} -
    \frac{4}{3}\alpha\bar{\gamma}^{ij}\partial_j K \nonumber \\
    &\quad {} + 2\bar{\gamma}^{ki}\left(\alpha\partial_k\Theta -
    \Theta\partial_k\alpha - \frac{2}{3}\alpha K Z_k\right) \nonumber \\
    &\quad {} - 2\alpha\kappa_1\bar{\gamma}^{ij}Z_j -
    16\pi \alpha\bar{\gamma}^{ij}S_j, \label{eq:fccz4_Lambda}
  \end{align}
\end{subequations}
where $\mathcal{L}_\beta$ denotes the spatial Lie derivative along
$\beta^i$, $\bar{D}_k \beta^k \equiv \partial_k\beta^k +
\frac{1}{2}\beta^m\bar{\gamma}^{ab}\partial_m\bar{\gamma}_{ab}$,
$\hat{D}_j$ is the covariant derivative compatible with
$\hat{\gamma}_{ij}$, $\mathcal{R} \equiv \gamma^{ij} R_{ij}$,
$(\cdot)^{\mathrm{TF}}$ removes the trace with respect to
$\gamma_{ij} = e^{4\phi}\bar{\gamma}_{ij}$, and the ADM matter
projections of $T_{\mu\nu}$ along the future-directed unit normal
$n_\mu = (-\alpha, 0, 0, 0)$ and spatial projector $\gamma_{\mu\nu} =
g_{\mu\nu} + n_\mu n_\nu$ are
$E \equiv n^\mu n^\nu T_{\mu\nu}$,
$S_i \equiv -\gamma^\mu{}_i n^\nu T_{\mu\nu}$,
$S_{ij} \equiv \gamma^\mu{}_i \gamma^\nu{}_j T_{\mu\nu}$, and
$S \equiv \gamma^{ij} S_{ij}$.

Under exact $\mathrm{SO}(3)$ reduction on $\theta = \pi/2$, the
conformal metric and trace-free extrinsic curvature take the diagonal
rescaled form $\bar{\gamma}_{ij} =
\mathrm{diag}\bigl(1+h_{rr},\ (1+h_{\theta\theta})r^2,\ (1+h_{\theta\theta})r^2\sin^2\theta\bigr)$
and $\bar{A}_{ij} =
\mathrm{diag}\bigl(a_{rr},\ a_{\theta\theta}r^2,\ a_{\theta\theta}r^2\sin^2\theta\bigr)$,
with evolved radial connection vector $\tilde{\Lambda}^i =
(\tilde{\Lambda}^r, 0, 0)$. We evolve the background-subtracted
conformal and trace variables $\delta\phi \equiv \phi - \frac{1}{2}\ln
a(\eta)$ and $\delta K \equiv K - K_{\mathrm{bg}}(\eta)$ (so
$\partial_\eta \delta\phi = \partial_\eta\phi - \frac{1}{2\eta}$ and
$\partial_\eta \delta K = \partial_\eta K - \frac{6 H}{\eta}$). To
simplify spherical curvature expressions, we introduce the radial and
tangential mixed extrinsic-curvature components $K_r \equiv K^r{}_r$ and
$K_\theta \equiv K^\theta{}_\theta = K^\varphi{}_\varphi$,
\begin{equation}
  \label{eq:kr_ktheta_def}
  K_r = \frac{K}{3} + \frac{a_{rr}}{1 + h_{rr}}, \qquad
  K_\theta = \frac{K}{3} + \frac{a_{\theta\theta}}{1 + h_{\theta\theta}},
\end{equation}
which satisfy $K = K_r + 2 K_\theta$ when $\bar{\gamma}^{ij}\bar{A}_{ij} = 0$.

\paragraph{Constraints.}
Physical solutions satisfy the ADM Hamiltonian and momentum constraints
\begin{equation}
  \label{eq:fccz4_constraints}
  \begin{aligned}
    \mathcal{H} &\equiv \mathcal{R} + \frac{2}{3}K^2 -
    \bar{A}_{ij}\bar{A}^{ij} - 16\pi E = \mathcal{R} + K^2 - K_r^2 -
    2 K_\theta^2 - 16\pi E = 0, \\
    \mathcal{M}_i &\equiv D_j K^j{}_i - D_i K - 8\pi S_i = 0,
  \end{aligned}
\end{equation}
whose sole nonvanishing spherical component is $\mathcal{M}_r =
-2\bigl[\partial_r K_\theta + (K_\theta - K_r)\,\partial_r\ln R\bigr] -
8\pi S_r = 0$, where $R = \sqrt{\gamma_{\theta\theta}}$ is the physical
areal radius. In \texttt{fCCZ4}, $\mathcal{H}$ and $\mathcal{M}_i$ are
coupled to the dynamical Z4 constraint fields $\Theta = 0$ and
$Z_i = \frac{1}{2}\bar{\gamma}_{ij}(\tilde{\Lambda}^j - \Delta^j) = 0$
so that constraint violations propagate and damp; after every
RK4 substep we also enforce the conformal algebraic constraints
$\det\bar{\gamma} = \det\hat{\gamma}$ and
$\bar{\gamma}^{ij}\bar{A}_{ij} = 0$. The Hamiltonian-subtracted BSSN
system~\cite{Shibata:1995we,Baumgarte:1998te} is recovered by setting
$\Theta \equiv 0$, $Z_i \equiv 0$ and subtracting $\alpha\mathcal{H}$
from Eq.~\eqref{eq:fccz4_K}.

\paragraph{Gauge and damping conditions.}
On an expanding radiation background ($K_{\mathrm{bg}} = -3H
< 0$), the $K\Theta$ and $KZ_r$ couplings induce cosmological
anti-damping at early times $\eta \ll L_b$~\cite{Uehara:2024yyp,Ning:2026}.
To suppress constraint modes without introducing time-step stiffness near
horizon entry, we employ Hubble-scaled constraint damping,
\begin{equation}
  \label{eq:hubble_kappa1}
  \kappa_1(\eta) = \frac{\kappa_{1,0}}{a(\eta)} + \kappa_{1,H}\,H(\eta), \qquad
  \alpha(\eta, r)\,\kappa_1(\eta) = A(\eta, r)\left(\kappa_{1,0} +
  \frac{\kappa_{1,H}}{\eta}\right),
\end{equation}
typically setting $\kappa_{1,0} = 1.0$, $\kappa_{1,H} = 3.5$, and
$\kappa_2 = 0$, where $A \equiv \alpha/a(\eta)$. The lapse ratio $A$
evolves via the $\Theta$-coupled expanding-background Bona--Mass\'o
slicing
condition~\cite{Bona:1994dr,Alic:2011gg,Yoo:2020lmg,Uehara:2024yyp,Ning:2026}:
\begin{equation}
  \label{eq:lapse_slicing}
  (\partial_\eta - \beta^r\partial_r) \ln A =
  \begin{cases}
    -2\,a(\eta)\,\bigl(\delta K - 2\Theta\bigr), & 1+\log\text{ slicing}, \\[3pt]
    -\alpha(\eta, r)\,\bigl(\delta K - 2\Theta\bigr), & \text{harmonic slicing}.
  \end{cases}
\end{equation}
For the long evolutions we use the first-order Gamma-driver
shift~\cite{Alcubierre:2002kk},
\begin{equation}
  \label{eq:gamma_driver}
  (\partial_\eta - \beta^r\partial_r)\beta^r =
  \frac{3}{4}\,\tilde{\Lambda}^r - \eta_\beta\,\beta^r,
\end{equation}
with $\eta_\beta=6/L_b$ and upwind differencing of advection.
Both gauges start with $\beta^r=0$, which we hold fixed in the
zero-shift runs. The radial term in the line element is
$a^2 b^2(\mathrm dr+\beta^r\mathrm d\eta)^2$, so the normal derivative
is $(\partial_\eta-\beta^r\partial_r)/\alpha$.

\paragraph{Matter sector (radiation fluid).}
The radiation fluid has perfect-fluid stress-energy tensor
$T_{\mu\nu} = (\rho + p) u_\mu u_\nu + p g_{\mu\nu}$ with rest-frame
energy density $\rho$, equation of state $p = \rho/3$
($c_s = 1/\sqrt{3}$), and four-velocity $u^\mu = W(n^\mu + v^\mu)$
($n_\mu v^\mu = 0$, Lorentz factor $W = (1 - v^2)^{-1/2}$). Let
$b \equiv e^{2\delta\phi}\sqrt{1 + h_{rr}}$ (so $\sqrt{\gamma_{rr}} = a
b$) and $J_{\mathrm{vol}} \equiv e^{6\delta\phi}$. In terms of the
orthonormal radial three-velocity $v \equiv \sqrt{\gamma_{rr}}\,v^r =
a b v^r$ ($\lvert v\rvert < 1$) and radial momentum density
$J \equiv (\gamma^{rr})^{1/2} S_r = S_r/(a b)$, the ADM matter
projections entering Eqs.~\eqref{eq:fccz4_geom}
and~\eqref{eq:fccz4_constraints} read
\begin{equation}
  \label{eq:rad_primitives}
  \begin{aligned}
    E &= \frac{4\rho}{3(1 - v^2)} - \frac{\rho}{3}, \qquad &
    J &= \frac{4\rho v}{3(1 - v^2)}, \\
    S^r{}_r &= J v + \frac{\rho}{3}, \qquad &
    S^\theta{}_\theta &= S^\varphi{}_\varphi = \frac{\rho}{3},
  \end{aligned}
\end{equation}
with trace $S = S^r{}_r + 2 S^\theta{}_\theta = E$ (since $T^\mu{}_\mu =
0$).
Defining dimensionless background-scaled ratios $(\hat{E}, \hat{J},
\hat{\rho}, \hat{p}) \equiv (E, J, \rho, p)/\rho_{\mathrm{bg}}$ and
conserved variables $\tilde{E} \equiv J_{\mathrm{vol}}\hat{E}$ and
$\tilde{J} \equiv J_{\mathrm{vol}} b \hat{J}$---stationary at
$(\tilde{E}, \tilde{J}) = (1, 0)$ in flat FLRW---the spherical Valencia
conservation equations~\cite{Banyuls:1997zz} for either shift read
\begin{subequations}
  \label{eq:valencia_radial}
  \begin{align}
    \partial_\eta\tilde E+
    \frac{1}{r^2}\partial_r\!\left[r^2\left(
      J_{\mathrm{vol}}\frac{A\hat J}{b}-\beta^r\tilde E\right)\right]
    &=\frac{\tilde E}{\eta}
      +J_{\mathrm{vol}}\left[aA(K_r\hat Jv+K\hat p)
      -\frac{\hat J}{b}\partial_r A\right],
      \label{eq:valencia_E}\\
    \partial_\eta\tilde J+
    \frac{1}{r^2}\partial_r\!\left[r^2\left(
      J_{\mathrm{vol}}A(\hat Jv+\hat p)-\beta^r\tilde J\right)\right]
    &=\tilde J\,\partial_r\beta^r
      +J_{\mathrm{vol}}\biggl[A\hat Jv\,\partial_r\ln b
        -\hat E\,\partial_r A \nonumber\\
    &\quad{}+ A\hat p\left(\frac{2}{r}+\partial_r\ln J_{\mathrm{vol}}\right)
      \biggr]. \label{eq:valencia_J}
  \end{align}
\end{subequations}
The shift advects both conserved densities and contributes a gradient
source to radial momentum. The acoustic speeds used in the HLLE flux
and the primitive recovery are~\cite{Harten:1983,Einfeldt:1988}
\[
  \lambda_\pm=-\beta^r+\frac{A}{b}\frac{v\pm c_s}{1\pm v c_s},
  \qquad q=\frac{J}{E},\qquad
  v=\frac{3q}{2+\sqrt{4-3q^2}},\qquad \rho=E-Jv .
\]
Recovery is unique for $E>|J|$. MUSCL reconstruction~\cite{vanLeer:1977}
switches from MC toward minmod limiting in compressive shocks.
An inadmissible face or quadrature value reverts locally to its parent
cell average. We impose no density floor in the exterior or in void
evolutions and stop if a cell average there loses admissibility.
Appendix~\ref{app:excision} describes the separate treatment deep
inside the horizon.

\subsection{Initial data}
\label{app:initial_data}

Simulations start at superhorizon conformal time $\eta = \eta_i \ll
L_b$ ($a(\eta_i) = 1$, $H_i = \eta_i^{-1}$, $v^r = 0$) on the
conformally flat slice~\eqref{eq:comoving_metric}, setting
$\phi(\eta_i, r) = \frac{1}{2}\zeta(r)$, $h_{rr} = h_{\theta\theta} =
\tilde{\Lambda}^r = \Theta = 0$, growing-mode
density~\eqref{eq:growing_mode_delta} $\rho(\eta_i, r) =
\rho_{\mathrm{bg}}(\eta_i)[1 + \delta(r)]$, and comoving lapse
$A(\eta_i, r) = [1 + \delta(r)]^{-1/4}$. Integrating the spherical
Hamiltonian and momentum constraints~\eqref{eq:fccz4_constraints}
analytically via $\mathcal{R}\,R^2\partial_r R = 2\partial_r[R(1 -
\Gamma^2)]$ gives the exact nonlinear initial mixed extrinsic-curvature
components~\eqref{eq:kr_ktheta_def} on the expanding branch ($K_\theta < 0$):
\begin{equation}
  \label{eq:id_constraints}
  \begin{aligned}
    K_\theta(r) &= -\sqrt{H_i^2 + \frac{1}{3 a(\eta_i)^2
    e^{2\zeta}}\left(\frac{2\zeta'}{r} + \zeta'^2\right)}, \\
    K_r(r) - K_\theta(r) &= \frac{\zeta'' - r^{-1}\zeta' -
    \zeta'^2}{3 a(\eta_i)^2 e^{2\zeta} K_\theta(r)},
  \end{aligned}
\end{equation}
from which Eq.~\eqref{eq:kr_ktheta_def} with $h_{rr} = h_{\theta\theta} =
0$ determines $K = K_r + 2K_\theta$, $a_{rr} = \frac{2}{3}(K_r -
K_\theta)$, and $a_{\theta\theta} = -\frac{1}{3}(K_r - K_\theta)$. For
$L_b r/\sigma^2 \le 1/2$, Eq.~\eqref{eq:f_sigma_exact} and its radial
derivatives are evaluated from the regular even Taylor expansion of
$(y\cosh y - \sinh y)/y^3$ to eliminate origin round-off cancellation.

\subsection{Numerical implementation}
\label{app:numerics}

Time integration uses the RK4 scheme, coupling
fourth-order centered finite differences and sixth-order Kreiss--Oliger
dissipation ($\sigma_{\mathrm{KO}} = 0.6$ on geometry, $\Theta$, and
$\ln A$, with three ghost cells) to well-balanced spherical
shell-averaged fluid updates at each stage. On grids containing the origin we enforce
spherical parity across $r=0$. We impose stationary radiation FLRW Dirichlet
conditions at a fixed outer radius $r_{\max}$. For step profiles, except in
the long Gamma-driver runs (Appendix~\ref{app:paired}), we use
$r_{\max}=14\,L_b$ for positive-amplitude and shallow negative-amplitude runs
with $\sigma_{\mathrm{eff}}/L_b \le 0.10$, $r_{\max} \in \{15, 16,
18\}\,L_b$ for broader profiles $\sigma_{\mathrm{eff}}/L_b \ge 0.15$,
and $r_{\max} = 35\,L_b$ at matched $\Delta r_0 = 14\,L_b/2048$
($N_0 = 5120$) for deep negative-amplitude voids $|\mu| \ge 1.5$ to
preserve causal isolation against the higher interior coordinate
characteristic speed $\max(A,\sqrt{2A})/b \propto e^{|\mu|}$.

To resolve both thin bubble walls and sub-horizon critical cores, we
use Berger--Oliger time subcycling on up to three nested FMR levels
$\mathcal{L}_0 \supset \mathcal{L}_1 \supset
\mathcal{L}_2$~\cite{Berger:1984zza,Berger:1989a}. The coarse level
$\mathcal{L}_0$ has $N_0$ cells of spacing $\Delta r_0 = r_{\max}/N_0$,
and level~$\mathcal{L}_1$ covers $[0, r_{\mathrm{patch}}]$ enclosing the
bubble wall ($r_{\mathrm{patch}} \gtrsim L_b + 4\sigma$, typically $\Delta r_1 =
\Delta r_0/4$). Level~$\mathcal{L}_2$ ($\Delta r_2 = \Delta r_0/16$,
or $\Delta r_0/32$ for the deepest near-critical core scans and
$\Delta r_0/8$ for the widest $\sigma/L_b \ge 0.15$ plateau runs) either
covers a band around the wall or resolves the central core. We prescribe
the patch boundaries and activation times for each run. Wide disposable halo
buffers allow all four RK4 substeps to advance without coarse-to-fine
temporal interpolation, paired with fifth-order Lagrange geometric
prolongation, conservative shell-volume fluid prolongation/restriction,
and Berger--Colella flux refluxing~\cite{Berger:1989a}. For $1+\log$ slicing the coarse time step obeys
\begin{equation}
  \label{eq:cfl_bound}
  \begin{aligned}
    \Delta\eta &= C_{\mathrm{CFL}}\min(\Delta r_0/v_{\max},\eta),\\
    v_{\max}&=\max\!\left\{1,\ \max_{\ell,r}\left[
       |\beta^r|+\max\!\left(\frac{\max(A,\sqrt{2A})}{b},
          \sqrt{\frac{4f_\beta}{3(1+h_{rr})}}\right)\right]\right\}.
  \end{aligned}
\end{equation}
The maximum runs over all active levels, with $f_\beta=0$ for zero
shift and $3/4$ for the Gamma-driver. We track the inward reach of
outer-boundary signals using
$r_{\mathrm{causal}}=r_{\max}-\int_{\eta_i}^{\eta}v_{\max}\,\mathrm d\eta'$.

\subsection{Apparent-horizon mass extraction}
\label{app:horizons}

During dynamical evolution, the physical areal radius and its unit
radial spatial derivative are evaluated directly from the evolved
conformal metric as
\begin{equation}
  \label{eq:evolved_R_Gamma}
  \begin{aligned}
    R(\eta, r) &= \sqrt{\gamma_{\theta\theta}} =
    a(\eta)\,e^{2\delta\phi(\eta, r)}\,r\,\sqrt{1 + h_{\theta\theta}(\eta, r)}, \\
    \Gamma(\eta, r) &= \frac{\partial_r R(\eta, r)}{\sqrt{\gamma_{rr}}} =
    \frac{\partial_r R(\eta, r)}{a(\eta)\,b(\eta, r)},
  \end{aligned}
\end{equation}
(note that $\Gamma = 1 + r\zeta'(r)$ in
Eq.~\eqref{eq:areal_gamma_ricci} holds only on the conformally flat
initial slice $h_{rr} = h_{\theta\theta} = 0$). Using the normal areal
velocity $U=(\partial_\eta R-\beta^r\partial_r R)/\alpha=-K_\theta R$, the outgoing and ingoing radial null
expansions are $\Theta_\pm = \frac{2}{R}(U \pm \Gamma)$. An apparent
horizon is located at the outermost causal root $\Theta_+ = 0$
($U + \Gamma = 0$) with $\Theta_- < 0$ ($U - \Gamma < 0$), giving
horizon mass $M_{\mathrm{AH}} = R_{\mathrm{AH}}/2$. We record
$M_{\mathrm{AH},0}$ on the first slice satisfying this criterion and
subsequently track $M_{\mathrm{AH}}(\eta)$ along the outermost future horizon. Subcritical runs are classified as
dispersing once they pass a central overdensity bounce and maintain
outward expansion with subcritical inner compactness.

\subsection{Interior treatment and horizon excision}
\label{app:excision}

For both spectra at $\sigma/L_b=0.01$ we excise at
$\eta_{\rm ex}=3.2\,L_b$ for $\mu=1.8,2,2.5,3$, with
$r_{\rm ex}=0.02734\,L_b$. The sampled ratio
$r_{\rm ex}/r_{\rm AH}$ stays below $0.215$. We describe the
boundary treatment and its sensitivity tests below using the
independent step sequence at $\sigma/L_b=0.05$.

We restrict interior modifications to $r<r_{\rm reg}=0.5\,r_{\rm AH}$.
In the original Gamma-driver series through $\mu=0.80$ we multiply
the evolution right-hand sides there by
$\exp[-6(1-r^2/r_{\rm reg}^2)^4]$. The later runs, including the
additional amplitudes, the extensions at $\mu=0.52,0.58$ and the
plateau, instead enforce $\hat E\ge10^{-12}$ and $|v|\le0.99$ in
this region. At the two overlapping endpoints the masses change by
less than $0.008\%$.

At $\mu=2.5$ and $3.0$ even capping the interior energy fails to
prevent loss of positivity near $\eta=4.2\,L_b$. We therefore remove
the core at $\eta_{\rm ex}=3.2\,L_b$, after first trapping. We truncate
both levels at the same coarse face $r_{\rm ex}=9\Delta r_0
=0.04102\,L_b$, leaving the retained cell centres and data unchanged.
At this fixed inner edge we copy the innermost retained fluid state
into the ghost cells. For geometry and gauge fields we extrapolate
linearly from the first two retained values. If a diagonal conformal
metric factor would fall below one tenth of its first retained value,
we revert to constant extrapolation for that component.

We check propagation relative to the fixed boundary using the outgoing
coordinate speeds of light, sound, slicing and longitudinal shift modes,
\begin{equation}
  \label{eq:excision_speeds}
  \begin{aligned}
    c_{\rm null,+}&=-\beta^r+A/b,& c_{\rm fluid,+}&=\lambda_+,\\
    c_{1+\log,+}&=-\beta^r+\sqrt{2A}/b,&
    c_{\rm shift,+}&=-\beta^r+\sqrt{4f_\beta/[3(1+h_{rr})]} .
  \end{aligned}
\end{equation}
In dedicated runs at $\mu=1.50$ and $3.00$ with
$r_{\rm ex}=0.04557\,L_b$, the sampled ratio $r_{\rm ex}/r_{\rm AH}$
stays below $0.312$. The first three speeds remain below $-0.036$,
$-0.053$ and $-0.0044$, respectively. The shift speed is positive
($0.588$--$0.934$), so the inner boundary can transmit gauge
disturbances into the computational domain. We test their effect on
the horizon mass directly.

At production spacing, excising the $\mu=1.50$ run changes the mass
extrapolated with Eq.~\eqref{eq:mah_inf_extrap} by $5.6\times10^{-7}$
in relative terms. At $\mu=3.00$, moving the face to $13\Delta r_0$
and using quadratic extrapolation changes it by $1.7\times10^{-7}$.
At twice the grid spacing and $r_{\rm ex}=0.04557\,L_b$, varying
$\eta_{\rm ex}/L_b$ over $3.0,3.2,3.6$ gives a relative spread below
$1.4\times10^{-12}$. These changes are small compared with the
uncertainty in the accretion tail.

\subsection{Constraint diagnostics}
\label{app:diagnostics}

Constraint satisfaction for Eq.~\eqref{eq:fccz4_constraints} is audited
online via the pointwise energy-normalized Hamiltonian and momentum
residuals,
\begin{equation}
  \label{eq:constraints_norm}
  \mathcal{H}_{\mathrm{rel}} \equiv \frac{\mathcal{H}}{16\pi E}, \qquad
  \mathcal{M}_{\mathrm{rel}} \equiv \frac{\mathcal{M}_r}{16\pi E\,a b},
\end{equation}
together with their energy-weighted proper-volume $L_1$ norms over a
causal spherical shell $[r_1, r_2]$ ($0 \le r_1 < r_2 \le
r_{\mathrm{causal}}$), $\lVert\mathcal{X}_{\mathrm{rel}}\rVert_{L_1}
\equiv \int_{r_1}^{r_2} \lvert\mathcal{X}_{\mathrm{rel}}\rvert\,16\pi
E\,a b R^2\,\mathrm{d}r \big/ \int_{r_1}^{r_2} 16\pi E\,a b
R^2\,\mathrm{d}r$ for $\mathcal{X} \in \{\mathcal{H}, \mathcal{M}\}$.
Across $\mathcal{O}(\Delta r)$ fluid shocks---where centered finite
differences of $\mathcal{R}$ and $\partial_r K_\theta$ spike locally and
prevent cancellation inside $\lvert\mathcal{X}_{\mathrm{rel}}\rvert$---the
physically meaningful distributional diagnostics are the
integration-by-parts weak-form spherical-shell residuals over $[r_1,
r_2]$. Using the exact spherical identities
\begin{equation}
  \label{eq:spherical_ibp_identities}
  \begin{aligned}
    a b R^2\,\mathcal{R} &= 2 a b\bigl(1 + \Gamma^2\bigr) -
    4\,\partial_r(R\Gamma), \\
    R^2\bigl(D_j K^j{}_r - D_r K\bigr) &= 2 a b\,\Gamma\bigl(R K_r -
    U\bigr) + 2\,\partial_r(R U),
  \end{aligned}
\end{equation}
with $S_r = a b J$ and proper shell measure $\mathrm{d}\mathcal{V}/(4\pi)
= a b R^2\,\mathrm{d}r$, integrating $\mathcal{H} = 0$ and
$(a b)^{-1}\mathcal{M}_r = 0$ across $[r_1, r_2]$ transfers the highest
spatial derivatives onto smooth shell-boundary fluxes:
\begin{subequations}
  \label{eq:weak_constraints_def}
  \begin{align}
    \mathcal{H}_{\mathrm{weak}}(r_1, r_2) &\equiv
    \left(\int_{r_1}^{r_2} 16\pi E\,a b R^2\,\mathrm{d}r\right)^{\!-1}
    \biggl\{\int_{r_1}^{r_2}\Bigl[2 a b\bigl(1 + \Gamma^2\bigr) \nonumber \\
      &\quad {} - 16\pi E\,a b R^2 + a b R^2\bigl(K^2 - K_r^2 -
    2 K_\theta^2\bigr)\Bigr]\mathrm{d}r -
    4\,\bigl[R\Gamma\bigr]_{r_1}^{r_2}\biggr\},
    \label{eq:h_weak_def} \\[4pt]
    \mathcal{M}_{\mathrm{weak}}(r_1, r_2) &\equiv
    \left(\int_{r_1}^{r_2} 16\pi E\,a b R^2\,\mathrm{d}r\right)^{\!-1}
    \biggl\{\int_{r_1}^{r_2}\Bigl[2 a b\,\Gamma\bigl(R K_r - U\bigr) \nonumber \\
      &\quad {} - 8\pi J\,a b R^2\Bigr]\mathrm{d}r
      + 2\,\bigl[R U\bigr]_{r_1}^{r_2}\biggr\},
    \label{eq:m_weak_def}
  \end{align}
\end{subequations}
evaluating $(R, \Gamma, U) = (0, 1, 0)$ at $r_1 = 0$ by elementary
flatness, supplemented by Misner--Sharp mass closure across $[r_1, r_2]$
and an even-Taylor regular origin estimator. Three-resolution fixed
mesh-refinement convergence tests of these diagnostics, horizon masses,
and the collapse threshold $\mu_c$ are presented in
Appendix~\ref{app:validation}.

\section{Numerical validation}
\label{app:validation}

We test the evolution with constraint residuals and horizon masses,
the critical fits by varying the threshold and fit window, and the
asymptotic masses by varying the shift, resolution and matching time.

\subsection{Evolution convergence tests}
\label{app:fmr_constraints}

For the zero-shift tests at the representative width $\sigma/L_b=0.01$
($\eta_i/L_b = 2.5\times 10^{-5}$), we compare three FMR hierarchies with
base resolutions $N_0 = 3072$, $6144$, and $12288$ and coarse spacings
$\Delta r_0 = 14\,L_b/N_0$. For $\mu = 0.42$, a first fourfold refined
patch ($\Delta r_1 = \Delta r_0/4$) covers $r \le 2.005\,L_b$, and a
second patch ($\Delta r_2 = \Delta r_0/16$) covers $r \le 0.729\,L_b$
from $\eta = 1.15\,L_b$ onward; for $\mu = 1.50$, a single fourfold
refined patch extends to $3.099\,L_b$. All patch boundaries remain
stationary throughout each test. Given a constraint norm or absolute
residual $E$ on the three grids, we report the observed convergence order
$p_{\mathrm{conv}} = \log_2(E_{6144}/E_{12288})$.

To compare the same physical domain across resolutions, we evaluate the
norms over a causal radial shell whose inner boundary begins at the
origin, steps outward to $0.05\,L_b$ outside the largest of the three
apparent-horizon radii at first trapping, and tracks that radius
thereafter; the outer edge is fixed at $1.85\,L_b$ for $\mu = 0.42$ and
$2.90\,L_b$ for $\mu = 1.50$.

\begin{figure}[tbp]
  \centering
  \subfloat[]{\label{fig:fmr_convergence_a}%
    \includegraphics[width=0.488\textwidth]{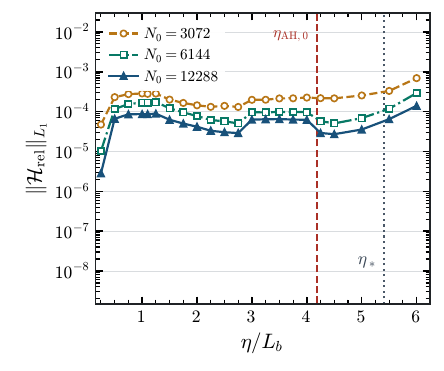}}%
  \hfill
  \subfloat[]{\label{fig:fmr_convergence_b}%
    \includegraphics[width=0.488\textwidth]{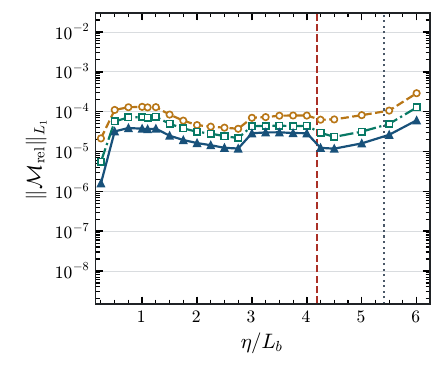}}\\[4pt]
  \subfloat[]{\label{fig:fmr_convergence_c}%
    \includegraphics[width=0.488\textwidth]{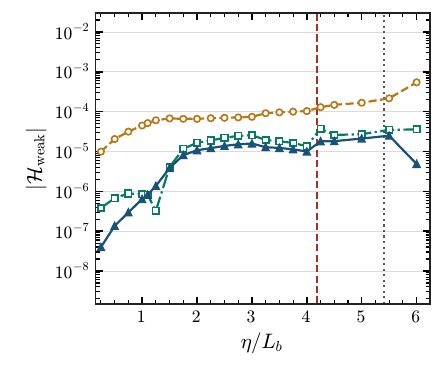}}%
  \hfill
  \subfloat[]{\label{fig:fmr_convergence_d}%
    \includegraphics[width=0.488\textwidth]{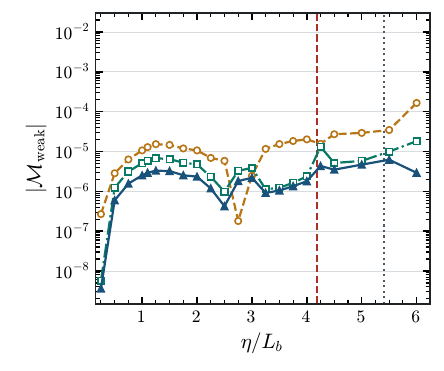}}
  \caption{Constraint convergence at $\sigma/L_b=0.01$ and $\mu=0.42$
    through $\eta=6.0\,L_b$.
    Panels (a, b) show the strong-form Hamiltonian and momentum $L_1$
    norms [Eq.~\eqref{eq:constraints_norm}]. Panels (c, d) show the
    corresponding weak residuals [Eq.~\eqref{eq:weak_constraints_def}].
    Vertical dashed lines mark first trapping, when the diagnostic
    shell begins to exclude the horizon interior; dotted lines mark
    the gauge comparison at $\eta_*=5.4\,L_b$.}
  \label{fig:fmr_convergence}
\end{figure}

\begin{figure}[tbp]
  \centering
  \subfloat[]{\label{fig:fmr_mu150_a}%
    \includegraphics[width=0.488\textwidth]{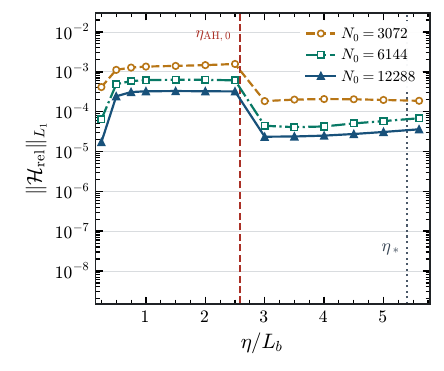}}%
  \hfill
  \subfloat[]{\label{fig:fmr_mu150_b}%
    \includegraphics[width=0.488\textwidth]{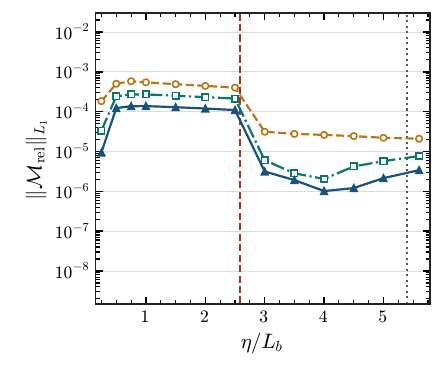}}\\[4pt]
  \subfloat[]{\label{fig:fmr_mu150_c}%
    \includegraphics[width=0.488\textwidth]{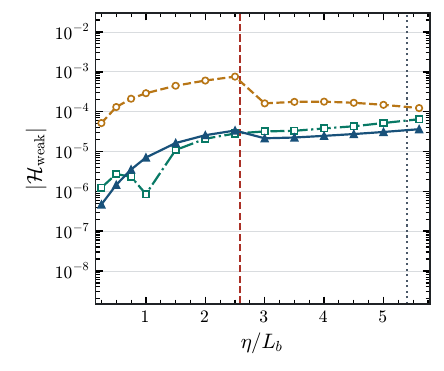}}%
  \hfill
  \subfloat[]{\label{fig:fmr_mu150_d}%
    \includegraphics[width=0.488\textwidth]{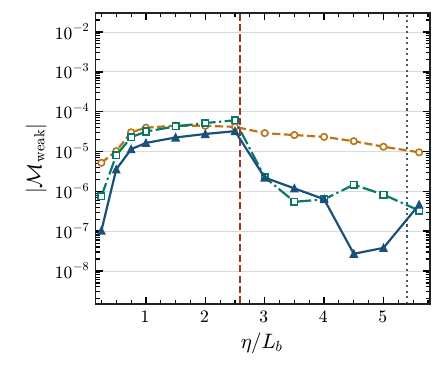}}
  \caption{Constraint convergence on the plateau ($\sigma/L_b=0.01$,
    $\mu=1.50$) through $\eta=5.60\,L_b$, with the same panels and
    vertical scale as in figure~\ref{fig:fmr_convergence}. At first
    trapping (vertical dashed lines) the inward shock leaves the
    diagnostic shell, producing the sharp drop in panels (a, b);
    dotted lines mark the gauge comparison at
    $\eta_*=5.4\,L_b$.}
  \label{fig:fmr_mu150}
\end{figure}

For both amplitudes the Hamiltonian and momentum $L_1$ norms initially
converge at nearly second order ($p_{\rm conv}=1.81$--$1.91$ at
$\eta=0.25\,L_b$). Once the compression wave steepens into a shock,
slope limiting reduces the order to about unity, as expected for
shock-capturing schemes~\cite{Neilsen:2000,Font:2008fka}.
The weak residuals can change sign with resolution. Near these
cancellations the ratio of their absolute values gives a poor
estimate of convergence.

For central collapse at $\mu=0.42$ (figure~\ref{fig:fmr_convergence}),
the fine-grid Hamiltonian and momentum norms at $\eta=6\,L_b$
are $1.40\times10^{-4}$ and $6.05\times10^{-5}$, both with
$p_{\rm conv}=1.07$. The absolute weak residuals are
$4.85\times10^{-6}$ and $2.92\times10^{-6}$.
For throat collapse at $\mu=1.50$ (figure~\ref{fig:fmr_mu150}),
the sharp drop at first trapping occurs when the diagnostic shell
excludes the inward shock. The exterior $L_1$ norms reach
$3.60\times10^{-5}$ and $3.39\times10^{-6}$ at $\eta=5.60\,L_b$,
with orders $0.92$ and $1.18$. Between the two finest grids the
formation mass changes by $0.27\%$ for central collapse and
$0.0027\%$ for throat collapse. At $\eta=5.4\,L_b$ the corresponding
mass differences are $0.034\%$ and $0.0028\%$.

\begin{figure}[tbp]
  \centering
  \subfloat[]{\label{fig:shift_crosscheck_a}%
    \includegraphics[width=0.488\textwidth]{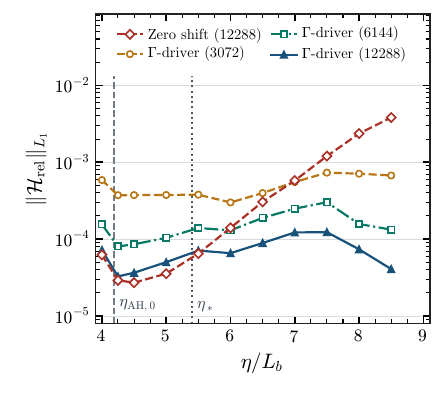}}%
  \hfill
  \subfloat[]{\label{fig:shift_crosscheck_b}%
    \includegraphics[width=0.488\textwidth]{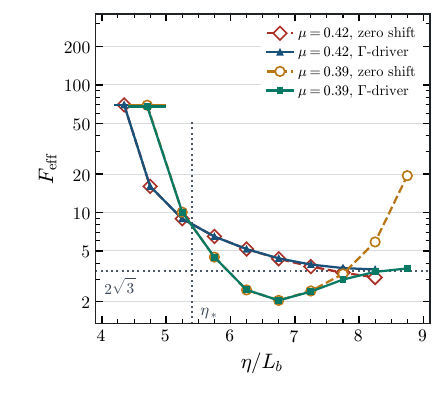}}
  \caption{Shift dependence at $\sigma/L_b=0.01$.
    (a)~Shell Hamiltonian norm at $\mu=0.42$. The vertical dashed
    line marks first trapping ($\eta/L_b\simeq4.19$), when the inner
    shell boundary changes. (b)~$F_{\mathrm{eff}}$ [Eq.~\eqref{eq:flrw_accretion}]
    from first trapping for zero shift (open symbols) and the
    Gamma-driver (filled symbols) at $\mu=0.42$ ($N_0=12288$) and
    $\mu=0.39$ ($N_0=6144$). Symbols mark interval midpoints and
    horizontal bars span the first intervals. Dotted lines mark
    $\eta_*$ and $F_{\mathrm{Michel}}=2\sqrt{3}$.}
  \label{fig:shift_crosscheck}
\end{figure}

\paragraph{Shift comparison.}
We repeat both sequences with the Gamma-driver
[Eq.~\eqref{eq:gamma_driver}]. On the finest grid the two shifts
agree on the mass at $5.4\,L_b$ to within $0.001\%$ in both cases.
At $\mu=0.42$, slice stretching subsequently drives
$\max(1+h_{rr})$ to $869$ at $8.5\,L_b$, compared with $1.04$
for the Gamma-driver. The zero-shift Hamiltonian norm is then
93 times larger (figure~\ref{fig:shift_crosscheck}). Over the last
$0.5\,L_b$ the zero-shift efficiency changes from $4.66$ to $3.10$
on doubling the resolution from $6144$ to $12288$, while the
Gamma-driver gives $3.58$ at both resolutions. At $\mu=0.39$
on the $6144$ grid the two masses agree within $0.01\%$ at
$7\,L_b$, yet by $9\,L_b$ the corresponding efficiencies are
$19.4$ and $3.64$.

\begin{figure}[tbp]
  \centering
  \subfloat[]{\includegraphics[width=0.488\textwidth]{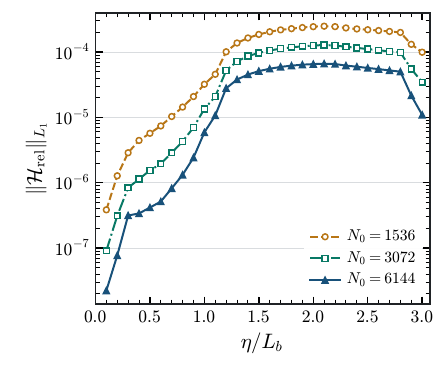}}%
  \hfill
  \subfloat[]{\includegraphics[width=0.488\textwidth]{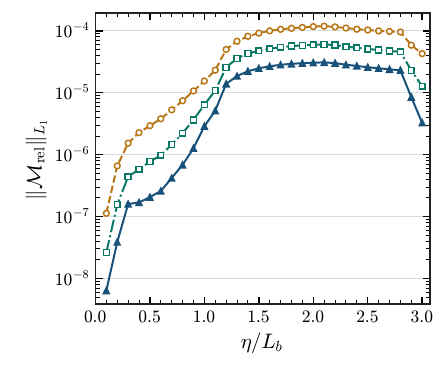}}\\[4pt]
  \subfloat[]{\includegraphics[width=0.488\textwidth]{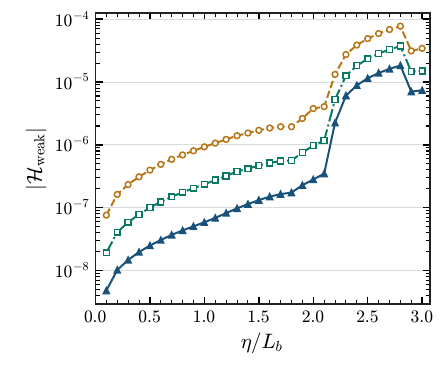}}%
  \hfill
  \subfloat[]{\includegraphics[width=0.488\textwidth]{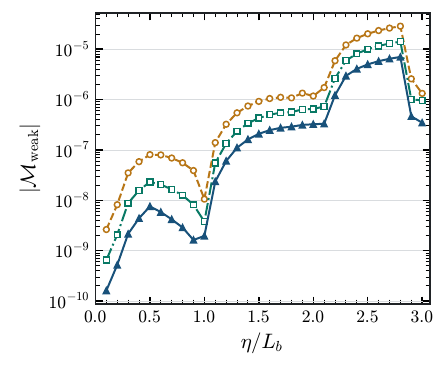}}
  \caption{Constraint residuals for the dispersing negative step
    $\mu=-1.50$, $\sigma/L_b=0.10$. Panels (a, b) give the strong
    Hamiltonian and momentum norms and (c, d) their weak counterparts,
    all measured on $0\le r/L_b\le 2.90$ at intervals of $0.1\,L_b$.
    The diagnostic shell includes the center throughout.}
  \label{fig:fmr_negative}
\end{figure}

\paragraph{Negative-amplitude control.}
As a dispersal convergence benchmark, we evolve $\mu = -1.50$ at
$\sigma/L_b = 0.10$ through $\eta = 3\,L_b$ on base resolutions
$N_0 = 1536$, $3072$, and $6144$ with a single fourfold refined patch extending to
$r = 3.281\,L_b$ (figure~\ref{fig:fmr_negative}). Across all three grids,
the diagnostic region remains strictly inside the causal domain
($r_{\mathrm{causal}} > 6\,L_b$ even at the final slice). At every one
of the 21 samples from $\eta/L_b = 1$ to $3$---covering the central
rebound and outgoing wave---all four constraint residuals decrease from
the intermediate to the finest grid, with median convergence orders of
$0.95$ and $0.97$ for the strong Hamiltonian and momentum norms and
$1.72$ and $1.02$ for their weak counterparts. Although the weak
residuals spike briefly near $\eta = 2.2\,L_b$, they stay below
$1.9\times 10^{-5}$ and $7.1\times 10^{-6}$ on the finest grid.

Because no apparent horizon forms along the dispersing branch, the
normalized lapse remains close to unity ($\min(\alpha/a) \ge 0.904$
across all runs through $\mu = -3.0$), avoiding zero-shift slice
stretching altogether. Repeating the deepest narrow-wall void
$(\sigma/L_b, \mu) = (0.05, -3.0)$ with the Gamma-driver shift through
$\eta = 6.0\,L_b$ ($r_{\max} = 35\,L_b$, $N_0 = 5120$) likewise yields
clean dispersal without trapping ($U + \Gamma \ge 1$ across the causal
domain for $\eta \ge L_b$), giving $\max_{\eta \ge L_b}\mathcal{C} =
0.1162$ versus $0.1155$ in zero shift ($0.6\%$ difference).

In three instrumented void runs, at most $0.0003\%$ of the
face and quadrature evaluations reverted to cell averages, all
before $\eta=L_b$. A separate Gamma-driver control at
$(\sigma/L_b,\mu)=(0.10,-3)$ lost fluid admissibility near a
refinement boundary before horizon entry and is excluded from the
dispersal sample.

\FloatBarrier
\subsection{Critical-threshold calibration}
\label{app:threshold_tests}

We bracket the transition between the largest dispersing amplitude
$\mu_{\rm disp}$ and the smallest collapsing amplitude $\mu_{\rm coll}$,
excluding invalid evolutions. Table~\ref{tab:threshold_brackets}
lists the step scans used in Appendix~\ref{app:threshold_universality}.
At $\sigma/L_b=0.01$ the Gaussian midpoint $0.382072$ differs by
$6.2\times10^{-5}$ from the $0.382134$ used for the paired comparison.
The two searches have different refinement hierarchies.

\begin{table}[tbp]
  \centering
  \small
  \begin{tabular}{llcc}
    \toprule
    Profile & $\sigma_{\mathrm{eff}}/L_b$ & $[\mu_{\mathrm{disp}},\, \mu_{\mathrm{coll}}]$ & $\widehat\mu_c$ \\
    \midrule
    3D Gaussian & $0.01$  & $[0.382038,\, 0.382106]$ & $0.382072$ \\
                & $0.015$ & $[0.386208,\, 0.386236]$ & $0.386222$ \\
                & $0.02$  & $[0.390066,\, 0.390080]$ & $0.390073$ \\
                & $0.03$  & $[0.397278,\, 0.397290]$ & $0.397284$ \\
                & $0.05$  & $[0.410970,\, 0.410971]$ & $0.410971$ \\
                & $0.10$  & $[0.447284,\, 0.447481]$ & $0.447383$ \\
                & $0.15$  & $[0.487086,\, 0.487333]$ & $0.487210$ \\
                & $0.20$  & $[0.530889,\, 0.531111]$ & $0.531000$ \\
                & $0.30$  & $[0.631333,\, 0.631556]$ & $0.631444$ \\
                & $0.45$  & $[0.739852,\, 0.740025]$ & $0.739938$ \\
    \midrule
    $\tanh$     & $0.01$  & $[0.381822,\, 0.381928]$ & $0.381875$ \\
                & $0.02$  & $[0.389599,\, 0.389644]$ & $0.389621$ \\
                & $0.03$  & $[0.396644,\, 0.396678]$ & $0.396661$ \\
                & $0.05$  & $[0.409909,\, 0.409948]$ & $0.409929$ \\
                & $0.10$  & $[0.443790,\, 0.443845]$ & $0.443818$ \\
                & $0.15$  & $[0.479016,\, 0.479071]$ & $0.479044$ \\
    \midrule
    Septic ($C^3$) & $0.01$  & $[0.382178,\, 0.382285]$ & $0.382231$ \\
                   & $0.02$  & $[0.390293,\, 0.390338]$ & $0.390316$ \\
                   & $0.03$  & $[0.397571,\, 0.397605]$ & $0.397588$ \\
                   & $0.05$  & $[0.411308,\, 0.411348]$ & $0.411328$ \\
                   & $0.10$  & $[0.447466,\, 0.447521]$ & $0.447494$ \\
                   & $0.15$  & $[0.485601,\, 0.485656]$ & $0.485628$ \\
    \bottomrule
  \end{tabular}
  \caption{Fixed-grid threshold brackets and midpoint estimates for
    three smoothing families, rounded independently to six decimals.
    Runs with $\sigma_{\mathrm{eff}}/L_b \le 0.03$ (plus $\tanh$ and
    septic at $0.05$) hold $\eta_i/\sigma_{\mathrm{eff}}=2.5\times 10^{-3}$
    fixed and share identical FMR grids across profiles at each width.
}
  \label{tab:threshold_brackets}
\end{table}

For the thin-wall extrapolations we specify the grid by the base cell
count and the two successive refinement ratios $(N_0,q_1,q_2)$, so
$\Delta r_{\min}=14\,L_b/(N_0q_1q_2)$. At
$\sigma_{\mathrm{eff}}/L_b=0.01$, $0.015$, $0.02$ and $0.03$ we use
$(4608,16,2)$, $(6144,8,2)$, $(6144,8,2)$ and $(6144,4,4)$,
respectively. At $0.05$ we use $(4608,4,4)$ for $\tanh$ and septic
steps and $(6144,4,8)$ for the Gaussian reference.

For the logarithmic thresholds in figure~\ref{fig:threshold_by_width}
we use zero shift. The deep reference at $0.01\,L_b$ uses
$(N_0,q_1,q_2)=(6144,4,8)$ on $0\le r/L_b\le14$.
The remaining searches use two fourfold refinements, with
$N_0=6144$ at $\sigma/L_b=0.015,0.02$, $3072$ at $0.03,0.05,0.10$
and $2304$ at the four larger widths. The outer boundary is at
$14\,L_b$ through $\sigma/L_b=0.10$, $16\,L_b$ at $0.15,0.20$ and
$18\,L_b$ at $0.30,0.45$. Table~\ref{tab:log_width_brackets} gives
the midpoints and search half-widths.

\begin{table}[tbp]
  \centering\small
  \begin{tabular}{ccc@{\qquad\qquad}ccc}
    \toprule
    $\sigma/L_b$ & $\widehat\mu_c$ & Half-width & $\sigma/L_b$ & $\widehat\mu_c$ & Half-width\\
    \midrule
    $0.010$ & $0.41423035$ & $8.54\times10^{-8}$ & $0.10$ & $0.47200$ & $4\times10^{-5}$\\
    $0.015$ & $0.41750$ & $6\times10^{-5}$ & $0.15$ & $0.50916$ & $2\times10^{-5}$\\
    $0.020$ & $0.42070$ & $6\times10^{-5}$ & $0.20$ & $0.55026$ & $2\times10^{-5}$\\
    $0.030$ & $0.42686$ & $4\times10^{-5}$ & $0.30$ & $0.64446$ & $2\times10^{-5}$\\
    $0.050$ & $0.43890$ & $8\times10^{-5}$ & $0.45$ & $0.74446$ & $2\times10^{-5}$\\
    \bottomrule
  \end{tabular}
  \caption{Fixed-grid thresholds for the logarithmic profile with $\tau_N/L_b\simeq2.79\times10^{-10}$.}
  \label{tab:log_width_brackets}
\end{table}

At $\sigma/L_b=0.02$, reducing $\eta_i/\sigma$ fivefold from
$2.5\times10^{-3}$ leaves the Gaussian step bracket unchanged at
$[0.390104,0.390140]$ on the $N_0=3072$ ($8\times2$) grid.
Doubling $N_0$ shifts the midpoint from $0.390122$ to $0.390073$.
At $0.05$, the three standard $4\times4$ grids with
$N_0=1536,3072,6144$ give $0.411028$, $0.410989$ and $0.410971$.
The implied first-order shift of about $2\times10^{-5}$ on the
finest grid exceeds the search precision.

\paragraph{Critical fits at $\sigma/L_b=0.01$.}
On the deep zero-shift grid the step and logarithmic brackets are
$[0.3821335754,0.3821337463]$ and $[0.4142302673,0.4142304382]$.
Three interior trials per profile failed primitive recovery and
do not narrow these brackets. We fit all valid formation masses and
subcritical density scales within $3.1\times10^{-4}$ of the midpoint,
including bisection runs. We measure $\rho_{\max}$ at the centre
during the bounce ($\eta\ge4.6\,L_b$). The two regressions have
independent slopes and intercepts in log space. Minimizing their
combined squared residuals over the bracket fixes $\mu_*$ for the
subsequent mass fits (table~\ref{tab:s001_gamma_windows}).
Fixing both calibration slopes at $0.3558$ instead lowers $\mu_*$
by $6.8\times10^{-9}$ and $9.0\times10^{-9}$, respectively.
Moving $\mu_*$ across the full bracket gives a more conservative
sensitivity range of $0.3474$--$0.3782$ and $0.3473$--$0.3781$
for the ten-point asymptotic mass slopes.

\paragraph{Local slopes.}
At the nominal step offsets $(2,4,8)\times10^{-6}$ the middle
asymptotic mass lies $0.175\%$ above the power law through its
neighbours, using the calibrated offsets. This gives adjacent
slopes $0.3565$ and $0.3516$ in figure~\ref{fig:s001_twosided_gamma}(b).
The difference persists for matching times from 55 to 75 formation
masses. Omitting the middle point changes the ten-point exponent
by only $0.00002$. Closer to threshold the slopes are especially
sensitive to calibration. Fixing the calibration slopes as above
changes the innermost step mass slope from $0.3525$ to $0.3609$.

\FloatBarrier
\subsection{Checks on the paired spectra at \texorpdfstring{$\sigma/L_b=0.01$}{sigma/Lb=0.01}}
\label{app:paired}

The ten zero-shift masses per profile use the threshold grid,
$\Delta r_0=14\,L_b/6144$ with $4\times8$ refinement. We retain
this spacing for the first four Gamma-driver points through nominal
offset $0.003$. The other 26 use $\Delta r_0=14\,L_b/3072$.
At fixed matching times the pairs $(\eta_m,r_{\max})/L_b$ are
$(11,21)$, $(18,35)$, $(22,38.5)$ and $(24,42)$ for
$\mu\le0.50$, $0.52$--$0.58$, $0.62$--$0.80$ and $\mu\ge0.85$,
respectively. The causal margin at matching exceeds $5.3\,L_b$.

\paragraph{Shift overlap.}
Twelve near-critical Gamma-driver runs (five step and seven logarithmic)
start on the initial slice. Once $t-t_{\rm form}\ge80\,M_{\mathrm{AH},0}$,
we require two successive $0.2\,L_b$ intervals in conformal time with
$|F_{\mathrm{eff}}/F_{\mathrm{Michel}}-1|\le10\%$ and
$|M_{\mathrm{2pt}}/M_{\mathrm{Michel}}-1|\le0.1\%$.
They stop at $\eta_m/L_b=8.60$--$10.00$. Seven enter the spectra.
For the step at nominal offset $5.2\times10^{-4}$ we use the matched
fixed-time run at $11\,L_b$.

At nominal offsets $(0.64,1.3,2.6,10)\times10^{-4}$ the adaptive
estimates differ from zero shift by $(+3.86,+1.80,+0.62,-0.72)\%$
for the step and $(+2.90,+1.37,+0.42,-0.72)\%$ for the logarithmic
profile. The offsets refer to the same sampled amplitudes within
each profile. A small shift in the numerical threshold matters most
near criticality. We retain zero shift through $1.3\times10^{-4}$
and start the Gamma-driver series at $2.6\times10^{-4}$.

\paragraph{Slice stretching for small holes.}
For the six smallest holes per profile, at nominal offsets
$(0.25,0.5,1,2,4,8)\times10^{-6}$, we interpolate the zero-shift
Michel estimates linearly in
$(t-t_{\rm form})/M_{\mathrm{AH},0}$. At 65 formation masses,
$\eta_m/L_b$ ranges from $5.194$ to $5.290$. Varying the match from 55
to 75 in unit steps gives a peak-to-peak spread below $0.14\%$ of the
mean for $10^{-6}\le\Delta\mu\le8\times10^{-6}$, $0.25\%$ (step) and
$0.28\%$ (logarithmic) at $5.0\times10^{-7}$, and $0.65\%$ and $0.61\%$
at $2.5\times10^{-7}$. This measures local stability of the extrapolation.

At $\Delta\mu=2\times10^{-6}$, $\max(1+h_{rr})$ rises from about
150 at the adopted match to over 500 at $\eta=5.4\,L_b$.
Matching there would raise the estimates by $12.1\%$ (step) and
$14.2\%$ (logarithmic). At $\Delta\mu=10^{-6}$ the excess reaches
about $120\%$ and reverses the mass ordering with amplitude.
At $8\times10^{-6}$ it is below $0.08\%$ for both profiles.

\paragraph{Resolution and tail sensitivity.}
At $\mu=0.45$ (step), $0.48$ (logarithmic) and $3$ (both), we compare
Gamma-driver grids with $14\,L_b/\Delta r_0=1536,3072,6144$.
Between the two finer grids the formation masses change by $0.38\%$
and $0.22\%$ in the first two cases and by less than $0.016\%$
at $\mu=3$. All four asymptotic masses change by less than $0.024\%$.
At $\mu=3$ the final Hamiltonian $L_1$ norms fall from
$1.65\times10^{-2}$ to $1.03\times10^{-4}$ to $3.20\times10^{-5}$
for the step and from $1.74\times10^{-2}$ to $4.07\times10^{-4}$
to $1.71\times10^{-5}$ for the logarithmic profile.
The masses need not converge monotonically.

\begin{figure}[tbp]
  \centering
  \subfloat[]{\label{fig:pair_accretion_a}%
    \includegraphics[width=0.488\textwidth]{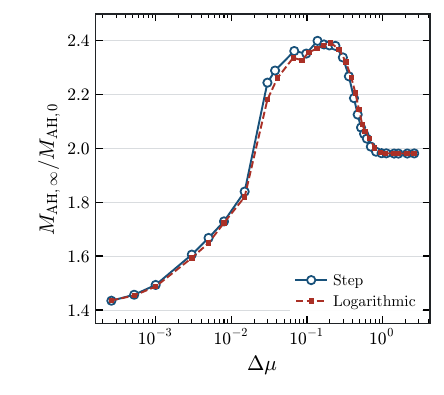}}%
  \hfill
  \subfloat[]{\label{fig:pair_accretion_b}%
    \includegraphics[width=0.488\textwidth]{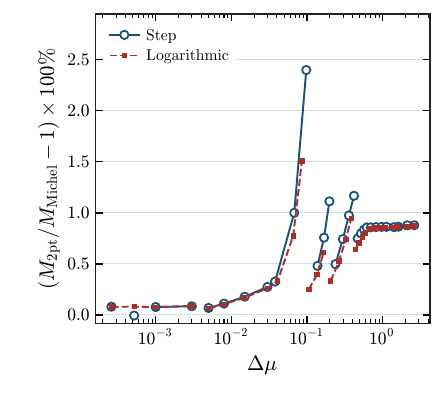}}
  \caption{Gamma-driver runs at $\sigma/L_b=0.01$.
  (a)~Growth relative to first trapping. (b)~Change in asymptotic
  mass when the last measured efficiency replaces the Michel value.
  Lines break where the matching schedule changes.}
  \label{fig:pair_accretion}
\end{figure}

For variable efficiency the effective value in
Eq.~\eqref{eq:mah_inf_extrap} is
$\overline F=t_m\int_{t_m}^{\infty}F(t)t^{-2}\,\mathrm dt$.
We compare $M_{\mathrm{Michel}}$ with $M_{\mathrm{2pt}}$, obtained
by extrapolating $1/M$ linearly in $1/t$ from the last two epochs
separated by $1\,L_b$ in conformal time ($0.2\,L_b$ for adaptive runs).
The drops in figure~\ref{fig:pair_accretion}(b) coincide with later
matching times. For example, from $\mu=0.48$ to $0.52$ the step
discrepancy falls from $2.40\%$ to $0.48\%$ as $\eta_m/L_b$ rises
from 11 to 18. The two estimates bracket the mass only if the future
efficiency stays between the two adopted values. As an independent
finite-time test at $\sigma/L_b=0.05$, the same prescriptions applied
at $20\,L_b$ predict the seven step plateau masses at $24\,L_b$
to within $0.71\%$ and $0.27\%$, respectively.

\paragraph{Fit sensitivity.}
Table~\ref{tab:fit_schemes} compares alternative global fits to the same
40-point spectra at fixed $\mu_*$. With the asymptotes anchored to the
two-regime values in table~\ref{tab:pair_fit}, the baseline
two-parameter Weibull--Pad\'e (WP) fit [Eq.~\eqref{eq:pair_interpolation},
$p=3/2$] has RMS relative residuals of $0.49\%$ (step, maximum $1.08\%$ at
$\mu=0.45$) and $0.72\%$ (logarithmic, maximum $1.60\%$ at $\mu=0.74$).
Freeing the exponent $p$ ($k=3$) yields $p=1.47$ and $1.43$, lowering the
RMS residuals to $0.42\%$ and $0.39\%$ (maxima $1.01\%$ and $1.07\%$).
Releasing all six ($p=3/2$) or seven (free $p$) WP parameters reduces the
RMS residual only modestly (to $0.45\%$ and $0.35\%$ for the step; $0.62\%$
and $0.34\%$ for the logarithmic profile, with maxima remaining
$1.00$--$1.32\%$) while distorting the plateau slope $b$ as transition
residuals trade off against the asymptotes: at $k=6$, $b$ shifts to
$0.0468$ and $0.1003$, and at $k=7$ it drops to $0.0056$ and $0.0095$
against the slower Weibull decay ($p\simeq1.42$--$1.45$). Omitting the
Pad\'e factor ($\Delta\mu_s\to\infty$, $k=2$ with free $\Delta\mu_w,p$)
raises the RMS residual to $2.60\%$ and $2.80\%$ (maxima $8.20\%$ and
$8.48\%$ at $\Delta\mu=0.015$) because the Pad\'e denominator tracks the
$\sim 5\%$ dip below $K\,\Delta\mu^\gamma$ before the rise towards the plateau.

Replacing $w$ in Eq.~\eqref{eq:pair_interpolation} with a rational Hill
switching weight $w_{\mathrm{H}} = [1 + (\Delta\mu_w/\Delta\mu)^p]^{-1}$
leaves an algebraic tail $1-w_{\mathrm{H}}\propto(\Delta\mu_w/\Delta\mu)^p$
that leaks onto the plateau. With anchored asymptotes, fixing $p=3/2$
gives RMS residuals of $5.98\%$ (step) and $5.84\%$ (logarithmic), with
maxima near $12\%$; freeing $p$ ($k=3$) gives $p=2.40$ and $2.28$ with
RMS $2.22\%$ (maxima $4.56\%$ and $4.23\%$). Even freeing all seven
parameters in the Hill--Pad\'e ansatz leaves RMS residuals of $1.07\%$
and $0.98\%$---larger than the two-parameter WP fit---and drives $b$
strongly negative ($-0.519$ and $-0.618$) to absorb the algebraic
tail. A direct harmonic/Hill blend
$[(K\,\Delta\mu^\gamma)^{-q}+(M_p+b\ln\mu)^{-q}]^{-1/q}$ fails
qualitatively (RMS $\ge 22.7\%$ even with all five parameters free)
because it is bounded above by $K\,\Delta\mu^\gamma$, whereas at $\mu=0.80$,
below both A/B transitions (figure~\ref{fig:trapping_transition}),
both spectra already reach $\sim 2.4\,K\,\Delta\mu^\gamma$. Anchoring
$(K,\gamma,M_p,b)$ in Eq.~\eqref{eq:pair_interpolation} thus avoids
asymptotic parameter trade-offs while preserving sub-percent global
accuracy; for the mass-function Jacobian in
Section~\ref{subsec:pbh_mass_function} we use the local plateau slopes
directly.

\begin{table}[tbp]
  \centering\small
  \setlength{\tabcolsep}{4.5pt}
  \begin{tabular}{lcccccccc}
    \toprule
    Scheme & $k$ & $\gamma$ & $b$ & $p$ & $\Delta\mu_s$ & $\Delta\mu_w$
    & RMS (\%) & Max (\%) \\
    \midrule
    \multicolumn{9}{l}{\textit{Step}} \\
    WP ($p=3/2$, anchored) & 2 & --- & --- & $3/2$ & $0.0207$ & $0.2216$ & $0.49$ & $1.08$ \\
    WP (free $p$, anchored) & 3 & --- & --- & $1.47$ & $0.0181$ & $0.2215$ & $0.42$ & $1.01$ \\
    WP ($p=3/2$, all free) & 6 & $0.3527$ & $0.0468$ & $3/2$ & $0.0219$ & $0.2229$ & $0.45$ & $1.00$ \\
    WP (all free) & 7 & $0.3534$ & $0.0056$ & $1.45$ & $0.0175$ & $0.2254$ & $0.35$ & $1.07$ \\
    Weibull, no Pad\'e & 2 & --- & --- & $1.99$ & --- & $0.2539$ & $2.60$ & $8.20$ \\
    Hill--Pad\'e (free $p$) & 3 & --- & --- & $2.40$ & $0.1957$ & $0.1863$ & $2.22$ & $4.56$ \\
    Hill--Pad\'e (all free) & 7 & $0.3514$ & $-0.5190$ & $1.92$ & $0.0613$ & $0.2119$ & $1.07$ & $2.21$ \\
    \midrule
    \multicolumn{9}{l}{\textit{Logarithmic}} \\
    WP ($p=3/2$, anchored) & 2 & --- & --- & $3/2$ & $0.0228$ & $0.2387$ & $0.72$ & $1.60$ \\
    WP (free $p$, anchored) & 3 & --- & --- & $1.43$ & $0.0169$ & $0.2389$ & $0.39$ & $1.07$ \\
    WP ($p=3/2$, all free) & 6 & $0.3528$ & $0.1003$ & $3/2$ & $0.0248$ & $0.2368$ & $0.62$ & $1.32$ \\
    WP (all free) & 7 & $0.3539$ & $0.0095$ & $1.42$ & $0.0168$ & $0.2430$ & $0.34$ & $1.13$ \\
    Weibull, no Pad\'e & 2 & --- & --- & $1.94$ & --- & $0.2772$ & $2.80$ & $8.48$ \\
    Hill--Pad\'e (free $p$) & 3 & --- & --- & $2.28$ & $0.1372$ & $0.1957$ & $2.22$ & $4.23$ \\
    Hill--Pad\'e (all free) & 7 & $0.3522$ & $-0.6180$ & $1.83$ & $0.0497$ & $0.2320$ & $0.98$ & $2.16$ \\
    \bottomrule
  \end{tabular}
  \caption{Comparison of global 40-point fits to $M_{\mathrm{AH},\infty}/M_{H,b}$
    at $\sigma/L_b=0.01$ with fixed $\mu_*$. Here $k$ is the number of free
    parameters; dashes indicate parameters fixed at the values in
    table~\ref{tab:pair_fit} (or $\Delta\mu_s\to\infty$ when the Pad\'e
    factor is omitted). RMS and Max denote the root-mean-square and
    maximum absolute relative residuals over all 40 points.}
  \label{tab:fit_schemes}
\end{table}

\FloatBarrier

\section{Thin-wall limits for three smoothed steps}
\label{app:smoothing_universality}

\subsection{Collapse thresholds and fit sensitivity}
\label{app:threshold_universality}

\begin{figure}[!tbp]
  \centering
  \subfloat[]{\label{fig:smoothing_profiles_a}%
    \includegraphics[width=0.488\textwidth]{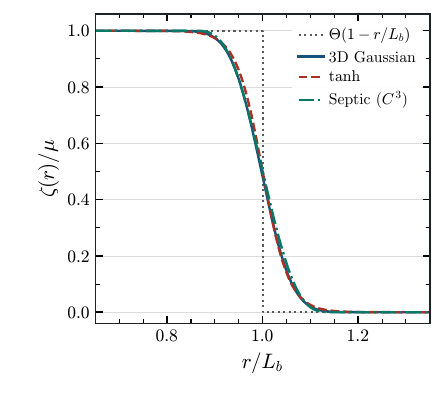}}%
  \hfill
  \subfloat[]{\label{fig:smoothing_profiles_b}%
    \includegraphics[width=0.488\textwidth]{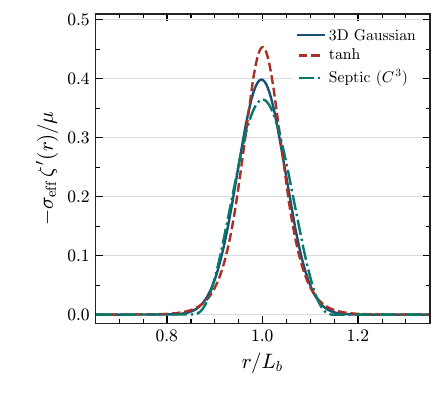}}
  \caption{Representative initial curvature profiles across the three smoothing families at $\sigma_{\mathrm{eff}}/L_b = 0.05$: 3D Gaussian (solid navy), $\tanh$~\eqref{eq:tanh_step} (dashed crimson), and compact $C^3$ septic~\eqref{eq:septic_step} (dash-dotted teal). (a)~Spatial profile $\zeta(r)/\mu$ vs.\ step $\Theta(1 - r/L_b)$ (dotted gray). (b)~Derivative kernel $-\sigma_{\mathrm{eff}}\,\zeta'(r)/\mu$.}
  \label{fig:smoothing_profiles}
\end{figure}

To test whether the thin-wall collapse threshold of
Section~\ref{subsec:res_threshold} depends on the smoothing prescription
as a sequence of smooth profiles approaches the discontinuous Heaviside
step $\Theta(1 - r/L_b)$, we compare three families matched in
derivative variance $\sigma_{\mathrm{eff}}^2 \equiv
\mathrm{Var}[-\zeta'/\mu]$. Alongside the fiducial 3D Gaussian
smoothing~\eqref{eq:smoothed_step}, we evolve an even $C^\infty$ kernel
with exponential tails,
\begin{equation}
  \label{eq:tanh_step}
  \zeta_{\tanh}(r) = \mu\,\frac{\tanh[(L_b - r)/w] + \tanh[(L_b + r)/w]}{2\tanh(L_b/w)},
  \qquad w = \frac{\sqrt{12}}{\pi}\,\sigma_{\mathrm{eff}},
\end{equation}
and a compactly supported $C^3$ septic polynomial on $[L_b - \Delta,\,
L_b + \Delta]$ ($\Delta = 3\sigma_{\mathrm{eff}}$, $s \equiv (r - L_b +
\Delta)/(2\Delta) \in [0, 1]$),
\begin{equation}
  \label{eq:septic_step}
  \zeta_{\mathrm{septic}}(r) = \mu\,\bigl(1 - 35 s^4 + 84 s^5 - 70 s^6 + 20 s^7\bigr).
\end{equation}
Figure~\ref{fig:smoothing_profiles} overlays representative curvature
profiles $\zeta(r)/\mu$ and normalized derivative kernels
$-\sigma_{\mathrm{eff}}\,\zeta'(r)/\mu$ at matched wall thickness
$\sigma_{\mathrm{eff}}/L_b = 0.05$.

\begin{figure}[tbp]
  \centering
  \subfloat[]{\label{fig:thinwall_universality_a}%
    \includegraphics[width=0.488\textwidth]{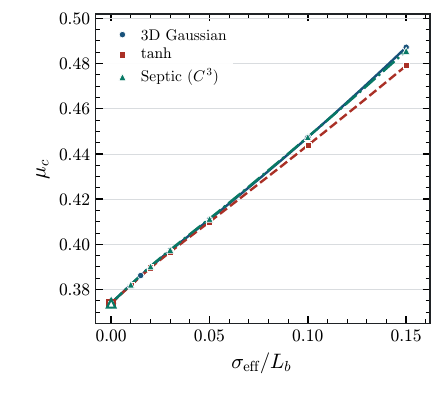}}%
  \hfill
  \subfloat[]{\label{fig:thinwall_universality_b}%
    \includegraphics[width=0.488\textwidth]{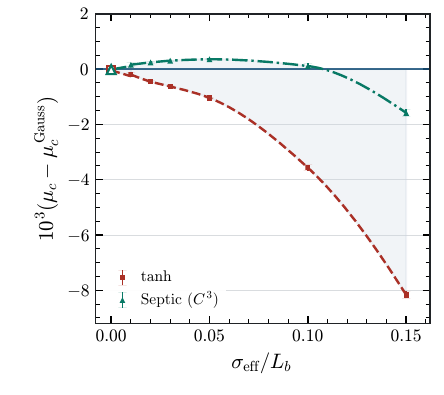}}
  \caption{Thresholds at matched derivative width
    $y=\sigma_{\mathrm{eff}}/L_b$ for Gaussian (circles), $\tanh$
    (squares) and septic (triangles) profiles.
    (a)~Bisection midpoints and quadratic intercepts (open symbols)
    fitted to all available widths $y\le0.05$ for each profile.
    (b)~Differences from the Gaussian midpoints at shared widths.
    Error bars combine the two bisection half-widths in quadrature
    and exclude discretization and extrapolation uncertainties.}
  \label{fig:thinwall_universality}
\end{figure}

At the smallest common width $y\equiv\sigma_{\rm eff}/L_b=0.01$,
the $\tanh$ and septic
thresholds differ from the Gaussian midpoint by $-0.052\%$ and
$+0.042\%$, respectively (figure~\ref{fig:thinwall_universality}).

We fit each profile separately by unweighted least squares, varying
all three parameters in each row of table~\ref{tab:threshold_intercepts},
including $p$ in the power law. For the five Gaussian widths the
logarithmic fit to table~\ref{tab:threshold_brackets} is
\[
  \widehat\mu_c(y)\simeq 0.37266 + 0.4305\,y + 0.1120\,y\ln(1/y).
\]

\begin{table}[tbp]
  \centering
  \small
  \begin{tabular}{lcccc}
    \toprule
    Fit & Gaussian (4) & $\tanh$ (4) & Septic (4) & Gaussian (5) \\
    \midrule
    $a+by+cy^2$         & $0.37386$ & $0.37389$ & $0.37391$ & $0.37393$ \\
    $a+by+cy\ln(1/y)$  & $0.37263$ & $0.37269$ & $0.37262$ & $0.37266$ \\
    $a+by^p$            & $0.37216$ & $0.37224$ & $0.37210$ & $0.37218$ \\
    \bottomrule
  \end{tabular}
  \caption{Thin-wall intercepts $a$ fitted to the threshold midpoints.
    The first three columns of estimates use $y=0.01,0.02,0.03,0.05$.
    The last also includes $y=0.015$.}
  \label{tab:threshold_intercepts}
\end{table}

At the four shared widths, changing the smoothing at fixed fit form
shifts the intercept by at most $1.4\times10^{-4}$. Changing the fit
form for a given profile shifts it by about $1.8\times10^{-3}$.
For comparison, replacing only the Gaussian midpoint at $y=0.02$
by its coarser-grid value (Appendix~\ref{app:threshold_tests})
lowers the five-point logarithmic intercept by $5.3\times10^{-5}$.
With four or five widths we cannot distinguish the asymptotic forms.
The spread in Eq.~\eqref{eq:muc_ordered_limit} measures this fit
sensitivity at the available resolutions.

\subsection{Plateau masses across smoothing families}
\label{app:plateau_universality}

We compare all three smoothing families at $\mu=1.5$ and $2.5$ across
six matched widths $\sigma_{\mathrm{eff}}/L_b=0.01$, $0.02$, $0.03$,
$0.05$, $0.10$, and $0.15$, and extend the Gaussian sequence further
through $\sigma/L_b=0.015$ and $0.0075$ (at both amplitudes) down to
$\sigma/L_b=0.005$ (at $\mu=1.5$). Across the sequence we hold
$\eta_i/\sigma_{\mathrm{eff}}=2.5\times10^{-3}$ (scaling
$M_{H,b}=L_b^2/(2\eta_i)$ accordingly) and fix the wall resolution at
$\Delta r_{\mathrm{wall}}/\sigma_{\mathrm{eff}}=5/512$ ($\simeq102.4$
cells per $\sigma_{\mathrm{eff}}$; $5/256$ at $\sigma/L_b=0.005$). Both
controls remain well converged at ultra-thin widths. Reducing the
initial time fivefold to $\eta_i/\sigma=5\times10^{-4}$ at
$\sigma/L_b=0.01$ ($\mu=1.5$) shifts $M_{\mathrm{AH},0}$ by
$3.4\times10^{-6}$ and $M_{\mathrm{AH}}(2\,t_{\mathrm{form}})$ by $8.2\times10^{-5}$ (compared with
$<10^{-5}$ at $\sigma/L_b=0.02$, $\mu=2.0$). Nested $2{:}1$ FMR tests
comparing $51.2$ and $102.4$ cells per $\sigma$ give relative shifts of
$7.2\times10^{-6}$ ($M_{\mathrm{AH},0}$) and $5.3\times10^{-5}$
($M_{\mathrm{AH}}(2\,t_{\mathrm{form}})$) at $\sigma/L_b=0.01$, tightening to $9.5\times10^{-6}$ and
$6.9\times10^{-6}$ at $\sigma/L_b=0.0075$ (consistent with the
$<3.5\times10^{-5}$ shift between $2\times$ and $4\times$ refinements at
$\sigma_{\mathrm{eff}}/L_b=0.02$, $\mu=2.0$).

\begin{figure}[!htbp]
  \centering
  \subfloat[]{\label{fig:plateau_universality_a}%
    \includegraphics[width=0.488\textwidth]{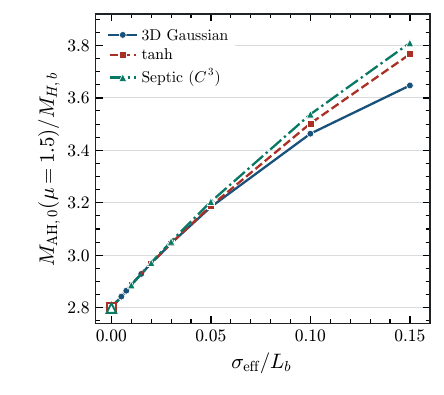}}%
  \hfill
  \subfloat[]{\label{fig:plateau_universality_b}%
    \includegraphics[width=0.488\textwidth]{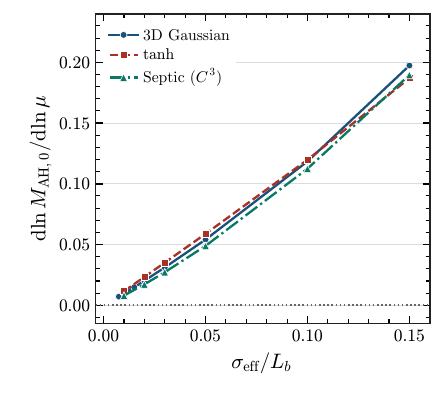}}
  \caption{Formation plateau masses for three smoothing families.
    (a)~$M_{\mathrm{AH},0}/M_{H,b}$ at $\mu=1.5$ and thin-wall quadratic
    extrapolations over $\sigma_{\mathrm{eff}}/L_b\le0.05$ (open symbols
    at $\sigma_{\mathrm{eff}}=0$).
    (b)~Logarithmic slope of $M_{\mathrm{AH},0}$ between $\mu=1.5$ and
    $2.5$.}
  \label{fig:plateau_universality}
\end{figure}

\paragraph{Dependence on the smoothing kernel.}
At $\mu=1.5$ and $\sigma_{\mathrm{eff}}/L_b=0.01$, all three families
agree directly to $0.019\%$ in $M_{\mathrm{AH},0}/M_{H,b}$ ($2.8868$,
$2.8872$, and $2.8867$), five times tighter than at
$\sigma_{\mathrm{eff}}/L_b=0.02$ ($0.09\%$). Fitting $M_{\mathrm{AH},0}/M_{H,b}$
as a quadratic in $\sigma_{\mathrm{eff}}/L_b$ over the thin-wall regime
$\sigma_{\mathrm{eff}}/L_b\le0.05$ yields intercepts
$M_{\mathrm{AH},0}(0^+)/M_{H,b}=2.798$ (Gaussian; $2.800$ on the four
shared widths $[0.01,0.05]$), $2.802$ ($\tanh$), and $2.799$ (septic)
at $\mu=1.5$, and $2.799$, $2.802$, and $2.798$ at $\mu=2.5$
[figure~\ref{fig:plateau_universality}(a)]. Restricting the Gaussian fit
to $\sigma/L_b\in[0.005,0.02]$ gives $2.796$, while linear two-point
and log-corrected throat fits span $2.791\text{--}2.798$. Meanwhile,
the throat-normalized ratio $c_{\mathrm{th},0}$ extrapolates from below
to $2.782\text{--}2.793$ for Gaussian walls ($2.788$ over
$[0.005,0.02]$), yielding the combined thin-wall scale
$2.79\pm0.01$ in Eq.~\eqref{eq:cth_thinwall}.

\paragraph{Slope in amplitude and clock effects.}
For a mass ratio $X$ we measure the slope between amplitudes as
\[
  S_X=\frac{\ln[X(2.5)/X(1.5)]}{\ln(2.5/1.5)}.
\]
For the formation mass $X=M_{\mathrm{AH},0}/M_{H,b}$,
$S_X$ drops to $+0.0097$ (Gaussian), $+0.0116$ ($\tanh$), and $+0.0080$
(septic) at $\sigma_{\mathrm{eff}}/L_b=0.01$, and to $+0.0072$ for
Gaussian walls at $\sigma/L_b=0.0075$
[figure~\ref{fig:plateau_universality}(b)]. Applying the same
definition to the thin-wall ($\sigma_{\mathrm{eff}}/L_b\le0.05$)
quadratic intercepts gives $|S_{M_{\mathrm{AH},0}}|<7\times10^{-4}$
for each kernel. The inferred mass difference between these two
amplitudes is then below $0.04\%$, compared with the extrapolation
uncertainty of about $0.4\%$. For comparison, horizon-relative
readouts at $2\,t_{\mathrm{form}}$ or $4.2\,t_{\mathrm{form}}$ sample
the larger-amplitude bubble earlier ($\eta_{\mathrm{AH},0}/L_b=2.478$ vs.\
$2.572$ at $\sigma/L_b=0.0075$), introducing an artificial negative
drift ($-0.0074\le S_X\le -0.0068$ at $2\,t_{\mathrm{form}}$, and
$-0.019$ at $4.2\,t_{\mathrm{form}}$) driven by the $\mu$-dependence of
the trapping clock; comparing the same histories on a fixed cosmic-time
slice $\eta=5\,L_b$ already reduces that clock offset to
$|S_X|\le0.0026$.

\clearpage
\section{Logarithmic profiles beyond the reference case}
\label{app:log_bubbles}

\subsection{Reparameterization of the intrinsic edge scale}
\label{app:log_origin}

To parameterize the intrinsic edge scale logarithmically, define
\begin{equation}
  \label{eq:log_nb_map}
  N_b \equiv \ln\!\left(1 + \frac{L_b}{\tau_N}\right)
  \iff \frac{\tau_N}{L_b} = \frac{1}{e^{N_b} - 1}.
\end{equation}
Eq.~\eqref{eq:log_profile} takes the equivalent form
\begin{equation}
  \label{eq:log_profile_nb}
  \zeta_{\rm raw}(r)
  = q_\zeta\left\{N_b + \ln\!\left[1 - (1 - e^{-N_b})\frac{r}{L_b}\right]\right\},
  \qquad 0\le r<L_b ,
\end{equation}
with unsmoothed central value $\zeta_{\rm raw}(0)=q_\zeta N_b$.
Introducing $\tau_* \equiv L_b + \tau_N$, the interior profile reads
$q_\zeta\ln[(\tau_* - r)/\tau_N]$ on $0\le r<\tau_*-\tau_N$, vanishing
continuously at the outer boundary $r=L_b$ rather than continuing to
the logarithmic singularity at $r=\tau_*$.

Holding $q_\zeta$ fixed in Eqs.~\eqref{eq:log_profile} and~\eqref{eq:log_profile_nb}
would increase the raw central amplitude with $N_b$.
For the profile comparison we adjust $q_\zeta$ to fix $\mu$ after
Gaussian smoothing [Eq.~\eqref{eq:bubble_normalization}].
The reference value in the main text corresponds to
$N_b=22$. For $N_b\ge10$ the intrinsic edge is much narrower than
any of the smoothing widths, whereas for $N_b=5$ its scale is
comparable to the smallest width (table~\ref{tab:log_thresholds}).

\subsection{Dependence on the intrinsic edge scale}
\label{app:log_scan}

\paragraph{Sampling and evolution.}
This Gamma-driver scan uses its own threshold brackets. At $N_b=22$
their midpoints differ from the zero-shift results in
Section~\ref{subsec:res_threshold} by at most $6\times10^{-5}$ at the
five common widths.
At fixed $\eta_i/L_b=2.5\times10^{-4}$ we sample five Gaussian widths for each $N_b$,
$\sigma/L_b=0.01$, 0.015, 0.02, 0.03 and 0.05.
For all 25 parameter combinations, the collapse threshold is bracketed
to a half-width below $10^{-4}$ on the chosen grid. Each series includes three masses at
$\mu-\widehat\mu_c=0.005,0.015,0.040$ on the threshold grid.
For the 320 mass measurements we use Eq.~\eqref{eq:mah_inf_extrap}
at $\eta_m/L_b=11,18,22$ or 24, with $r_{\max}/L_b=21,35,38.5$ or
42, respectively. The causal margin at matching exceeds $5.37\,L_b$ throughout.

\begin{table}[!htbp]
  \centering
  \small
  \setlength{\tabcolsep}{4pt}
  \begin{tabular}{ccccccc}
    \toprule
    & & \multicolumn{5}{c}{$\sigma/L_b$} \\
    \cmidrule(lr){3-7}
    $N_b$ & $\tau_N/L_b$ & $0.01$ & $0.015$ & $0.02$ & $0.03$ & $0.05$ \\
    \midrule
    $5$ & $6.78\times10^{-3}$ & $0.52841$ & $0.52886$ & $0.52952$ & $0.53137$ & $0.53660$ \\
    $10$ & $4.54\times10^{-5}$ & $0.45543$ & $0.45765$ & $0.45988$ & $0.46445$ & $0.47413$ \\
    $15$ & $3.06\times10^{-7}$ & $0.43004$ & $0.43292$ & $0.43578$ & $0.44128$ & $0.45243$ \\
    $20$ & $2.06\times10^{-9}$ & $0.41757$ & $0.42083$ & $0.42392$ & $0.42987$ & $0.44177$ \\
    $22$ & $2.79\times10^{-10}$ & $0.41423$ & $0.41755$ & $0.42075$ & $0.42682$ & $0.43885$ \\
    $\infty$ & $0$ & $0.38207$ & $0.38622$ & $0.39007$ & $0.39728$ & $0.41097$ \\
    \bottomrule
  \end{tabular}
  \caption{Intrinsic edge scales and fixed-grid threshold midpoints
    $\widehat\mu_c$. The final row gives the Gaussian step limit.
    The shift and initial time for each series are
    described in Section~\ref{subsec:setup_formulation}.}
  \label{tab:log_thresholds}
\end{table}

\begin{figure}[!htbp]
  \centering
  \subfloat[]{\label{fig:log_scan_shapes_a}%
    \includegraphics[width=0.488\textwidth]{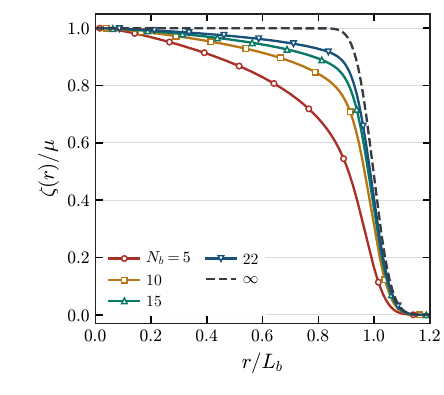}}%
  \hfill
  \subfloat[]{\label{fig:log_scan_shapes_b}%
    \includegraphics[width=0.488\textwidth]{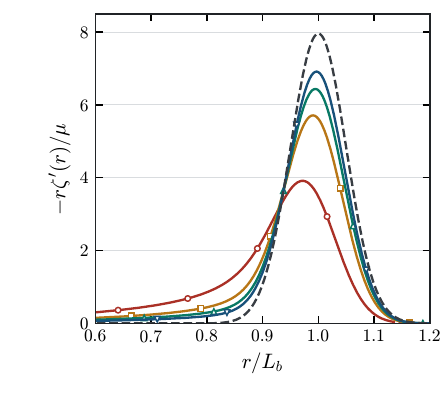}}
  \caption{Interior profiles and wall gradients at $\sigma/L_b=0.05$,
    extending figure~\ref{fig:bubble_shapes} to larger edge scales.
    The dashed line denotes the step limit.}
  \label{fig:log_scan_shapes}
\end{figure}

\begin{figure}[tbp]
  \centering
  \subfloat[]{\label{fig:growth_duration_a}%
    \includegraphics[width=0.488\textwidth]{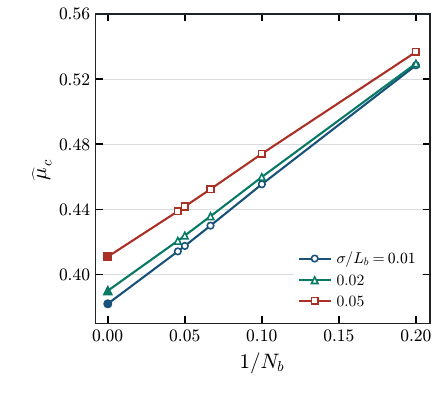}}%
  \hfill
  \subfloat[]{\label{fig:growth_duration_b}%
    \includegraphics[width=0.488\textwidth]{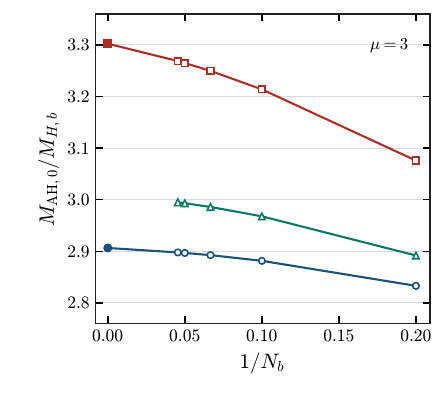}}
  \caption{Dependence on $1/N_b$.
    (a)~Collapse threshold. (b)~Formation mass at $\mu=3$.
    Filled symbols at $1/N_b=0$ are independent Gaussian-step
    measurements. Panel (b) includes step masses at $\sigma/L_b=0.01$ and $0.05$.}
  \label{fig:growth_duration}
\end{figure}

\paragraph{Threshold shift.}
As $N_b$ increases, the interior flattens and the peak gradient
steepens (figure~\ref{fig:log_scan_shapes}). The threshold falls
at all five widths (table~\ref{tab:log_thresholds}).
For $5\le N_b\le22$ the displacement from the step is approximately
proportional to $1/N_b$ [figure~\ref{fig:growth_duration}(a)].
The product $N_b[\widehat\mu_c(N_b)-\widehat\mu_c(\infty)]$
ranges from $0.71$ to $0.73$ at $\sigma/L_b=0.01$ and from
$0.61$ to $0.63$ at $0.05$. The interior correction in
Eq.~\eqref{eq:log_profile_nb} suggests this trend, though the
scan does not determine the asymptotic power.

\begin{figure}[tbp]
  \centering
  \subfloat[]{\label{fig:width_spectra_a}%
    \includegraphics[width=0.488\textwidth]{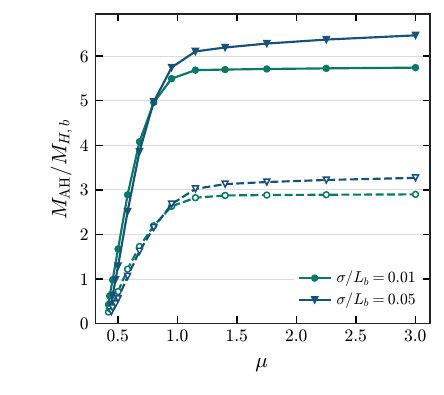}}%
  \hfill
  \subfloat[]{\label{fig:width_spectra_b}%
    \includegraphics[width=0.488\textwidth]{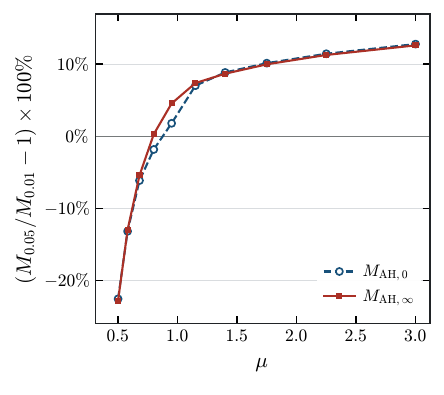}}
  \caption{Sensitivity of the logarithmic mass spectrum to smoothing.
    (a)~Formation (open symbols, dashed) and asymptotic masses
    (filled symbols, solid). (b)~Percentage change in each mass
    as $\sigma/L_b$ increases from $0.01$ to $0.05$ at the ten
    shared amplitudes. Subscripts on the ordinate denote $\sigma/L_b$.}
  \label{fig:width_spectra}
\end{figure}

\paragraph{Width dependence at $N_b=22$.}
Increasing the smoothing width has opposite effects at the two ends
of the logarithmic mass spectrum (figure~\ref{fig:width_spectra}).
As $\sigma/L_b$ increases from $0.01$ to $0.05$, the threshold moves
closer to $\mu=0.58$ and $M_{\mathrm{AH},\infty}/M_{H,b}$ at this
amplitude falls from $2.89$ to $2.51$. At $\mu=3$ it rises from
$5.74$ to $6.47$. The formation masses show the same trend.
At $\sigma/L_b=0.05$ the step gives asymptotic masses of $3.10$
and $6.53\,M_{H,b}$ at these two amplitudes.
The two profiles thus yield much closer masses on the plateau.

\begin{figure}[!htbp]
  \centering
  \subfloat[]{\label{fig:log_scan_mass_a}%
    \includegraphics[width=0.488\textwidth]{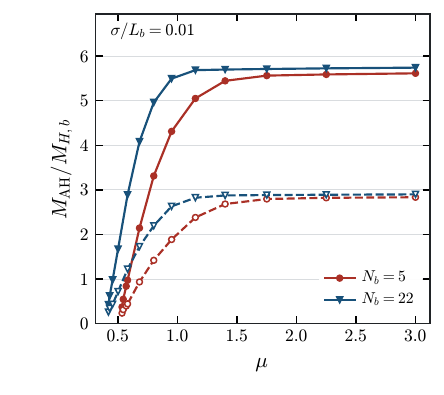}}%
  \hfill
  \subfloat[]{\label{fig:log_scan_mass_b}%
    \includegraphics[width=0.488\textwidth]{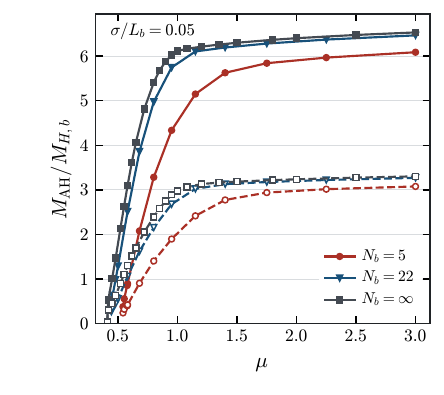}}
  \caption{Formation (open symbols) and asymptotic (filled symbols)
    masses for $N_b=5$ and 22 at two smoothing widths. Panel (b)
    also includes the step sequence.}
  \label{fig:log_scan_mass}
\end{figure}

\paragraph{Spectra and plateau.}
At $\sigma/L_b=0.01$ and $\mu=0.58$, increasing $N_b$ from 5 to 22
raises $M_{\mathrm{AH},\infty}/M_{H,b}$ from $0.97$ to $2.89$
(figure~\ref{fig:log_scan_mass}). At the same supercritical offset
$\mu-\widehat\mu_c=0.015$ the values are much closer, $0.54$ and
$0.62$. At $\mu=3$ both masses rise by only $2.3\%$
[figure~\ref{fig:growth_duration}(b) and table~\ref{tab:log_plateau}].
Extrapolating to zero smoothing width at $N_b=15$, 20 and 22
gives formation and asymptotic masses near $2.80$ and $5.55\,M_{H,b}$,
respectively. Across all 25 series at $\mu=3$ the simulated mass at
$\eta=24\,L_b$ accounts for $94.5$--$95.2\%$ of the Michel estimate.
Using the final two samples to continue the tail raises the estimate
by $0.81$--$1.27\%$.

\begin{table}[!htbp]
  \centering
  \small
  \begin{tabular}{ccccc}
    \toprule
    & \multicolumn{2}{c}{$\sigma/L_b=0.01$} &
      \multicolumn{2}{c}{$\sigma/L_b\to0$} \\
    \cmidrule(lr){2-3}\cmidrule(lr){4-5}
    $N_b$ & $M_{\mathrm{AH},0}$ & $M_{\mathrm{AH},\infty}$ &
      $M_{\mathrm{AH},0}$ & $M_{\mathrm{AH},\infty}$ \\
    \midrule
    5 & 2.833 & 5.614 & 2.774 & 5.499 \\
    10 & 2.881 & 5.710 & 2.793 & 5.537 \\
    15 & 2.892 & 5.731 & 2.797 & 5.544 \\
    20 & 2.897 & 5.740 & 2.798 & 5.546 \\
    22 & 2.898 & 5.742 & 2.798 & 5.546 \\
    \bottomrule
  \end{tabular}
  \caption{Plateau masses in units of $M_{H,b}$ at $\mu=3$ for
    logarithmic profiles. The last two columns are intercepts of
    independent quadratic fits in $\sigma/L_b$ to all five widths.
    Both asymptotic columns use the Michel tail matched at $\eta_m=24\,L_b$.}
  \label{tab:log_plateau}
\end{table}

\paragraph{Width and tail dependence.}
At fixed $N_b$, increasing $\sigma/L_b$ from 0.01 to 0.05 raises
$M_{\mathrm{AH},\infty}$ by $1.8$--$2.1\%$ at
$\mu-\widehat\mu_c=0.015$ and by $8.4$--$12.6\%$ at $\mu=3$.
For $\mu=3$ the increments from 0.01 to 0.015 and from 0.015 to
0.02 on the same grid agree to within $3.3\%$, consistent with a
locally linear dependence.
Linear fits to the three smallest widths shift the asymptotic intercepts
in table~\ref{tab:log_plateau} by at most $0.11\%$. The fixed starting
time gives $\eta_i/\sigma=0.005$--$0.025$, so these fits probe the
sensitivity to smoothing at finite $N_b$, separately from the ordered
step limit in Eq.~\eqref{eq:muc_ordered_limit}. Direct comparison at
$(N_b,\sigma/L_b,\mu)=(22,0.01,3)$ on the matched
$14\,L_b/\Delta r_0=3072$ grid confirms negligible starting-time
sensitivity: relative to the tenfold earlier paired run at
$\eta_i/L_b=2.5\times 10^{-5}$, starting at $\eta_i/L_b=2.5\times 10^{-4}$
shifts $M_{\mathrm{AH},0}$ by $0.009\%$ ($2.8976$ vs.\ $2.8979\,M_{H,b}$)
and $M_{\mathrm{AH},\infty}$ by $0.004\%$ ($5.7418$ vs.\ $5.7416\,M_{H,b}$).
Repeating the quadratic
fits with the last two epochs one $L_b$ apart
(Appendix~\ref{app:paired}) shifts the ratio of the asymptotic
and formation intercepts from about $1.98$ to $2.00$.

\subsection{Resolution and excision}
\label{app:log_resolution}
We use $14L_b/\Delta r_0=3072$, except for the 60 points with
$\mu\ge0.95$ and $\sigma/L_b\ge0.03$, where we use 1536. The wall
is refined fourfold, with another factor of four in the core near
threshold. At $(N_b,\sigma/L_b,\mu)=(5,0.02,0.58)$,
$(22,0.02,2.25)$ and $(5,0.01,3)$, the spread in
$M_{\mathrm{AH},\infty}$ across 1536, 3072 and 6144 is below $0.04\%$.
The formation mass varies by $0.9\%$ in the first test.
In the second test the asymptotic masses in units of $M_{H,b}$
are $5.898596$, $5.898791$ and $5.898649$ in order of increasing
resolution. This nonmonotonic sequence has a relative spread of
$0.0033\%$.

We excise for $\mu\ge1.75$. In four $N_b=5$ runs the outgoing slicing
speed in Eq.~\eqref{eq:excision_speeds} became positive near the
inner edge before $\eta=24\,L_b$. We repeated them with the edge moved
from $0.04557$ to $0.02734\,L_b$. In the last resolution test the
coarsest grid required $0.03646\,L_b$. At $(5,0.015,2.25)$, where
both standard and reduced radii reach the endpoint, the asymptotic
masses differ by less than $2\times10^{-7}$ in relative terms.

\clearpage
\begin{figure}[!htbp]
  \centering
  \subfloat[]{\label{fig:log_fmr_a}%
    \includegraphics[width=0.488\textwidth]{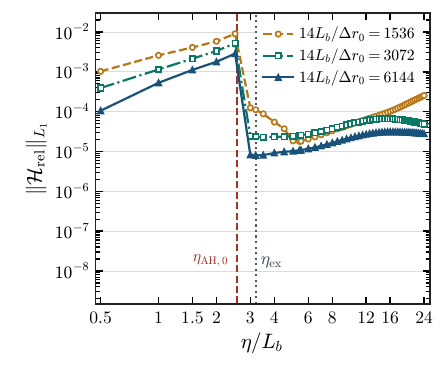}}%
  \hfill
  \subfloat[]{\label{fig:log_fmr_b}%
    \includegraphics[width=0.488\textwidth]{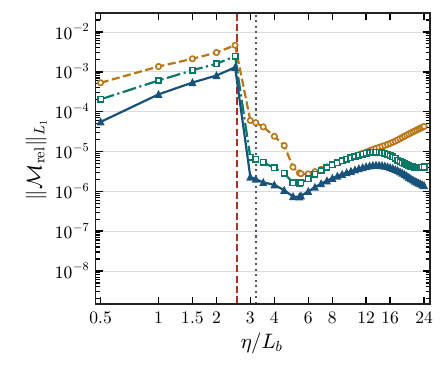}}\\[4pt]
  \subfloat[]{\label{fig:log_fmr_c}%
    \includegraphics[width=0.488\textwidth]{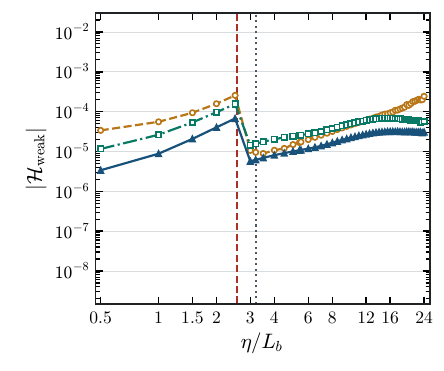}}%
  \hfill
  \subfloat[]{\label{fig:log_fmr_d}%
    \includegraphics[width=0.488\textwidth]{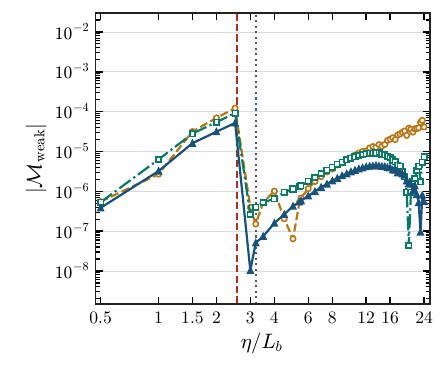}}
  \caption{Constraint convergence for the logarithmic profile
    $(N_b,\sigma/L_b,\mu)=(22,0.02,2.25)$. Panels (a, b) show the relative Hamiltonian and momentum $L_1$ norms
    and (c, d) the corresponding absolute weak residuals. Dashed and
    dotted lines mark first trapping and the onset of excision,
    respectively. All three grids use the same excision radius
    $0.04557\,L_b$.}
  \label{fig:log_fmr}
\end{figure}

For figure~\ref{fig:log_fmr} we sample 50 epochs out to $2.90\,L_b$.
At first trapping the inner limit moves from the origin to
$0.05\,L_b$ beyond the largest of the three horizon radii.
The post-trapping median orders on the finer pair are $1.13$
and $1.11$ for the Hamiltonian and momentum $L_1$ norms.

From $\eta/L_b=16$ to $24$, the horizon coordinate radius shrinks
from 99 to 59 fine cells on the coarsest grid, and local residuals
near the horizon grow. Normalization amplifies the rise in panels (a, b).
The two $L_1$ numerators grow by $37\%$ and $47\%$, respectively,
while the common energy integral falls by $45\%$
(Appendix~\ref{app:diagnostics}). On both finer grids the numerators
fall faster than the denominator.

\clearpage
\section{Collapse thresholds for the sinc family}
\label{app:sinc}

As a check on the dispersal of negative steps in
Section~\ref{subsec:res_negative}, we test whether the same evolution
scheme captures collapse from an initially underdense core.
We adopt the radiation-era profile of Joana and Yuwen~\cite{Joana:2025pv},
with a smooth outer cutoff to match the FLRW exterior,
\begin{equation}
  \label{eq:sinc_window}
  \zeta(r)=\mu\,\frac{\sin(k_\star r)}{k_\star r}\,W(r),
  \qquad \mu=\zeta(0).
\end{equation}
The window is unity up to $r_1$ and zero beyond $r_2$. In between,
$\mathrm dW/\mathrm du=-630u^4(1-u)^4$ with
$u=(r-r_1)/(r_2-r_1)$, giving a $C^4$ join at each end.
We use the comoving initial data of Eq.~\eqref{eq:id_constraints}
at $k_\star\eta_i=0.005$ and evolve with the Gamma-driver shift.
Joana and Yuwen start on a uniform-expansion slice at $k_\star/(a_i H_i)=0.01$.
Our outer boundary
is at $k_\star r_{\max}=64$ for $\mu>0$ and 180 for $\mu<0$.
We refine the inner region $k_\star r\le16$ by a factor of four.

\begin{table}[!htbp]
  \centering
  \small
  \begin{tabular}{cccc}
    \toprule
    $(k_\star r_1,k_\star r_2)$ & $k_\star\Delta r_1$ &
    $\widehat{\mu}_c^{(+)}$ & $\widehat{\mu}_c^{(-)}$ \\
    \midrule
    $(22,38)$ & $0.01250$ & $0.60498\pm0.00049$ & $-1.58818\pm0.00049$ \\
    $(22,38)$ & $0.00625$ & $0.60461\pm0.00038$ & $-1.58850\pm0.00094$ \\
    \midrule
    $(2\pi,4\pi)$ & $0.01250$ & $0.60449\pm0.00098$ & $-1.61309\pm0.00098$ \\
    $(3\pi/2,3\pi)$ & $0.01250$ & --- & $-2.03599\pm0.00063$ \\
    \bottomrule
  \end{tabular}
  \caption{Thresholds for windowed $\mathrm{sinc}$ profiles. Entries
    give the midpoint and half-width of each fixed-grid bisection
    interval. The dash denotes an untested branch. One failed fluid
    recovery was excluded from the finer negative-amplitude search.}
  \label{tab:sinc_thresholds}
\end{table}

\paragraph{Comparison with the literature.}
For the widest window, halving both grid spacings shifts either
midpoint by less than $4\times10^{-4}$ (table~\ref{tab:sinc_thresholds}).
Both resolutions agree with the direct thresholds $+0.60$ and $-1.59$
reported to a precision of $\pm0.01$ in table~I of
ref.~\cite{Joana:2025pv}. Their mass-scaling fits (table~II) give
$+0.604$ and $-1.588$, differing from our finer-grid midpoints by
about $0.10\%$ and $0.03\%$, respectively. We limit the comparison
to thresholds. At the smallest sampled mass offsets,
$|\mu-\widehat\mu_c|=0.005$, the coordinate radius of the first horizon spans only
about 2.5 fine cells on the standard grid.

\paragraph{Role of the outer shell.}
For $\mu<0$ the first positive lobe lies at
$\pi<k_\star r<2\pi$. At $\mu=-1.80$ the surrounding overdensity
contracts and a central horizon forms at $k_\star\eta\simeq18.7$.
At $\mu=-1.20$ the core also rebounds but disperses.
Keeping the first lobe intact and tapering from $2\pi$ raises
$|\widehat\mu_c^{(-)}|$ by only $1.6\%$ on the standard grid.
Starting the taper within that lobe at $3\pi/2$ raises the threshold
magnitude to $2.036$. With $(k_\star r_1,k_\star r_2)=(2,\pi)$ the positive
lobe is absent and we find no trapping at $\mu=-1.60,-2.00,-2.50$.
The sensitivity to the first lobe supports the interpretation that
infall from the broad overdense shell drives central collapse.

\bibliographystyle{JHEP}
\bibliography{references}

@article{BarrosoVarela:2026ewf,
    author = "Barroso Varela, Miguel and Freese, Katherine and Kleban, Matthew and Norton, Cameron and Sfakianakis, Evangelos I.",
    title = "{Little Red Dots from Primordial Vacuum Bubbles}",
    eprint = "2611.26620",
    archivePrefix = "arXiv",
    primaryClass = "astro-ph.CO",
    reportNumber = "UT-WI-37-2026, NORDITA-2026-111",
    month = "11",
    year = "2026"
}

@unpublished{An:2026spbh,
  author = {An, Haipeng and Li, Shangshu and Li, Tingyu and Zeng, Xuan and Zhang, Haofei},
  title  = {{Supermassive Primordial Black Holes Produced by Supercool First Order Phase Transitions During Inflation}},
  year   = {2026},
  note   = {To appear on arXiv (submitted simultaneously on 29 December 2026)}
}

@article{Deng:2016vzb,
    author = "Deng, Heling and Garriga, Jaume and Vilenkin, Alexander",
    title = "{Primordial black hole and wormhole formation by domain walls}",
    eprint = "1612.03753",
    archivePrefix = "arXiv",
    primaryClass = "gr-qc",
    doi = "10.1088/1475-7516/2017/04/050",
    journal = "JCAP",
    volume = "04",
    pages = "050",
    year = "2017"
}

@article{An:2020fff,
    author = "An, Haipeng and Lyu, Kun-Feng and Wang, Lian-Tao and Zhou, Siyi",
    title = "{A unique gravitational wave signal from phase transition during inflation}",
    eprint = "2009.12381",
    archivePrefix = "arXiv",
    primaryClass = "astro-ph.CO",
    doi = "10.1088/1674-1137/ac76a7",
    journal = "Chin. Phys. C",
    volume = "46",
    number = "10",
    pages = "101001",
    year = "2022"
}

@article{An:2022cce,
    author = "An, Haipeng and Lyu, Kun-Feng and Wang, Lian-Tao and Zhou, Siyi",
    title = "{Gravitational waves from an inflation triggered first-order phase transition}",
    eprint = "2201.05171",
    archivePrefix = "arXiv",
    primaryClass = "astro-ph.CO",
    reportNumber = "KOBE-COSMO-21-18",
    doi = "10.1007/JHEP06(2022)050",
    journal = "JHEP",
    volume = "06",
    pages = "050",
    year = "2022"
}

@article{An:2023jxf,
    author = "An, Haipeng and Su, Boye and Tai, Hanwen and Wang, Lian-Tao and Yang, Chen",
    title = "{Phase transition during inflation and the gravitational wave signal at pulsar timing arrays}",
    eprint = "2308.00070",
    archivePrefix = "arXiv",
    primaryClass = "astro-ph.CO",
    doi = "10.1103/PhysRevD.109.L121304",
    journal = "Phys. Rev. D",
    volume = "109",
    number = "12",
    pages = "L121304",
    year = "2024"
}

@article{Cembranos:2026scm,
    author = "Cembranos, Jose A. R. and Luque, Jes{\'u}s and Rubio, Javier",
    title = "{Primordial Black Holes from Subdominant Phase Transitions during Inflation}",
    eprint = "2612.30600",
    archivePrefix = "arXiv",
    primaryClass = "astro-ph.CO",
    month = "12",
    year = "2026"
}

@article{Barir:2022kzo,
    author = "Barir, Joel and Geller, Michael and Sun, Chen and Volansky, Tomer",
    title = "{Gravitational waves from incomplete inflationary phase transitions}",
    eprint = "2203.00693",
    archivePrefix = "arXiv",
    primaryClass = "hep-ph",
    doi = "10.1103/PhysRevD.108.115016",
    journal = "Phys. Rev. D",
    volume = "108",
    number = "11",
    pages = "115016",
    year = "2023"
}

@article{Nakama:2016kfq,
    author = "Nakama, Tomohiro and Suyama, Teruaki and Yokoyama, Jun'ichi",
    title = "{Supermassive black holes formed by direct collapse of inflationary perturbations}",
    eprint = "1609.02245",
    archivePrefix = "arXiv",
    primaryClass = "gr-qc",
    reportNumber = "RESCEU-28-16",
    doi = "10.1103/PhysRevD.94.103522",
    journal = "Phys. Rev. D",
    volume = "94",
    number = "10",
    pages = "103522",
    year = "2016"
}

@article{Deng:2017uwc,
    author = "Deng, Heling and Vilenkin, Alexander",
    title = "{Primordial black hole formation by vacuum bubbles}",
    eprint = "1710.02865",
    archivePrefix = "arXiv",
    primaryClass = "gr-qc",
    doi = "10.1088/1475-7516/2017/12/044",
    journal = "JCAP",
    volume = "12",
    pages = "044",
    year = "2017"
}

@article{Escriva:2023uko,
    author = "Escriv{\`a}, Albert and Atal, Vicente and Garriga, Jaume",
    title = "{Formation of trapped vacuum bubbles during inflation, and consequences for PBH scenarios}",
    eprint = "2306.09990",
    archivePrefix = "arXiv",
    primaryClass = "astro-ph.CO",
    doi = "10.1088/1475-7516/2023/10/035",
    journal = "JCAP",
    volume = "10",
    pages = "035",
    year = "2023"
}

@article{Kofman:2003nx,
    author = "Kofman, Lev",
    title = "{Probing string theory with modulated cosmological fluctuations}",
    eprint = "astro-ph/0303614",
    archivePrefix = "arXiv",
    reportNumber = "CITA-03-12",
    month = "3",
    year = "2003"
}

@article{Lyth:2005fi,
    author = "Lyth, David H. and Rodriguez, Yeinzon",
    title = "{The Inflationary prediction for primordial non-Gaussianity}",
    eprint = "astro-ph/0504045",
    archivePrefix = "arXiv",
    doi = "10.1103/PhysRevLett.95.121302",
    journal = "Phys. Rev. Lett.",
    volume = "95",
    pages = "121302",
    year = "2005"
}

@article{Misner:1964je,
    author = "Misner, Charles W. and Sharp, David H.",
    title = "{Relativistic equations for adiabatic, spherically symmetric gravitational collapse}",
    journal = "Phys. Rev.",
    volume = "136",
    pages = "B571--B576",
    year = "1964",
    doi = "10.1103/PhysRev.136.B571"
}

@article{Choptuik:1992jv,
    author = "Choptuik, Matthew W.",
    title = "{Universality and scaling in gravitational collapse of a massless scalar field}",
    journal = "Phys. Rev. Lett.",
    volume = "70",
    pages = "9--12",
    year = "1993",
    doi = "10.1103/PhysRevLett.70.9"
}

@article{Evans:1994pj,
    author = "Evans, Charles R. and Coleman, Jason S.",
    title = "{Observation of critical phenomena and self-similarity in the gravitational collapse of radiation fluid}",
    eprint = "gr-qc/9402041",
    archivePrefix = "arXiv",
    journal = "Phys. Rev. Lett.",
    volume = "72",
    pages = "1782--1785",
    year = "1994",
    doi = "10.1103/PhysRevLett.72.1782"
}

@article{Koike:1995jm,
    author = "Koike, Tatsuhiko and Hara, Takashi and Adachi, Satoshi",
    title = "{Critical behavior in gravitational collapse of radiation fluid: A Renormalization group (linear perturbation) analysis}",
    eprint = "gr-qc/9503007",
    archivePrefix = "arXiv",
    journal = "Phys. Rev. Lett.",
    volume = "74",
    pages = "5170--5173",
    year = "1995",
    doi = "10.1103/PhysRevLett.74.5170"
}

@article{Niemeyer:1997mt,
    author = "Niemeyer, Jens C. and Jedamzik, Karsten",
    title = "{Near-critical gravitational collapse and the initial mass function of primordial black holes}",
    eprint = "astro-ph/9709072",
    archivePrefix = "arXiv",
    journal = "Phys. Rev. Lett.",
    volume = "80",
    pages = "5481--5484",
    year = "1998",
    doi = "10.1103/PhysRevLett.80.5481"
}

@article{Niemeyer:1999ak,
    author = "Niemeyer, Jens C. and Jedamzik, Karsten",
    title = "{Dynamics of primordial black hole formation}",
    eprint = "astro-ph/9901292",
    archivePrefix = "arXiv",
    journal = "Phys. Rev. D",
    volume = "59",
    pages = "124013",
    year = "1999",
    doi = "10.1103/PhysRevD.59.124013"
}

@article{Shibata:1999zs,
    author = "Shibata, Masaru and Sasaki, Misao",
    title = "{Black hole formation in the Friedmann universe: Formulation and computation in numerical relativity}",
    eprint = "gr-qc/9905064",
    archivePrefix = "arXiv",
    journal = "Phys. Rev. D",
    volume = "60",
    pages = "084002",
    year = "1999",
    doi = "10.1103/PhysRevD.60.084002"
}

@article{Polnarev:2006aa,
    author = "Polnarev, Alexander G. and Musco, Ilia",
    title = "{Curvature profiles as initial conditions for primordial black hole formation}",
    eprint = "gr-qc/0605122",
    archivePrefix = "arXiv",
    journal = "Class. Quant. Grav.",
    volume = "24",
    pages = "1405--1432",
    year = "2007",
    doi = "10.1088/0264-9381/24/6/003"
}

@article{Gundlach:2007gc,
    author = "Gundlach, Carsten and Martin-Garcia, Jose M.",
    title = "{Critical phenomena in gravitational collapse}",
    eprint = "0711.4620",
    archivePrefix = "arXiv",
    primaryClass = "gr-qc",
    journal = "Living Rev. Rel.",
    volume = "10",
    pages = "5",
    year = "2007",
    doi = "10.12942/lrr-2007-5"
}

@article{Kopp:2010sh,
    author = "Kopp, Michael and Hofmann, Stefan and Weller, Jochen",
    title = "{Separate Universes Do Not Constrain Primordial Black Hole Formation}",
    eprint = "1012.4369",
    archivePrefix = "arXiv",
    primaryClass = "astro-ph.CO",
    journal = "Phys. Rev. D",
    volume = "83",
    pages = "124025",
    year = "2011",
    doi = "10.1103/PhysRevD.83.124025"
}

@article{Musco:2012au,
    author = "Musco, Ilia and Miller, John C.",
    title = "{Primordial black hole formation in the early universe: critical behaviour and self-similarity}",
    eprint = "1201.2379",
    archivePrefix = "arXiv",
    primaryClass = "gr-qc",
    journal = "Class. Quant. Grav.",
    volume = "30",
    pages = "145009",
    year = "2013",
    doi = "10.1088/0264-9381/30/14/145009"
}

@article{Harada:2013epa,
    author = "Harada, Tomohiro and Yoo, Chul-Moon and Kohri, Kazunori",
    title = "{Threshold of primordial black hole formation}",
    eprint = "1309.4201",
    archivePrefix = "arXiv",
    primaryClass = "astro-ph.CO",
    journal = "Phys. Rev. D",
    volume = "88",
    pages = "084051",
    year = "2013",
    note = "[Erratum: Phys.Rev.D 89, 029903 (2014)]",
    doi = "10.1103/PhysRevD.88.084051"
}

@article{Harada:2015yda,
    author = "Harada, Tomohiro and Yoo, Chul-Moon and Nakama, Tomohiro and Koga, Yasutaka",
    title = "{Cosmological long-wavelength solutions and primordial black hole formation}",
    eprint = "1503.03934",
    archivePrefix = "arXiv",
    primaryClass = "gr-qc",
    journal = "Phys. Rev. D",
    volume = "91",
    pages = "084057",
    year = "2015",
    doi = "10.1103/PhysRevD.91.084057"
}

@article{Deng:2020,
    author = "Deng, Heling",
    title = "{Primordial black hole formation by vacuum bubbles. Part II}",
    eprint = "2006.11907",
    archivePrefix = "arXiv",
    primaryClass = "astro-ph.CO",
    journal = "JCAP",
    volume = "09",
    pages = "023",
    year = "2020",
    doi = "10.1088/1475-7516/2020/09/023"
}

@article{Musco:2018rwt,
    author = "Musco, Ilia",
    title = "{Threshold for primordial black holes: Dependence on the shape of the cosmological perturbations}",
    eprint = "1809.02127",
    archivePrefix = "arXiv",
    primaryClass = "gr-qc",
    journal = "Phys. Rev. D",
    volume = "100",
    pages = "123524",
    year = "2019",
    doi = "10.1103/PhysRevD.100.123524"
}

@article{Escriva:2019phb,
    author = {Escriv{\`{a}}, Albert and Germani, Cristiano and Sheth, Ravi K.},
    title = "{A universal threshold for primordial black hole formation}",
    eprint = "1907.13311",
    archivePrefix = "arXiv",
    primaryClass = "gr-qc",
    journal = "Phys. Rev. D",
    volume = "101",
    pages = "044022",
    year = "2020",
    doi = "10.1103/PhysRevD.101.044022"
}

@article{Yoo:2020lmg,
    author = "Yoo, Chul-Moon and Harada, Tomohiro and Okawa, Hirotada",
    title = "{Threshold of Primordial Black Hole Formation in Nonspherical Collapse}",
    eprint = "2004.01042",
    archivePrefix = "arXiv",
    primaryClass = "gr-qc",
    journal = "Phys. Rev. D",
    volume = "102",
    pages = "043526",
    year = "2020",
    doi = "10.1103/PhysRevD.102.043526"
}

@article{Harada:2023ffg,
    author = "Harada, Tomohiro and Yoo, Chul-Moon and Koga, Yasutaka",
    title = "{Revisiting compaction functions for primordial black hole formation}",
    eprint = "2304.13284",
    archivePrefix = "arXiv",
    primaryClass = "gr-qc",
    journal = "Phys. Rev. D",
    volume = "108",
    pages = "043515",
    year = "2023",
    doi = "10.1103/PhysRevD.108.043515"
}

@article{Uehara:2024yyp,
    author = {Uehara, Koichiro and Escriv{\`{a}}, Albert and Harada, Tomohiro and Saito, Daiki and Yoo, Chul-Moon},
    title = "{Numerical simulation of type II primordial black hole formation}",
    eprint = "2401.06329",
    archivePrefix = "arXiv",
    primaryClass = "gr-qc",
    journal = "JCAP",
    volume = "01",
    pages = "003",
    year = "2025",
    doi = "10.1088/1475-7516/2025/01/003"
}

@article{Harada:2024juc,
    author = "Harada, Tomohiro",
    title = "{Primordial black holes: formation, spin and type II}",
    eprint = "2409.01934",
    archivePrefix = "arXiv",
    primaryClass = "gr-qc",
    journal = "Universe",
    volume = "10",
    pages = "444",
    year = "2024",
    doi = "10.3390/universe10120444"
}

@article{Shimada:2024,
    author = {Shimada, Masaaki and Escriv{\`{a}}, Albert and Saito, Daiki and Uehara, Koichiro and Yoo, Chul-Moon},
    title = "{Primordial Black Hole Formation from Type II Fluctuations with Primordial Non-Gaussianity}",
    eprint = "2411.07648",
    archivePrefix = "arXiv",
    primaryClass = "astro-ph.CO",
    journal = "JCAP",
    volume = "02",
    pages = "018",
    year = "2025",
    doi = "10.1088/1475-7516/2025/02/018"
}

@article{Escriva:2025,
    author = {Escriv{\`{a}}, Albert},
    title = "{Threshold for PBH formation in the type-II region and its analytical estimation}",
    eprint = "2504.05814",
    archivePrefix = "arXiv",
    primaryClass = "gr-qc",
    journal = "Phys. Rev. D",
    volume = "112",
    pages = "103527",
    year = "2025",
    doi = "10.1103/mq67-bbvj"
}

@article{Uehara:2025,
    author = {Uehara, Koichiro and Escriv{\`{a}}, Albert and Harada, Tomohiro and Saito, Daiki and Yoo, Chul-Moon},
    title = "{Primordial black hole formation from a type II perturbation in the absence and presence of pressure}",
    eprint = "2505.00366",
    archivePrefix = "arXiv",
    primaryClass = "gr-qc",
    journal = "JCAP",
    volume = "08",
    pages = "042",
    year = "2025",
    doi = "10.1088/1475-7516/2025/08/042"
}

@article{Joana:2025pv,
    author = "Joana, Cristian and Yuwen, Zi-Yan",
    title = "{Primordial black holes from primordial voids}",
    eprint = "2510.11611",
    archivePrefix = "arXiv",
    primaryClass = "astro-ph.CO",
    journal = "Phys. Rev. D",
    volume = "113",
    pages = "023518",
    year = "2026",
    doi = "10.1103/j3hw-d5cx"
}

@article{Ning:2026,
    author = "Ning, Zhuan and Cai, Rong-Gen and Wang, Shao-Jiang and Yoo, Chul-Moon",
    title = "{Long-term $3+1$ simulations of primordial black-hole formation during radiation domination}",
    eprint = "2608.13206",
    archivePrefix = "arXiv",
    primaryClass = "gr-qc",
    journal = "Phys. Rev. D",
    volume = "114",
    pages = "103543",
    doi = "10.1103/qxhc-twhp",
    year = "2026"
}

@article{Shibata:1995we,
    author = "Shibata, Masaru and Nakamura, Takashi",
    title = "{Evolution of three-dimensional gravitational waves: Harmonic slicing case}",
    journal = "Phys. Rev. D",
    volume = "52",
    pages = "5428--5444",
    year = "1995",
    doi = "10.1103/PhysRevD.52.5428"
}

@article{Baumgarte:1998te,
    author = "Baumgarte, Thomas W. and Shapiro, Stuart L.",
    title = "{On the numerical integration of Einstein's field equations}",
    eprint = "gr-qc/9810065",
    archivePrefix = "arXiv",
    journal = "Phys. Rev. D",
    volume = "59",
    pages = "024007",
    year = "1999",
    doi = "10.1103/PhysRevD.59.024007"
}

@article{Brown:2009dd,
    author = "Brown, J. David",
    title = "{Covariant formulations of Baumgarte, Shapiro, Shibata, and Nakamura and the standard gauge}",
    eprint = "0902.3652",
    archivePrefix = "arXiv",
    primaryClass = "gr-qc",
    journal = "Phys. Rev. D",
    volume = "79",
    pages = "104029",
    year = "2009",
    doi = "10.1103/PhysRevD.79.104029"
}

@article{Alic:2011gg,
    author = "Alic, Daniela and Bona-Casas, Carles and Bona, Carles and Rezzolla, Luciano and Palenzuela, Carlos",
    title = "{Conformal and covariant formulation of the Z4 system with constraint-violation damping}",
    eprint = "1106.2254",
    archivePrefix = "arXiv",
    primaryClass = "gr-qc",
    journal = "Phys. Rev. D",
    volume = "85",
    pages = "064040",
    year = "2012",
    doi = "10.1103/PhysRevD.85.064040"
}

@article{Alic:2013xsa,
    author = "Alic, Daniela and Kastaun, Wolfgang and Rezzolla, Luciano",
    title = "{Constraint damping of the conformal and covariant formulation of the Z4 system in simulations of binary neutron stars}",
    eprint = "1307.7391",
    archivePrefix = "arXiv",
    primaryClass = "gr-qc",
    journal = "Phys. Rev. D",
    volume = "88",
    pages = "064049",
    year = "2013",
    doi = "10.1103/PhysRevD.88.064049"
}

@article{Baumgarte:2012xy,
    author = {Baumgarte, Thomas W. and Montero, Pedro J. and Cordero-Carri{\'{o}}n, Isabel and M{\"{u}}ller, Ewald},
    title = "{Numerical Relativity in Spherical Polar Coordinates: Evolution Calculations with the BSSN Formulation}",
    eprint = "1211.6632",
    archivePrefix = "arXiv",
    primaryClass = "gr-qc",
    journal = "Phys. Rev. D",
    volume = "87",
    pages = "044026",
    year = "2013",
    doi = "10.1103/PhysRevD.87.044026"
}

@article{Sanchis-Gual:2014ewa,
    author = {Sanchis-Gual, Nicolas and Montero, Pedro J. and Font, Jos{\'{e}} A. and M{\"{u}}ller, Ewald and Baumgarte, Thomas W.},
    title = "{Fully covariant and conformal formulation of the Z4 system in a reference-metric approach: comparison with the BSSN formulation in spherical symmetry}",
    eprint = "1403.3653",
    archivePrefix = "arXiv",
    primaryClass = "gr-qc",
    journal = "Phys. Rev. D",
    volume = "89",
    pages = "104033",
    year = "2014",
    doi = "10.1103/PhysRevD.89.104033"
}

@article{Bona:1994dr,
    author = {Bona, Carles and Mass{\'{o}}, Joan and Seidel, Edward and Stela, Joan},
    title = "{New formalism for numerical relativity}",
    eprint = "gr-qc/9412071",
    archivePrefix = "arXiv",
    journal = "Phys. Rev. Lett.",
    volume = "75",
    pages = "600--603",
    year = "1995",
    doi = "10.1103/PhysRevLett.75.600"
}

@article{Gourgoulhon:2007ue,
    author = {Gourgoulhon, {\'{E}}ric},
    title = "{3+1 Formalism and Bases of Numerical Relativity}",
    eprint = "gr-qc/0703035",
    archivePrefix = "arXiv",
    year = "2007"
}

@article{Banyuls:1997zz,
    author = {Banyuls, Francesc and Font, Jos{\'{e}} A. and Ib{\'{a}}{\~{n}}ez, Jos{\'{e}} Ma. and Mart{\'{i}}, Jos{\'{e}} Ma. and Miralles, Juan A.},
    title = "{Numerical $3+1$ General Relativistic Hydrodynamics: A Local Characteristic Approach}",
    journal = "Astrophys. J.",
    volume = "476",
    pages = "221--231",
    year = "1997",
    doi = "10.1086/303604"
}

@article{Font:2008fka,
    author = {Font, Jos{\'{e}} A.},
    title = "{Numerical Hydrodynamics and Magnetohydrodynamics in General Relativity}",
    journal = "Living Rev. Rel.",
    volume = "11",
    pages = "7",
    year = "2008",
    doi = "10.12942/lrr-2008-7"
}

@article{Alcubierre:2002kk,
    author = {Alcubierre, Miguel and Br{\"{u}}gmann, Bernd and Diener, Peter and Koppitz, Michael and Pollney, Denis and Seidel, Edward and Takahashi, Ryoji},
    title = "{Gauge conditions for long-term numerical black hole evolutions without excision}",
    eprint = "gr-qc/0206072",
    archivePrefix = "arXiv",
    journal = "Phys. Rev. D",
    volume = "67",
    pages = "084023",
    year = "2003",
    doi = "10.1103/PhysRevD.67.084023"
}

@article{vanLeer:1977,
    author = "van Leer, Bram",
    title = "{Towards the ultimate conservative difference scheme. IV. A new approach to numerical convection}",
    journal = "J. Comput. Phys.",
    volume = "23",
    pages = "276--299",
    year = "1977",
    doi = "10.1016/0021-9991(77)90095-X"
}

@article{Neilsen:2000,
    author = "Neilsen, David W. and Choptuik, Matthew W.",
    title = "{Ultrarelativistic fluid dynamics}",
    eprint = "gr-qc/9904052",
    archivePrefix = "arXiv",
    journal = "Class. Quant. Grav.",
    volume = "17",
    pages = "733--759",
    year = "2000",
    doi = "10.1088/0264-9381/17/4/302"
}

@article{Harten:1983,
    author = "Harten, Amiram and Lax, Peter D. and van Leer, Bram",
    title = "{On Upstream Differencing and Godunov-Type Schemes for Hyperbolic Conservation Laws}",
    journal = "SIAM Rev.",
    volume = "25",
    pages = "35--61",
    year = "1983",
    doi = "10.1137/1025002"
}

@article{Einfeldt:1988,
    author = "Einfeldt, Bernd",
    title = "{On Godunov-Type Methods for Gas Dynamics}",
    journal = "SIAM J. Numer. Anal.",
    volume = "25",
    pages = "294--318",
    year = "1988",
    doi = "10.1137/0725021"
}

@article{Berger:1984zza,
    author = "Berger, Marsha J. and Oliger, Joseph",
    title = "{Adaptive Mesh Refinement for Hyperbolic Partial Differential Equations}",
    journal = "J. Comput. Phys.",
    volume = "53",
    pages = "484--512",
    year = "1984",
    doi = "10.1016/0021-9991(84)90073-1"
}

@article{Berger:1989a,
    author = "Berger, Marsha J. and Colella, Phillip",
    title = "{Local Adaptive Mesh Refinement for Shock Hydrodynamics}",
    journal = "J. Comput. Phys.",
    volume = "82",
    pages = "64--84",
    year = "1989",
    doi = "10.1016/0021-9991(89)90035-1"
}

@article{Michel:1972,
    author = "Michel, F. C.",
    title = "{Accretion of matter by condensed objects}",
    journal = "Astrophys. Space Sci.",
    volume = "15",
    pages = "153--160",
    year = "1972",
    doi = "10.1007/BF00649949"
}

@article{Babichev:2018rad,
    author = "Babichev, Eugeny and Dokuchaev, Vyacheslav and Eroshenko, Yury",
    title = "{Black Hole in a Radiation-Dominated Universe}",
    journal = "Astron. Lett.",
    volume = "44",
    pages = "491",
    year = "2018",
    eprint = "1811.07189",
    archivePrefix = "arXiv",
    primaryClass = "gr-qc",
    doi = "10.1134/S1063773718090013"
}

@article{Escriva:2020sim,
    author = {Escriv{\`{a}}, Albert},
    title = "{Simulation of primordial black hole formation using pseudo-spectral methods}",
    journal = "Phys. Dark Univ.",
    volume = "27",
    pages = "100466",
    year = "2020",
    eprint = "1907.13065",
    archivePrefix = "arXiv",
    primaryClass = "gr-qc",
    doi = "10.1016/j.dark.2020.100466"
}

@article{Escriva:2021shape,
    author = {Escriv{\`{a}}, Albert and Romano, Antonio Enea},
    title = "{Effects of the shape of curvature peaks on the size of primordial black holes}",
    journal = "JCAP",
    volume = "05",
    pages = "066",
    year = "2021",
    eprint = "2103.03867",
    archivePrefix = "arXiv",
    primaryClass = "gr-qc",
    doi = "10.1088/1475-7516/2021/05/066"
}

@article{Escriva:2025ms,
    author = {Escriv{\`{a}}, Albert},
    title = "{A new approach for simulating PBH formation from generic curvature fluctuations with the Misner--Sharp formalism}",
    journal = "Phys. Dark Univ.",
    volume = "50",
    pages = "102177",
    year = "2025",
    eprint = "2504.05813",
    archivePrefix = "arXiv",
    primaryClass = "astro-ph.CO",
    doi = "10.1016/j.dark.2025.102177"
}

@article{Zeldovich:1967,
    author = "Zel'dovich, Ya. B. and Novikov, I. D.",
    title = "{The hypothesis of cores retarded during expansion and the hot cosmological model}",
    journal = "Sov. Astron.",
    volume = "10",
    pages = "602--603",
    year = "1967"
}

\end{document}